\documentclass[
 reprint,
 superscriptaddress,
 amsmath, amssymb,
 prb,
 citeautoscript, 
]{revtex4-1}

\usepackage[utf8]{inputenc}
\usepackage{graphicx}
\usepackage{dcolumn}
\usepackage{bm}
\usepackage{tikz}
\usetikzlibrary{shapes.geometric, arrows.meta, positioning, calc}
\usepackage{listings}

\usepackage{xcolor}
\usepackage{soul}

\begin{document}

\preprint{APS/123-QED}

\title{Finite-Temperature Potential Energy Surfaces for Universal Machine Learning Interatomic Potentials}

\author{Abhishek Ojha}
\author{Hafijullah Rajaullah Khan}
\author{Shubham Sharma}
\affiliation{Department of Chemical Engineering, Indian Institute of Technology Bombay, Powai, Mumbai, Maharashtra 400076, India}
\author{Michael Wolloch}
\author{Ferenc Karsai}
\author{Martijn Marsman}
\affiliation{VASP Software GmbH, Berggasse 21, 1090 Vienna, Austria}
\author{Georg Kresse}
\email[Corresponding author: ]{georg.kresse@univie.ac.at}
\affiliation{VASP Software GmbH, Berggasse 21, 1090 Vienna, Austria}
\affiliation{Faculty of Physics and Center for Computational Materials Science, University of Vienna, Kolingasse 14-16, A-1090 Vienna, Austria}
\author{Martin Schlipf}
\email[Corresponding author: ]{martin.schlipf@vasp.at}
\affiliation{VASP Software GmbH, Berggasse 21, 1090 Vienna, Austria}
\author{Sudarshan Vijay}
\email[Corresponding author: ]{sudarshan.vijay@iitb.ac.in}
\affiliation{Department of Chemical Engineering, Indian Institute of Technology Bombay, Powai, Mumbai, Maharashtra 400076, India}

\date{\today}
\begin{abstract}
Universal machine learning interatomic potentials (uMLIPs) are trained on large databases of density functional theory (DFT) calculations, which are dominated by relaxed structures.
uMLIPs trained on such data underestimate the forces on atoms away from equilibrium, an effect known as potential softening.
Finite-temperature configurations reduce this softening and are obtained either by rattling the atoms at random or by selecting snapshots from millions of molecular dynamics (MD) steps.
In this work, we show that MD sampling can be replaced by a single configuration per material, which we generate with the one-shot frozen-phonon method.
The atoms of each material are displaced along all phonon modes at once, at a temperature set from its own phonon spectrum.
Using this method, we construct the FiTPES dataset and train a MACE model on it from scratch.
To illustrate its use in materials discovery, we test the model on unrelaxed structures from the generative model MatterGen and compare it with the MatPES model, a model fine-tuned on MD-sampled configurations.
We find that both models are of comparable accuracy for energies, forces and stresses, relax most structures to the DFT minimum and reproduce DFT vibrational frequencies.
The FiTPES model reaches this accuracy after training from scratch on a single configuration per material, which enables the fast generation of training data for uMLIPs.
\end{abstract}

\maketitle

\section{Introduction}

Density functional theory (DFT) calculations coupled with machine learning interatomic potentials (MLIPs) are fast becoming the workhorse of large-scale atomistic simulations in chemistry and materials science.\cite{Behler2021,Shapeev2016,Batatia2022}
These MLIPs are trained on DFT calculations and reproduce their energies and forces at a small fraction of the computational cost.
This decrease in cost has made it possible to predict properties such as melting points,\cite{Jung2023} self-diffusion constants,\cite{Ou2024} phase stability\cite{merchant2023scaling} and activation barriers\cite{Schreiner2022} at first principles accuracy.
Recent efforts have extended MLIPs to span most elements of the periodic table.\cite{Chen2022,Deng2023,Batatia2024}
These so-called universal MLIPs (uMLIPs)\cite{li2026dpa4,zhou2026matris,yin2025alphanet,yang2024mattersim,Deng2023,Chen2022,zhang2026graph,yan2503materials,Takamoto2022,Wood2025uma} are trained on databases containing millions of DFT calculations.\cite{allam2026aqcat25,chanussot2021open,tran2023open,merchant2023scaling,barros2026open}

The accuracy of a uMLIP is bound to the configurations contained in its training database.\cite{barros2026open,Kaplan2025,Deng2024}
Databases such as the Materials Project\cite{jain2013commentary} and Alexandria\cite{schmidt2023machine} are dominated by relaxed, zero-temperature ($T = 0$~K) structures and the intermediate steps of their relaxations, which are often constrained by the symmetry of the initial structure.\cite{Deng2023,Deng2024}
uMLIPs trained on such data underestimate the forces that arise when atoms move away from their equilibrium positions.\cite{Deng2024}
This underestimation, known as potential softening, makes chemical bonds appear too soft and leads to underestimated surface energies, defect formation energies and vibrational frequencies.\cite{Deng2024,Kaplan2025}

\begin{figure*}[tp]
    \centering
    \includegraphics{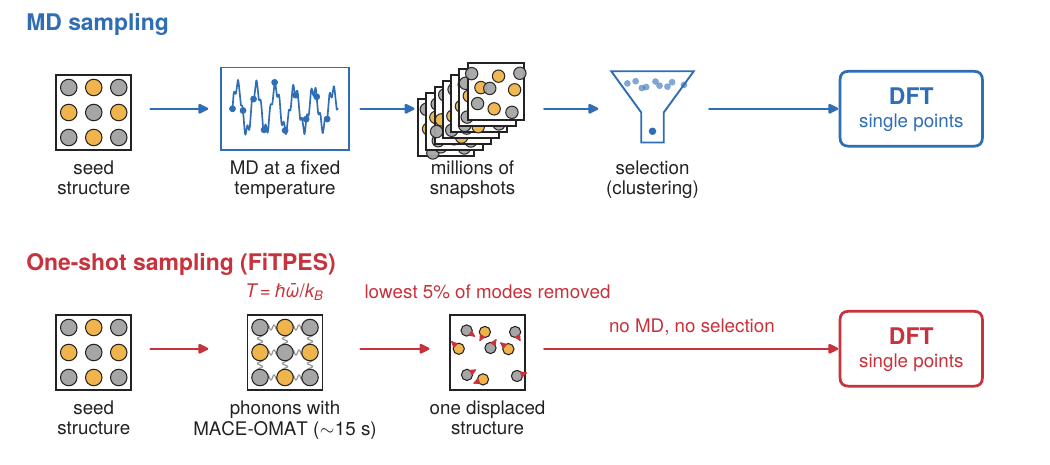}
    \caption{Comparison of MD sampling (top) with one-shot sampling, as used for FiTPES (bottom).
    In MD sampling, MD is run with a universal potential at a fixed temperature, and the configurations for DFT are selected from the resulting snapshots.
    In one-shot sampling, the phonons of each seed structure are computed with MACE-OMAT, and a single displaced configuration is generated at the temperature $T = \hbar\bar{\omega}/k_B$ (Eq.~\eqref{eq:temperature}), with the lowest 5\% of modes removed.}
    \label{fig:routes}
\end{figure*}

To avoid potential softening, a uMLIP must also be trained on configurations away from equilibrium.
Recent databases provide such configurations either from the first relaxation steps of unrelaxed candidate structures selected by active learning (MP-ALOE)\cite{kuner2025mp} or by sampling structures at finite temperature.
The simplest way to obtain such structures is to rattle the atoms, i.e.\ to displace them at random, often together with a strain of the cell, as in OMat24.\cite{barros2026open}
A more physical alternative is finite-temperature molecular dynamics (MD), which follows the collective motion of the atoms and is used in the Materials Potential Energy Surface (MatPES) and MatterSim datasets.\cite{Kaplan2025,yang2024mattersim}
Since \textit{ab-initio} MD is too expensive across the periodic table, MatPES runs MD with a pre-trained uMLIP and selects $\sim$435,000 configurations for DFT from $\sim$281 million snapshots.\cite{Kaplan2025,Qi2024}

Neither of these routes to generating finite-temperature structures is ideal.
Rattling displaces each atom independently of its neighbours.
The resulting configurations therefore do not reflect the collective vibrations of the material.
The rattling amplitude is also chosen by hand rather than set by the stiffness of the material.
At large amplitudes, atoms can end up unphysically close to one another.
MD sampling avoids these problems and is effective against potential softening, but it requires the choice of a temperature, a run length and a sampling interval.
MD also generates millions of snapshots, from which a selection step must remove the correlated ones.

In this work, we show that MD sampling can be replaced by a single configuration per material, generated with the one-shot frozen-phonon method,\cite{Zacharias2016,Zacharias2020,Karsai2018} without loss in the quality of the finite-temperature training data.
The one-shot method displaces atoms along all phonon modes at once.
The amplitudes are chosen such that one configuration reproduces the thermal average of the harmonic ensemble.
Using this method, we construct the \textbf{Fi}nite-\textbf{T}emperature \textbf{P}otential \textbf{E}nergy \textbf{S}urface (FiTPES) dataset across 64 elements.
Our approach has three advantages: (1) the atoms move collectively, as in MD, but neither MD nor a selection step is needed, (2) the phonons are computed with a pre-trained uMLIP in seconds, and (3) the temperature is set from the phonon spectrum of each material.
To assess the quality of FiTPES, we train a MACE model\cite{Batatia2022} on it and compare it with a MACE model trained on MatPES, an MD-sampled dataset.
To test both models as far as possible out of sample, we use new crystal structures proposed by the generative model MatterGen.\cite{Zeni2025}
In a materials discovery workflow, a uMLIP relaxes and screens such structures before any DFT calculation.
Since the generated structures are unrelaxed, they probe exactly the off-equilibrium forces that finite-temperature data are meant to describe.
We find that FiTPES and MatPES give comparable energies, forces, stresses, relaxed structures and vibrational frequencies.
The FiTPES model reaches this accuracy after training from scratch on 268,487 DFT calculations, without MD or a selection step.
This result suggests that one configuration per material captures much of the off-equilibrium information that a uMLIP otherwise learns from MD sampling.
The manuscript is organised as follows: we describe the generation of FiTPES and the training of the model in Section~\ref{sec:methods}.
We then compare FiTPES with MatPES in Section~\ref{sec:results}.
In Section~\ref{sec:discovery}, we test both models on the relaxations and vibrational frequencies of a materials discovery workflow.

\section{Dataset generation}
\label{sec:methods}
In this section, we describe our method to generate finite-temperature configurations of FiTPES.
Our objective is to obtain, for each seed structure, an off-equilibrium configuration that is representative of the atomic displacements at finite temperature.

Fig.~\ref{fig:routes} shows an overview of two routes to such configurations.
The established route is MD sampling (top row, blue).\cite{Kaplan2025,yang2024mattersim}
In MD sampling, MD is run with a universal potential at a fixed temperature, which produces millions of snapshots, and a selection step then picks the configurations for DFT.\cite{Qi2024}
In this work, we use one-shot sampling instead (bottom row, red).
One-shot sampling is based on the one-shot frozen-phonon method, which was developed to include the effect of temperature on electronic and optical properties with a single supercell calculation.\cite{Zacharias2016,Karsai2018}
In this method, the phonons of each seed structure are computed with a universal potential, and the atoms are displaced along all modes at once to give a single configuration, which is passed directly to DFT.
We describe the method in detail in Section~\ref{sec:one_shot}.

In the remainder of this section, we select the seed structures (Section~\ref{sec:seeding}) and generate the one-shot configurations from them (Section~\ref{sec:one_shot}).
We then describe the DFT settings (Section~\ref{sec:computational}).
Finally, we describe the training of the MACE model (Section~\ref{sec:training}) and the MatterGen test set (Section~\ref{sec:test_set}).

\begin{figure*}[tp]
    \centering
    \includegraphics{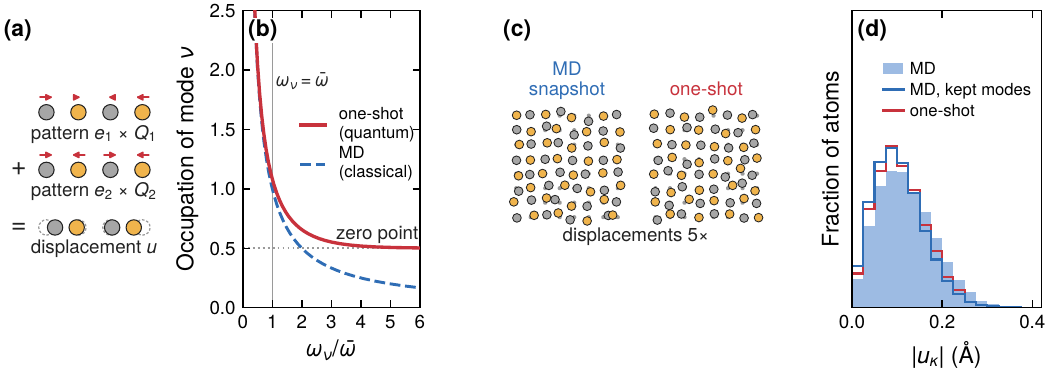}
    \caption{Schematic of one-shot sampling.
    (a) Two phonon modes of a chain of four atoms, with red arrows showing the pattern of each mode, and the displacement obtained by adding the two patterns with amplitudes $Q_1$ and $Q_2$ (dashed circles mark the equilibrium positions).
    (b) Occupation of a mode against its frequency relative to the mean frequency $\bar{\omega}$, at the one-shot temperature $T = \hbar\bar{\omega}/k_B$, from quantum statistics as used in one-shot sampling (red, $n_{\nu,T} + \frac{1}{2}$) and from classical statistics as sampled by MD (blue, dashed, $k_BT/\hbar\omega_\nu = \bar{\omega}/\omega_\nu$); the dotted line marks the zero-point occupation of $\frac{1}{2}$, and the vertical line a mode at the mean frequency.
    (c) Snapshot from a classical MD trajectory (left, blue) and one-shot configuration (right, red) of a two-dimensional model crystal of 64 atoms with the masses of Na (yellow) and Cl (grey), both at $T = \hbar\bar{\omega}/k_B$, with the lowest 5\% of the modes removed in the one-shot configuration; the small grey dots mark the equilibrium positions, and the displacements are enlarged five times.
    (d) Distribution of the atomic displacements $|u_\kappa|$ over 200 one-shot configurations with independent random signs (red), over 200 snapshots of the MD trajectory (light blue), and over the same snapshots restricted to the modes kept in one-shot sampling (blue).}
    \label{fig:one_shot}
\end{figure*}

\subsection{Seeding structures}
\label{sec:seeding}
We randomly sample primitive and conventional unit cells from the Materials Project (47,153 structures) and the Alexandria database (1,009,577 structures) to construct our foundational dataset. 
These initial structures contain at most 24 atoms and lie within 0.2~eV/atom of the convex hull.
We exclude structures containing noble gases, Tc, lanthanides other than La and Ce, and elements heavier than Bi, so that the dataset covers 64 elements.
Since these primitive cells are too small to capture long-range vibrational modes, we expand them into supercells containing at least 64 atoms.
Each supercell is constructed by repeatedly extending the cell along its shortest lattice vector until this minimum is reached, which gives supercells of 64--126 atoms.
This minimum size constraint ensures adequate spatial volume and numerical convergence for subsequent phonon calculations.

\subsection{Finite-temperature structure generation}
\label{sec:one_shot}
The aim of one-shot sampling is to generate a single configuration that looks like a typical snapshot of the material at a temperature $T$.
We generate this configuration with the one-shot frozen-phonon method,\cite{Zacharias2016,Zacharias2020,Karsai2018} which we illustrate in Fig.~\ref{fig:one_shot} and describe in this section.

The method describes the displacements of the atoms in terms of the phonon modes of the supercell.
Fig.~\ref{fig:one_shot}(a) illustrates this idea for a chain of four atoms of two elements (grey and yellow).
In the first mode, all atoms move towards the centre of the chain, the outer atoms more than the inner ones (red arrows, top row).
In the second mode, neighbouring atoms move towards each other in pairs (red arrows, middle row).
Adding the two patterns, each multiplied by its amplitude, gives the displaced chain (bottom row), in which the dashed circles mark the equilibrium positions.
In general, any small displacement is a sum of the mode patterns, each with its own amplitude,
\begin{equation}
u_{\kappa\alpha} = \sum_{\nu} \left(\frac{M_p}{M_\kappa}\right)^{1/2} e_{\kappa\alpha,\nu}\, Q_{\nu}
\label{eq:modes}
\end{equation}
\noindent where $u_{\kappa\alpha}$ is the displacement of atom $\kappa$ along the Cartesian direction $\alpha$, $e_{\kappa\alpha,\nu}$ is the pattern of mode $\nu$ and $Q_\nu$ is a single number that gives the amplitude of this pattern.
The factor $(M_p/M_\kappa)^{1/2}$, where $M_\kappa$ is the mass of atom $\kappa$ and $M_p$ is the proton mass, ensures that heavy atoms move less than light atoms.
It appears because the patterns $e_{\kappa\alpha,\nu}$ are the eigenvectors of the mass-weighted dynamical matrix, and we express the amplitudes $Q_\nu$ in units of a proton-mass oscillator, so that $Q_\nu$ has the dimension of a length.

The patterns $e_{\kappa\alpha,\nu}$ and their frequencies $\omega_\nu$ are fixed by the material.
We obtain them by diagonalising the dynamical matrix of each supercell, which we compute from the interatomic force constants using finite differences.
To make this step inexpensive, we compute the forces with the pre-trained MACE-OMAT potential\cite{Batatia2022,barros2026open} instead of DFT.
In the harmonic approximation, each mode then behaves as an independent oscillator, and only the amplitudes $Q_\nu$ change with temperature.

In thermal equilibrium, the amplitude of each mode of this oscillator fluctuates around zero with a Gaussian distribution.
Since each mode is a quantum harmonic oscillator, the variance of this distribution is given by,
\begin{equation}
\sigma_{\nu,T}^2 = \frac{\hbar}{2 M_p \omega_\nu} \left( 2 n_{\nu,T} + 1 \right)
\label{eq:sigma}
\end{equation}
\noindent where $n_{\nu,T} = 1/(e^{\hbar\omega_\nu/k_BT} - 1)$ is the Bose-Einstein occupation of mode $\nu$ and $k_B$ is Boltzmann's constant.
The term $2n_{\nu,T}$ describes the thermal motion of the mode, and the term 1 describes its zero-point motion, which remains at $T = 0$.

Fig.~\ref{fig:one_shot}(b) compares how strongly the one-shot method and classical MD occupy a mode as a function of its frequency, at the temperature used in one-shot sampling, $T = \hbar\bar{\omega}/k_B$ (Eq.~\eqref{eq:temperature}), for which $\hbar\omega_\nu/k_BT = \omega_\nu/\bar{\omega}$.
The occupation is the mean energy of the mode in units of $\hbar\omega_\nu$, and it sets the amplitude with which the mode is displaced.
The one-shot method uses quantum statistics, in which the occupation is $n_{\nu,T} + \frac{1}{2}$ (red, Eq.~\eqref{eq:sigma}).
Classical MD instead treats the nuclei as classical particles, so that by equipartition each mode carries a mean energy of $k_BT$, i.e.\ an occupation of $k_BT/\hbar\omega_\nu$ (blue, dashed).

For modes much softer than the mean ($\omega_\nu \ll \bar{\omega}$), both occupations agree.
For modes stiffer than the mean (right of the vertical line), the classical occupation goes to zero, while the quantum occupation levels off at the zero-point value of $\frac{1}{2}$ (grey, dotted).
Classical MD therefore hardly displaces the atoms along the high-frequency modes, so that these modes are sampled poorly.
The one-shot method instead displaces the atoms along every mode by at least its zero-point motion.
The resulting configurations are therefore better suited to describe the quantum statistics of the nuclei.

MD and the one-shot method also differ in how they sample the distribution of the mode amplitudes.
MD uses many snapshots along a trajectory.
In the harmonic approximation, the amplitude $Q_\nu$ of every mode varies at random from snapshot to snapshot, following a Gaussian distribution with the classical variance.
Beyond the harmonic approximation, MD also captures anharmonic effects, which make this distribution deviate from a Gaussian.
The one-shot method instead uses a single configuration.
Rather than drawing each amplitude at random, it displaces every mode by exactly one standard deviation of Eq.~\eqref{eq:sigma},
\begin{equation}
Q_\nu = s_\nu\, \sigma_{\nu,T}
\label{eq:one_shot}
\end{equation}
\noindent where $s_\nu = \pm 1$ is a sign.
Inserting Eq.~\eqref{eq:one_shot} into Eq.~\eqref{eq:modes} gives the displacement of every atom in a single configuration.
Ref.~\onlinecite{Zacharias2016} showed that this configuration reproduces thermal averages of properties to second order in the displacements, since the remaining error terms carry mixed signs and cancel in large supercells.
In their method, the modes are sorted by frequency, the sign of each eigenvector is fixed and the signs $s_\nu$ alternate.
In this work, we apply the implementation in the Vienna \textit{ab-initio} Simulation Package (VASP).\cite{Kresse1993,Kresse1996a,Kresse1996b,Karsai2018}
This implementation also alternates the signs, but leaves the sign of each eigenvector arbitrary, so $s_\nu$ are effectively random.
Note that only the displacements of the one-shot configuration are chosen in the harmonic approximation.
The DFT energies and forces of the displaced configuration contain the full anharmonic response of the material.
The one-shot training data therefore include anharmonic effects, and they miss only the deviation of the amplitude distribution from a Gaussian, which MD samples.

For training data, the most important property of the one-shot configuration is that it represents a typical thermal snapshot.
Fig.~\ref{fig:one_shot}(c) illustrates this property for a two-dimensional model crystal of 64 atoms with the masses of Na (yellow) and Cl (grey), connected by harmonic springs (see Section~VIII of the Supporting Information for details).
The left configuration is a snapshot from a classical MD trajectory of the same crystal at the same temperature (blue).
The right configuration is the one-shot configuration at the same temperature (red).

By eye, the two configurations cannot be told apart.
Fig.~\ref{fig:one_shot}(d) compares the atomic displacements over 200 one-shot configurations, each with its own random signs (red), with the displacements over 200 MD snapshots (light blue).
MD has a slightly longer tail, since it also displaces the atoms along the soft modes that one-shot sampling removes.
Restricted to the same modes (blue), the MD distribution and the one-shot distribution coincide, with 1.2\% of the displacements above 0.25~\AA\ in both.
Since each atom takes part in many modes, the individual mode amplitudes average out, and every atom is displaced by a typical thermal amount.
A single one-shot configuration is therefore as representative of the thermal ensemble as a single MD snapshot, and it also includes the zero-point motion that classical MD misses.
Consecutive MD snapshots are strongly correlated, so that MD requires a selection step, while the one-shot method builds a single typical snapshot directly.

We make two modifications to the one-shot method.
First, instead of using a fixed temperature for all materials, we set the temperature of each supercell from its own phonon spectrum,
\begin{equation}
T = \frac{\hbar \bar{\omega}}{k_B}
\label{eq:temperature}
\end{equation}
\noindent where $\bar{\omega}$ is the mean of the real eigenfrequencies of the supercell.
With this choice, the amplitude of each mode depends only on its frequency relative to the mean, $\omega_\nu/\bar{\omega}$, so that all materials are sampled in the same way.
A fixed temperature would instead displace the atoms of soft materials much more than the atoms of stiff materials.
The temperature is then fixed by a single factor between $k_BT$ and $\hbar\bar{\omega}$, which we set to one for all materials.
A factor of two or one half would give larger or smaller displacements, in the same way as a higher or lower temperature in MD.
Second, we remove the lowest 5\% of the modes.
The amplitudes of these low-frequency modes grow without bound as their frequency approaches zero, so that they would bring atoms unphysically close to one another.
Note that modes far above $\bar{\omega}$, such as the stretching modes of stiff bonds, are displaced by little more than their zero-point motion (Eq.~\eqref{eq:sigma}).
We return to this point in Section~\ref{sec:high_force_error}.
For each supercell, we generate a single displaced configuration.

\subsection{Computational settings}
\label{sec:computational}

All DFT calculations are performed with VASP (version 6.5.1) using the projector augmented-wave (PAW) method \cite{Blochl1994,Kresse1999} with the PAW-PBE potentials recommended by VASP and the PBE exchange--correlation functional \cite{Perdew1996}.
All calculations in this work are run through the Python plugin infrastructure of VASP.\cite{vijay2026vaspplugins}
The plugins evaluate the machine-learned models within VASP, i.e.\ MACE-OMAT for the phonon calculations of Section~\ref{sec:one_shot} and the FiTPES and MatPES models for the relaxations and phonon calculations of Section~\ref{sec:discovery}.
We use a plane-wave cutoff of 520~eV, consistent with Materials Project defaults, a $k$-point spacing of 0.25~\AA$^{-1}$, and a Gaussian smearing of the electronic occupations with a width of 0.1~eV.
All calculations use accurate precision, aspherical gradient corrections inside the PAW spheres, and projection operators evaluated in real space (LREAL = Auto).
Relaxations of the test structures use a conjugate-gradient algorithm and stop when all forces are below 0.01~eV/\AA, and vibrational frequencies are obtained by central finite differences with displacements of 0.015~\AA.
Electronic self-consistency is converged to $10^{-8}$~eV for all test-set calculations and for the non-magnetic training configurations, and to $10^{-6}$~eV for the magnetic training configurations.
No Hubbard-$U$ correction is applied, so that all configurations are described by the same functional.
This choice gives a single, consistent potential energy surface across the dataset.
It also avoids mixing PBE and PBE+$U$ energies, which would require empirical corrections to make the energies of different compounds comparable.
In contrast to MPtrj and OMat24, which contain a mixture of PBE and PBE+$U$ data, MatPES also uses PBE without a Hubbard-$U$ correction.\cite{Kaplan2025}
Both datasets are therefore computed with the same functional, while the plane-wave cutoff and $k$-point spacing of MatPES differ from ours (680~eV and 0.22~\AA$^{-1}$, respectively), and MatPES uses a different list of PAW potentials.\cite{Kaplan2025}

We split the generated structures into magnetic and non-magnetic categories based on their ground-state configuration in the Materials Project and Alexandria databases.
Non-magnetic structures are computed without spin polarisation.
For magnetic structures, we perform spin-polarised calculations and screen collinear spin configurations with an initial moment magnitude of 3.0~$\mu_B$ per magnetic site using $\Gamma$-point-only calculations.
For structures with up to four magnetic sites, we consider all collinear arrangements of the moments.
For larger structures, we consider the ferromagnetic and an antiferromagnetic arrangement.
A non-magnetic configuration is included in all cases.
The screening ranks the candidate configurations by non-self-consistent $\Gamma$-point calculations that start from a superposition of atomic charge densities.
A self-consistent $\Gamma$-point calculation of the lowest-energy configuration then provides the charge density that initialises the calculation on the full $k$-point mesh.
This screening strategy enables an efficient treatment of magnetic structures.
All calculations are single-point evaluations, and none of the structures are relaxed with our settings.
Calculations that do not reach the electronic convergence criterion within the maximum number of self-consistent field steps are excluded from the dataset.

In addition to the displaced supercells, we compute a separate set of zero-Kelvin configurations.
These zero-Kelvin configurations are unit cells (1--24 atoms) sampled from the Materials Project and Alexandria databases with the same criteria as above, computed without any displacement and with the same DFT settings.
The zero-Kelvin configurations are a separate sample of materials, i.e.\ they are not the seed structures of the one-shot supercells without displacements.
Only $\sim$18\% of their compositions also appear in the one-shot finite-temperature configurations, so that the two splits largely cover different materials.
Because the parent structures were relaxed with different settings (e.g.\ GGA+$U$ in the Materials Project), the zero-Kelvin configurations carry residual forces, with a root-mean-square value of 0.12~eV/\AA.

We remove all configurations in which the force on any atom is 4~eV/\AA\ or larger.
This force cap removes six zero-Kelvin configurations, all of which contain stiff covalent bonds such as N--N, N--O, P--O, B--O and S--O.
The final FiTPES dataset contains 268,487 configurations, of which 174,347 are one-shot finite-temperature configurations and 94,140 are zero-Kelvin configurations.

\subsection{Model training}
\label{sec:training}
To assess the quality of FiTPES as training data, we train a MACE model\cite{Batatia2022} from scratch on the FiTPES dataset using the \verb|mace| code (v0.3.15).
No pre-trained weights are used, so that the model learns only from the configurations described above.

The model consists of two message-passing layers with 128 scalar and 128 vector channels per atom (hidden irreps \verb|128x0e+128x1o|).
The atomic environments are expanded in spherical harmonics up to $l_{\mathrm{max}} = 3$, and the messages are constructed with a correlation order of 3, i.e.\ with up to four-body terms in each layer.
Interatomic distances within a cutoff radius of 5.0~\AA\ are expanded in eight Bessel functions multiplied by a polynomial cutoff envelope and passed through a radial multilayer perceptron with three hidden layers of 64 units.
The training set contains 64 elements, with an average of 22.3 neighbours per atom within the cutoff radius.

The model is trained by minimising a weighted sum of the mean squared errors of the energies per atom, the forces and the stresses, with weights $\lambda_E$, $\lambda_F$ and $\lambda_S$, respectively.
All three terms include both the one-shot finite-temperature and the zero-Kelvin configurations.

The parameters are optimised with the AMSGrad variant\cite{Reddi2018} of the Adam optimiser\cite{Kingma2015} with a batch size of 64, an initial learning rate of 0.01 and a weight decay of $5\times10^{-7}$.
The learning rate is kept constant during the first stage, and gradients are clipped at a norm of 10.
An exponential moving average of the weights with a decay of 0.99 is used for evaluation.
Training is carried out in two stages, following the standard MACE protocol.
In the first stage, the weights are $\lambda_E = 1$, $\lambda_F = 100$ and $\lambda_S = 1$.
In the second stage, which covers the final 15 epochs, the energy and stress weights are increased to $\lambda_E = 1000$ and $\lambda_S = 10$ and the learning rate is lowered to 0.001.
This second stage refines the total energies once the forces are converged.

To monitor training, we hold out $\sim$5\% of the compositions as a validation set.
The split is made by reduced chemical formula, so that no composition appears in both the training set (255,194 configurations) and the validation set (13,293 configurations).
The model is trained for 100 epochs, with energies, forces and stresses included from the first epoch.
All calculations are performed in double precision on four NVIDIA A100 GPUs with data parallelism and the cuEquivariance kernels, and the training takes $\sim$6~h.
The final model is the second-stage model with the lowest validation loss. 
The final model has root-mean-square errors on the validation set of 20.0~meV/atom for the energies, 79.3~meV/\AA\ for the forces and 5.1~meV/\AA$^3$ for the stresses.
The second stage lowers the energy error from 56.9 to 20.0~meV/atom, while the force error increases slightly from 75.4 to 79.3~meV/\AA\ (see Section~VI of the Supporting Information for the errors against epoch).
We use this second stage model for all benchmarks in Sections~\ref{sec:results} and \ref{sec:discovery}, where it is evaluated on the independent MatterGen test set described in Section~\ref{sec:test_set}.

\subsection{Test set generation}
\label{sec:test_set}
\begin{table*}[t]
    \caption{Generation of the MatPES and FiTPES datasets.
    Both datasets are labelled with single-point PBE calculations.
    The MatPES entries are taken from Refs.~\onlinecite{Kaplan2025,Qi2024}.}
    \label{tab:generation}
    \begin{ruledtabular}
    \begin{tabular}{lcc}
        & MatPES & FiTPES \\
        \hline
        Sampling & MD with a uMLIP & one-shot displacement \\
        Temperature & 300~K for all materials & $\hbar\bar{\omega}/k_B$ per material \\
        Configurations before DFT & $\sim$281 million & one per material \\
        Selection step & clustering & none \\
        Sampling parameters & \parbox[t]{3.6cm}{\centering temperature, run length, sampling interval, selection} & \parbox[t]{3.6cm}{\centering temperature factor, fraction of truncated modes} \\
        DFT configurations & $\sim$435,000 & 268,487 \\
    \end{tabular}
    \end{ruledtabular}
\end{table*}

To test FiTPES as it would be used in a materials discovery workflow, we construct a test set from new structures generated by MatterGen.\cite{Zeni2025}
MatterGen is a diffusion-based generative model that proposes stable, compositionally diverse crystal structures across the periodic table.\cite{Zeni2025}
We train MatterGen from scratch on the 28,496 Materials Project structures of the zero-Kelvin set (Section~\ref{sec:computational}).
We use the GemNet-T denoiser with a hidden dimension of 32, a batch size of 8 and a learning rate of $10^{-4}$, and train for 50 epochs.
We then sample 1,000 structures without property conditioning and use them as generated, i.e.\ without relaxation.
These structures have distorted bond lengths and strained cells, and the forces on their atoms reach $\sim$4~eV/\AA\ (Fig.~\ref{fig:force_distribution}), as in a high-throughput discovery workflow.

From the generated structures, we remove (1) structures with unphysical geometries, (2) structures with a repeated composition, (3) structures whose relaxation does not converge, and (4) structures with a DFT force above 4~eV/\AA\ on any atom, the same force cap as for the training data.
The final test set contains 962 structures, which are computed with the DFT settings of Section~\ref{sec:computational}.
Since MatterGen is trained on part of our zero-Kelvin data, some test structures resemble training structures, i.e.\ 36\% of them share their composition with a FiTPES configuration (17\% with a MatPES-PBE structure), and 15\% match a zero-Kelvin training structure.
The difference between the two models is the same on the test structures whose composition is in neither training set (see Section~IX of the Supporting Information).
For the magnetic test structures, the spin-polarised calculations use the magnetic screening of Section~\ref{sec:computational} and start from its lowest-energy configuration.
For 341 test structures, we also compute the DFT dynamical matrix at the DFT-relaxed structure (Section~\ref{sec:phonons}).
This subset is not random: it contains only structures whose formulas sort alphabetically before Hg$_4$Li$_2$Tl$_2$, so that it over-represents elements early in the alphabet and contains no Mn (see Section~IV of the Supporting Information).

\section{Performance benchmark}
\label{sec:results}
In this section, we compare FiTPES with the MD-sampled MatPES dataset and the models trained on them.
MatPES is the natural reference for FiTPES.
Both datasets contain finite-temperature configurations computed with PBE, but MatPES obtains them from MD, while FiTPES obtains them from one-shot sampling.
A comparison of the two therefore tests whether one-shot sampling can replace MD sampling.

We first compare the generation of the two datasets (Section~\ref{sec:generation}).
We then compare the elemental composition and the forces of FiTPES with the elemental composition and the forces of the MatterGen test set (Sections~\ref{sec:elements} and \ref{sec:forces}). 
Finally, we compare the FiTPES model with the MatPES model, i.e.\ the publicly released MACE foundation model \texttt{MACE-matpes-pbe-omat-ft},\cite{Batatia2022,Batatia2024} which was obtained by fine-tuning the MACE-OMAT-0 model, trained on OMat24,\cite{barros2026open} on the PBE subset of MatPES.\cite{Kaplan2025}
We choose this model as the reference because it is a widely used, publicly available model whose fine-tuning data are sampled with MD, not to compare the size of the training data.
Note that the two models differ in their training, i.e.\ the FiTPES model is trained from scratch on 268,487 configurations, while the MatPES model is pre-trained on OMat24 before the fine-tuning.
Our comparison therefore does not separate the contributions of the pre-training and of the MD-sampled fine-tuning data to the accuracy of the MatPES model.
Both models are compared against DFT as the reference.
We compare the energies, forces and stresses of both models on the unrelaxed test structures (Sections~\ref{sec:efs} and \ref{sec:high_force_error}).
Relaxations and vibrational frequencies are treated separately in Section~\ref{sec:discovery}.

\subsection{One-shot sampling replaces MD and selection with a single calculation}
\label{sec:generation}
\begin{figure*}[t]
    \centering
    \includegraphics{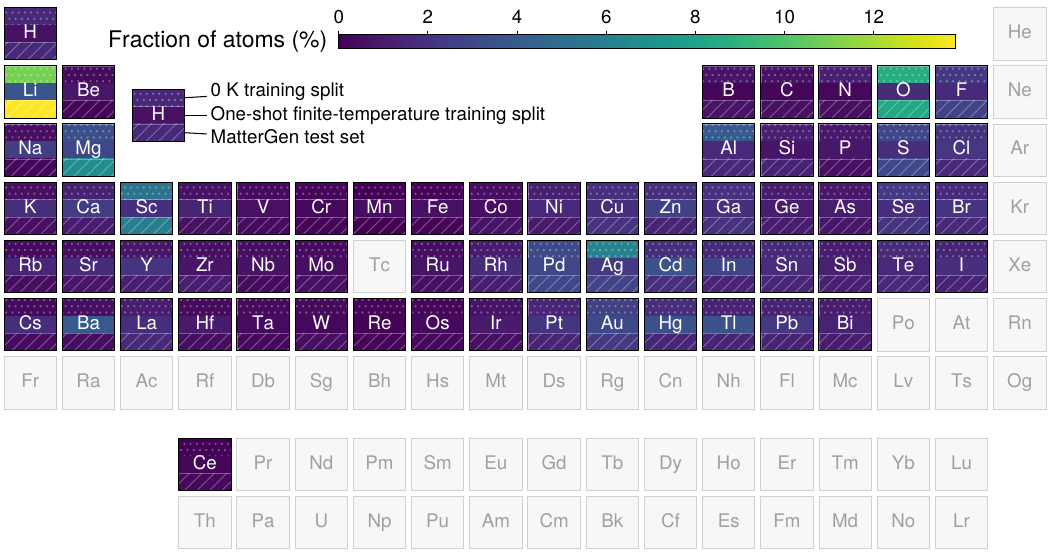}
    \caption{Elemental abundance across the dataset splits.
    Each element tile is divided into three bands: 0~K training split (top, dotted hatching), one-shot finite-temperature training split (middle, solid) and MatterGen test set (bottom, striped hatching).
    The colour gives the fraction of atoms of each element within a split, from 0 (dark purple) to 13.8\% (yellow; Li in the test set).
    Elements absent from all splits are shown in grey.}
    \label{fig:periodic_table_distribution}
\end{figure*}

Table~\ref{tab:generation} compares the generation of MatPES and FiTPES step by step.
Both datasets are labelled with single-point PBE calculations, so that the two approaches differ only in the choice of configurations for DFT.
The first two rows of Table~\ref{tab:generation} describe the sampling.
MatPES runs MD with a universal potential at 300~K for every material.\cite{Kaplan2025}
FiTPES instead displaces each supercell once along its phonon modes (Section~\ref{sec:one_shot}), at a temperature $\hbar\bar{\omega}/k_B$ set by the phonon spectrum of the material.
With this choice of temperature, stiff materials with high phonon frequencies are sampled at a higher temperature than soft materials, whereas MD at 300~K samples all materials at the same temperature.

The next two rows describe the selection.
MD produces far more snapshots than can be labelled with DFT, so MatPES selects $\sim$435,000 configurations from $\sim$281 million snapshots with a clustering-based sampling scheme.\cite{Kaplan2025,Qi2024}
In FiTPES, every generated configuration is labelled, and no selection step is required.
The only calculation before DFT is one phonon calculation per material with MACE-OMAT, which typically takes $\sim$15~s per structure.

The fifth row lists the parameters that must be chosen in each approach.
Both approaches require a temperature, i.e.\ 300~K for MatPES and the factor between $k_BT$ and $\hbar\bar{\omega}$ for FiTPES (Eq.~\eqref{eq:temperature}).
In addition, MD sampling requires a run length, a sampling interval and the settings of the selection step.
FiTPES requires only the fraction of truncated low-frequency modes, which we fix at the lowest 5\% for all materials.

The last row gives the size of both datasets.
FiTPES contains 268,487 configurations (174,347 one-shot finite-temperature and 94,140 zero-Kelvin configurations), i.e.\ 38\% fewer than MatPES.
Note that the one-shot configurations are supercells of 64--126 atoms, whereas most MatPES structures are small cells with 9 atoms on average.
FiTPES therefore contains about four times more atoms than MatPES (15.0 and 3.9 million), and each of its DFT calculations is more expensive.
The advantage of one-shot sampling lies instead in the generation of the configurations, which needs neither MD trajectories nor a selection step.

\subsection{FiTPES spans 64 elements of the periodic table}
\label{sec:elements}
Before comparing the models, we compare the chemistry of the test set with the chemistry of the training data.
This check serves two purposes.
First, errors on elements that are absent from the training data would reflect missing chemistry rather than the quality of the sampling.
Second, differences in the abundance of an element between training and test data help to explain where the model errors are largest (Section~\ref{sec:high_force_error}).

To make this comparison, we compute the fraction of atoms of each element in the three splits used in this work, i.e.\ the 0~K training split, the one-shot finite-temperature training split and the MatterGen test set.
Fig.~\ref{fig:periodic_table_distribution} shows these fractions on the periodic table.
Each element tile is divided into three horizontal bands, i.e.\ the 0~K training split (top, dotted), the one-shot finite-temperature training split (middle, solid) and the test set (bottom, striped), as shown in the key above the transition metals.
The colour of a band gives the fraction of atoms of that element within the split, from dark purple for rare elements through blue and green to yellow for the most abundant element (Li in the test set, 13.8\%).
Elements that are absent from all three splits are shown in grey.

We find that all three splits cover the same 64 elements, so that every element in the test set is also present in the training data.
The splits differ in their relative abundances.
Li and Mg are enriched in the test set ($\sim$14\% and $\sim$7\%, respectively) compared with either training split.
O makes up $\sim$8.5\% of the 0~K training split and the test set, but only $\sim$2\% of the one-shot finite-temperature training split.
Every element of the test set is thus present in the training data, but the test set contains relatively more Li, Mg and O than the one-shot finite-temperature training split.
We return to the low O content of the one-shot finite-temperature training split in Section~\ref{sec:high_force_error}.

Since the FiTPES seed structures are randomly sampled from the Materials Project and Alexandria databases, we also verify that this random sampling preserves the chemical coverage of the parent databases.
Fig.~S1 uses the same representation, with the three bands of each tile showing FiTPES (top, dotted), Alexandria (middle, solid) and the Materials Project (bottom, striped).
All three span the same 64 elements, since noble gases, Tc, lanthanides other than La and Ce, and elements heavier than Bi are excluded when sampling the seed structures (Section~\ref{sec:seeding}).
The main difference in relative abundance is oxygen, which makes up $\sim$26\% of the Materials Project but only $\sim$6\% of Alexandria and $\sim$2\% of FiTPES.
FiTPES thus retains the full chemical breadth of its parent databases without inheriting the strong oxide bias of the Materials Project.

\subsection{One-shot displacements sample forces far from equilibrium}
\label{sec:forces}
\begin{figure}[htbp]
    \centering
    \includegraphics{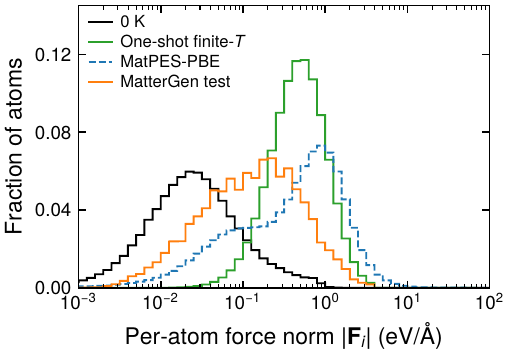}
    \caption{Distribution of the force on each atom, $|\mathbf{F}_i|$, in the 0~K training split (black), the one-shot finite-temperature training split (green), the MatPES-PBE training data\cite{Kaplan2025} (blue, dashed) and the MatterGen test set (orange).
    The bins are 0.1 decade wide, and each curve gives the fraction of atoms in each bin.
    In the 0~K split, 22\% of the atoms lie below the plotted range (20\% sit on symmetric sites with a force below $10^{-5}$~eV/\AA), as do 6\% of the MatPES atoms.}
    \label{fig:force_distribution}
\end{figure}

\begin{figure*}[t]
    \centering
    \includegraphics{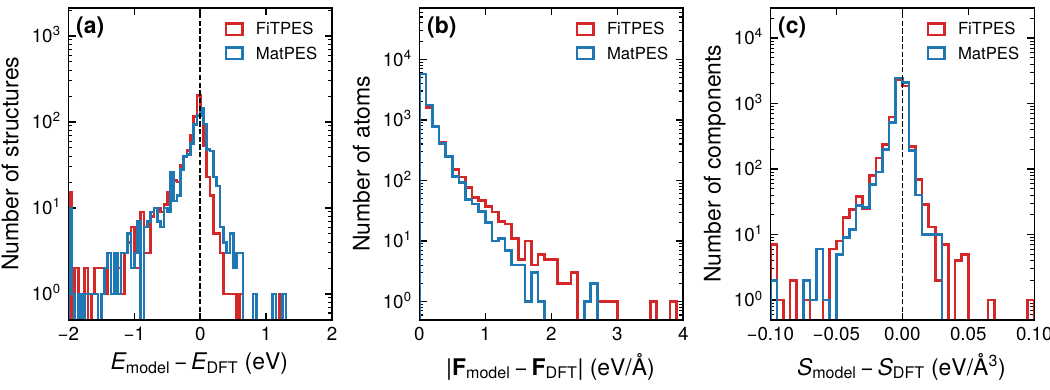}
    \caption{Errors of FiTPES (red) and MatPES (blue) with respect to DFT for 962 test structures.
    (a) Total-energy errors $E_{\text{model}} - E_{\text{DFT}}$ per structure, for the 946 test structures without Ba (see text).
    (b) Norm of the force error on each atom, $|\Delta \mathbf{F}| = |\mathbf{F}_{\text{model}} - \mathbf{F}_{\text{DFT}}|$.
    (c) Stress-component errors $S_{\text{model}} - S_{\text{DFT}}$.
    The count axes are logarithmic. In (a) and (c), values outside the plotted range are counted in the outermost bins, while (b) includes all atoms.
    The force errors resolved by element are shown in Fig.~S2 of the Supporting Information.}
    \label{fig:error_dashboard}
\end{figure*}

The one-shot displacements are meant to expose the model to forces far from equilibrium, which are rare in databases of relaxed structures.
Fig.~\ref{fig:force_distribution} shows the distribution of the force on each atom, $|\mathbf{F}_i|$, in the two training splits, the test set and the MatPES-PBE training data, on a logarithmic axis.
The 0~K training split (black) peaks at $\sim$0.02~eV/\AA, as expected for near-equilibrium structures.
These residual forces arise because the parent structures were relaxed with settings different from ours (see Section~\ref{sec:computational}).
We find that the one-shot finite-temperature split (green) lies more than an order of magnitude higher, with a narrow peak at $\sim$0.5~eV/\AA.
It ends at 4~eV/\AA, where it is truncated by the force cap (Section~\ref{sec:computational}).
The MatPES-PBE training data (blue, dashed) have a broader distribution with a peak at $\sim$0.8~eV/\AA.
Compared with the one-shot finite-temperature split, MatPES contains more atoms close to equilibrium as well as more atoms above 1~eV/\AA\ (25\% compared with 16\%), and 1.7\% of its atoms lie above 4~eV/\AA.
The test set (orange) peaks at $\sim$0.2~eV/\AA, between the 0~K and the one-shot finite-temperature split, and 5\% of its atoms carry a force above 1~eV/\AA.
Both finite-temperature training sets therefore cover the range of forces in the test set.

\subsection{FiTPES and MatPES have comparable energy, force and stress errors}
\label{sec:efs}
\begin{figure*}[t]
    \centering
    \includegraphics{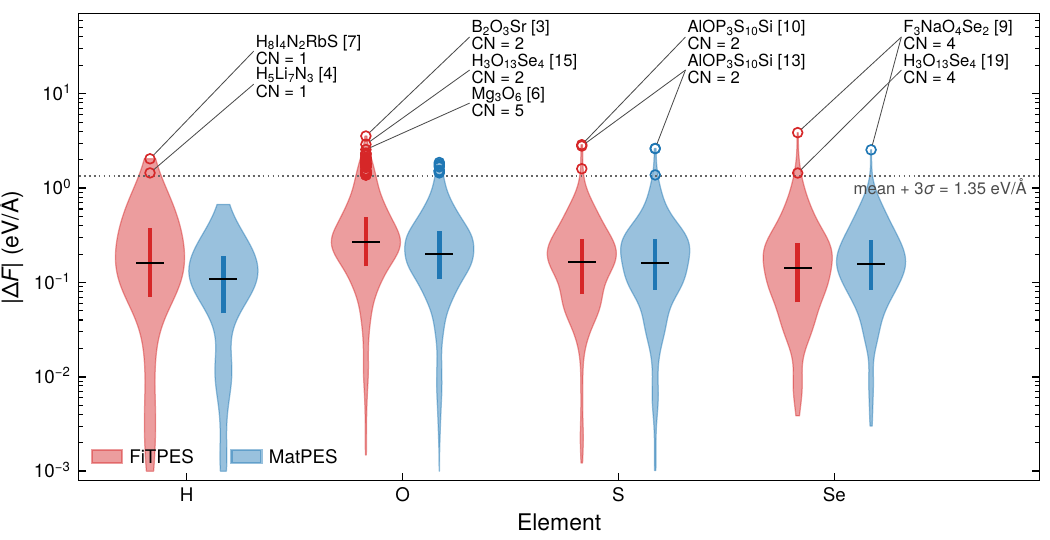}
    \caption{Distribution of the per-atom force-error magnitude $|\Delta F| = \|\mathbf{F}_{\text{model}} - \mathbf{F}_{\text{DFT}}\|$ of FiTPES (red, left) and MatPES (blue, right) for all 1,399 H, O, S and Se atoms of the test set, on a logarithmic axis.
    The vertical bar inside each violin spans the interquartile range, and the black tick marks the median; errors below $10^{-3}$~eV/\AA\ (four atoms per model) are shown at $10^{-3}$~eV/\AA.
    Open circles mark the 63 instances above the threshold of 1.35~eV/\AA\ (dotted line), i.e.\ the mean plus three standard deviations of $|\Delta F|$ over all atoms shown and both models, coloured by model.
    Up to three of the largest errors above the threshold are labelled per element by parent composition, atom index (in brackets) and coordination number.}
    \label{fig:high_force_error}
\end{figure*}

The central question of this work is whether a deterministic one-shot protocol matches the accuracy of extensive MD sampling.
To answer this question, we compare the energies, forces and stresses of the FiTPES and MatPES models on the unrelaxed test structures.
Again, MatPES is a natural baseline, since it was constructed to mitigate potential softening\cite{Deng2024} by sampling configurations from MD.\cite{Kaplan2025}

Fig.~\ref{fig:error_dashboard}(a) shows the distribution of the total-energy errors.
For this comparison, we leave out the 16 test structures that contain Ba.
The MatPES model was trained with a different PAW potential for Ba (Section~\ref{sec:computational}), which shifts its total energies by about $-1.5$~eV per Ba atom with respect to our DFT reference.
Forces and stresses are not affected by such a constant shift, so that all 962 structures are kept in Figs.~\ref{fig:error_dashboard}(b,c).
The different potentials of 12 further elements and the higher cutoff of MatPES shift its energies by smaller amounts, of up to $\sim$0.15~eV per atom of these elements, which we do not correct.
We find that both models give a sharply peaked distribution, and almost nine out of ten structures lie within 0.5~eV of DFT for both FiTPES (red) and MatPES (blue).
Both models predict energies slightly below DFT on average, by 20~meV/atom (FiTPES) and 12~meV/atom (MatPES).
The spread is slightly smaller for MatPES, with standard deviations of 0.50 and 0.42~eV and mean absolute errors of 26 and 24~meV/atom for FiTPES and MatPES, respectively.
Since both offsets are small and no large positive tail appears, they are unlikely to affect relative energies.

Fig.~\ref{fig:error_dashboard}(b) shows the norm of the force error on each atom.
Both distributions peak at small errors, with a median of 64~meV/\AA\ for FiTPES and 66~meV/\AA\ for MatPES, and 94\% and 96\% of the atoms, respectively, have an error below 0.5~eV/\AA.
The mean error is 151~meV/\AA\ for FiTPES and 129~meV/\AA\ for MatPES.
The difference lies in the tail, i.e.\ 168 atoms have an error above 1~eV/\AA\ with FiTPES, compared with 64 with MatPES.
These large errors are on light main-group elements, most strongly on O, S, Se and Si (see Fig.~S2 of the Supporting Information for the errors resolved by element).
We analyse the origin of the larger FiTPES errors on O, S, Se and H in Section~\ref{sec:high_force_error}.

Fig.~\ref{fig:error_dashboard}(c) shows the stress errors.
Both distributions are narrow and centred at zero, with about 98\% of the components within $\pm 0.025$~eV/\AA$^3$ for both models.
The mean absolute errors are 4.7~meV/\AA$^3$ for FiTPES and 3.6~meV/\AA$^3$ for MatPES.
FiTPES has a slightly longer tail towards negative errors, i.e.\ it predicts a slightly more tensile stress than DFT for a few structures, since positive stresses are compressive in the sign convention of VASP.
This tail contains only 2\% of the components, so that both models are equally suitable for shape relaxations.

\subsection{The largest force errors stem from weakly sampled stiff bonds}
\label{sec:high_force_error}
While most force errors are small (Section~\ref{sec:efs}), a few O, S, Se and H atoms show large errors.
Understanding the origin of these errors points to two direct improvements of the one-shot method.

Fig.~\ref{fig:high_force_error} shows the distribution of the force error on the H, O, S and Se atoms of the test structures that contain these elements, measured as the norm of the error vector, $|\Delta F|$.
FiTPES is less accurate than MatPES on H and O, with median errors of 0.16 vs.\ 0.11~eV/\AA\ for H and 0.27 vs.\ 0.20~eV/\AA\ for O, and a longer tail of large errors.
On S and Se, the two distributions nearly coincide (medians of 0.14--0.17~eV/\AA\ for both models).
To identify unusually large errors, we use a threshold of the mean plus three standard deviations of $|\Delta F|$ over these atoms and both models, i.e.\ 1.35~eV/\AA\ (dotted line).
This threshold is much larger than the mean force error of all atoms in Section~\ref{sec:efs} (0.15 and 0.13~eV/\AA), since it is set by the tail of the errors on the elements with the largest errors.
Only 63 errors exceed the threshold (open circles), and they occur in only 15 structures.
Most of them are on O atoms, and four out of five come from FiTPES.
The largest errors (2.5--3.9~eV/\AA) are on Se, O and S atoms in oxoanions and bridging groups, which are labelled in Fig.~\ref{fig:high_force_error}.
Further large errors occur on O atoms in Cl--O, O--H and O--O groups, and on two N--H hydrogens with FiTPES (see Section~II of the Supporting Information).

The common feature of these large errors is a short, stiff covalent bond (Se--O, S--O, B--O, O--O, O--H or N--H) at low coordination (CN $\leq 4$ for 62 of the 63 instances), rather than an ionic, metal-coordinated environment.
A decomposition by bonding environment supports this interpretation (see Section~II of the Supporting Information).
Errors are largest for oxoanion, peroxide, polyanion and hydroxyl environments, while both models are nearly indistinguishable for O$^{2-}$, S$^{2-}$, Se$^{2-}$ and H$^-$ anions coordinated only by metals (Figs.~S3 and S4).
Normalised by the DFT force, the median relative errors of FiTPES on O, S and H (0.54--0.59) lie at the upper end of the range of the other elements (0.31--0.58, Fig.~S5(c)), so the large absolute errors on these atoms largely reflect the large forces they experience in the unrelaxed structures.
FiTPES nevertheless remains less accurate than MatPES on H and O, both in absolute terms (mean per-atom errors of 0.29 vs.\ 0.14 and 0.42 vs.\ 0.28~eV/\AA, Fig.~S5(a)) and relative to the DFT force (median relative errors of 0.59 vs.\ 0.29 and 0.54 vs.\ 0.37).

We attribute the larger FiTPES errors in covalent environments to two choices in the data generation, rather than to the one-shot method itself.
First, the temperature of each supercell is set from the mean of its eigenfrequencies (Eq.~\eqref{eq:temperature}).
Modes far above this mean, such as the stretching modes of O--H, S--O and Se--O bonds, are therefore displaced by little more than their zero-point amplitude.
The stiff bonds in FiTPES are thus sampled only close to their equilibrium length, while the test structures distort them strongly (Section~\ref{sec:test_set}).
Note that this amplitude is still larger than in classical MD at the same temperature (Section~\ref{sec:one_shot}), so that the MD-sampled fine-tuning data of MatPES at 300~K do not displace these bonds more.
The advantage of the MatPES model for stiff bonds likely stems instead from its pre-training on OMat24, which contains rattled structures, whose displacements do not depend on the stiffness of the bond, and \textit{ab-initio} MD at 1000 and 3000~K.\cite{barros2026open}
Second, O makes up only $\sim$2\% of the one-shot finite-temperature training split, compared with $\sim$8.5\% of the test set (Fig.~\ref{fig:periodic_table_distribution}).
Oxoanion and hydroxide chemistries are therefore under-represented in the off-equilibrium data.
The vibrational analysis in Section~\ref{sec:phonons} supports both interpretations.

For chemistries dominated by stiff covalent bonds, such as oxoanions and hydroxides, we suggest larger amplitudes for the high-frequency modes, for example by setting the temperature from the upper end of the phonon spectrum rather than from its mean.
We also suggest including more oxygen-containing seed structures in the one-shot finite-temperature configurations, so that the composition of the off-equilibrium data matches that of the zero-Kelvin data.
Neither change requires MD or a selection step, so that each material still contributes a single configuration.

\section{Application to materials discovery}
\label{sec:discovery}
In this section, we test both models in the steps that follow a single-point evaluation in a materials discovery workflow.
Once a generative model has proposed a candidate structure, a uMLIP is used to relax it and to assess its dynamical stability from its vibrational frequencies.
Both tasks probe the potential energy surface beyond a single geometry.
We first compare the structures relaxed with both models with the structures relaxed with DFT (Section~\ref{sec:relaxation}).
We then compare the vibrational frequencies of both models with DFT (Section~\ref{sec:phonons}).

\subsection{FiTPES relaxes most structures to the same minimum as DFT}
\label{sec:relaxation}
The generative model MatterGen produces unrelaxed structures, so each candidate must be relaxed before its stability can be assessed.
The generated structures are far from equilibrium, and several local minima can lie close to their starting geometry.
Small differences between the forces of a model and of DFT can therefore steer a relaxation into a different local minimum, even when the model is accurate at the starting geometry.

To test whether both models reach the DFT minimum, we compare the structures relaxed with each model with the structure relaxed with DFT.
For each atom $i$, we take the difference $\Delta \mathbf{s}_i$ between its fractional coordinates in the model-relaxed and in the DFT-relaxed structure, wrapped into the cell.
Since the two structures may be shifted rigidly against each other, we subtract the mean difference $\langle \Delta \mathbf{s} \rangle$, i.e.\ the translation that minimises the difference.
Following the structure comparison in \verb|pymatgen|,\cite{ong2013pymatgen} we write the remaining differences in Cartesian form with the average $\bar{\mathbf{L}}$ of the two lattices, $\mathbf{d}_i = (\Delta \mathbf{s}_i - \langle \Delta \mathbf{s} \rangle)\,\bar{\mathbf{L}}$, and normalise the root-mean-square (RMS) displacement per atom by the typical interatomic distance $(\bar{V}/N)^{1/3}$,
\begin{equation}
\Delta_{\text{RMS}} = \left(\frac{N}{\bar{V}}\right)^{1/3} \sqrt{\frac{1}{N} \sum_{i=1}^{N} \left| \mathbf{d}_i \right|^2}
\label{eq:rms}
\end{equation}
\noindent where $N$ is the number of atoms in the cell and $\bar{V}$ is the volume of the average cell.
$\Delta_{\text{RMS}}$ has no units, and a value of 0.1 means that the atoms are displaced on average by a tenth of the interatomic distance and a value close to zero means that the model reaches the same local minimum as DFT.
Since the volume cancels in Eq.~\eqref{eq:rms}, $\Delta_{\text{RMS}}$ measures the arrangement of the atoms in the cell, and we report the error in the relaxed lattice separately.
All relaxations are converged to forces below 0.01~eV/\AA.

We perform three sets of relaxations.
First, we relax all 962 test structures with each model and with DFT, allowing the atomic positions as well as the cell shape and volume to change (shape relaxation).
Second, we repeat these relaxations with the cell held fixed at its initial shape for 54 high-norm structures from the first test.
These are the structures for which the first relaxation of either model ends far from the DFT structure.
We select them by the total displacement of the atoms, $\sqrt{\sum_i |\Delta \mathbf{s}_i \mathbf{L}_{\text{DFT}}|^2} > 3$~\AA, with $\mathbf{L}_{\text{DFT}}$ the lattice of the DFT structure, which corresponds to $\Delta_{\text{RMS}} \approx 0.35$ for a typical cell of ten atoms.
Of the 55 structures that meet this criterion, we leave out MoO$_7$SbTi, whose fixed-cell DFT relaxation does not converge.
Third, we relax each test structure with both models starting from the DFT-relaxed structure, which tests whether the DFT minimum is also a minimum of the model.

\begin{figure}[htbp]
        \centering
        \includegraphics{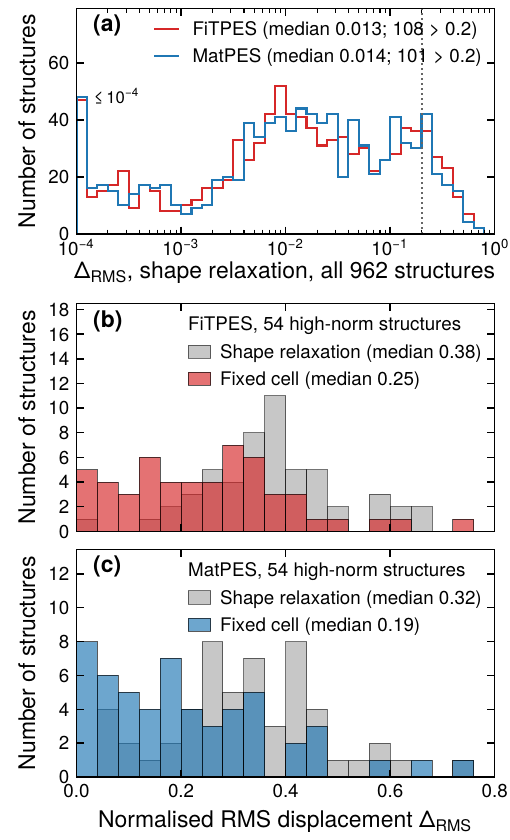}
        \caption{Distributions of the RMS displacement $\Delta_{\text{RMS}}$ (Eq.~\eqref{eq:rms}) between the model- and the DFT-relaxed structure.
        (a) Shape relaxations of all 962 test structures with FiTPES (red) and MatPES (blue), on a logarithmic axis; values below $10^{-4}$ are counted in the first bin, and the dotted line marks $\Delta_{\text{RMS}} = 0.2$.
        (b,c) The 54 high-norm test structures with shape relaxation (grey) and with a fixed cell (red and blue, respectively) for (b) FiTPES and (c) MatPES (bin width 0.04).
        The medians are given in the legends.
        The structure-by-structure comparison is shown in Fig.~S27 of the Supporting Information.}
        \label{fig:isif3_vs_isif2}
    \end{figure}

We find that both models reach the DFT minimum for most test structures.
Fig.~\ref{fig:isif3_vs_isif2}(a) shows the distribution of $\Delta_{\text{RMS}}$ after the shape relaxation of all 962 test structures with FiTPES (red) and MatPES (blue).
The two distributions nearly coincide.
For 70\% of the structures relaxed with either model, $\Delta_{\text{RMS}}$ is below 0.05, and the median $\Delta_{\text{RMS}}$ is 0.013 for FiTPES and 0.014 for MatPES.
For 162 structures, three quarters of them cells of at most four atoms, $\Delta_{\text{RMS}}$ is below $10^{-3}$ with both models.
The relaxed lattices agree with DFT to a median volume error of 1.6\% for FiTPES and 1.2\% for MatPES (see Section~VII of the Supporting Information).
A minority of the structures ends in a different arrangement, with $\Delta_{\text{RMS}} > 0.2$ (dotted line) for 108 structures with FiTPES and 101 with MatPES.
When started from the DFT-relaxed structure, both models keep it for most structures, and only 50 (FiTPES) and 32 (MatPES) structures end with $\Delta_{\text{RMS}} > 0.2$ (Fig.~S28).
The DFT minimum is therefore also a minimum of both models for most test structures, and most of the large differences after the first relaxation stem from relaxations into a neighbouring minimum from the distorted generated geometry.

Fig.~\ref{fig:isif3_vs_isif2}(b,c) shows the distributions of $\Delta_{\text{RMS}}$ for the 54 high-norm structures with shape relaxation (grey) and with a fixed cell (red for FiTPES and blue for MatPES).
Fixing the cell lowers the median $\Delta_{\text{RMS}}$ from 0.38 to 0.25 for FiTPES and from 0.32 to 0.19 for MatPES, and it lowers $\Delta_{\text{RMS}}$ for about three quarters of these structures with both models (Fig.~S27).
With a fixed cell, $\Delta_{\text{RMS}}$ is below 0.2 for 22 (FiTPES) and 30 (MatPES) of the 54 structures.
For the other high-norm structures, both models relax the atoms into an arrangement different from DFT even within the same cell, likely because soft degrees of freedom allow the structure to settle in a neighbouring local minimum of a shallow energy surface.
These structures make up only about 3\% of the test set.

FiTPES and MatPES give nearly the same relaxed structures in all three sets of relaxations.
We therefore suggest that the one-shot finite-temperature configurations describe the potential energy surface around the minima as well as extensive MD sampling does.

\subsection{FiTPES and MatPES reproduce DFT vibrational frequencies with comparable accuracy}
\label{sec:phonons}
In this section, we compare the vibrational frequencies of both models with DFT.
Vibrational frequencies are a direct test of potential softening.
A softened potential makes the bonds too soft, so that the model predicts frequencies that are too low for most modes.
If we fit the model frequencies against the DFT frequencies with a straight line through the origin, potential softening therefore appears as a slope below one.
Vibrational frequencies depend on the curvature of the potential energy surface, so that accurate forces near equilibrium are necessary but not sufficient to reproduce them.

\begin{figure*}[htbp]
    \centering
    \includegraphics{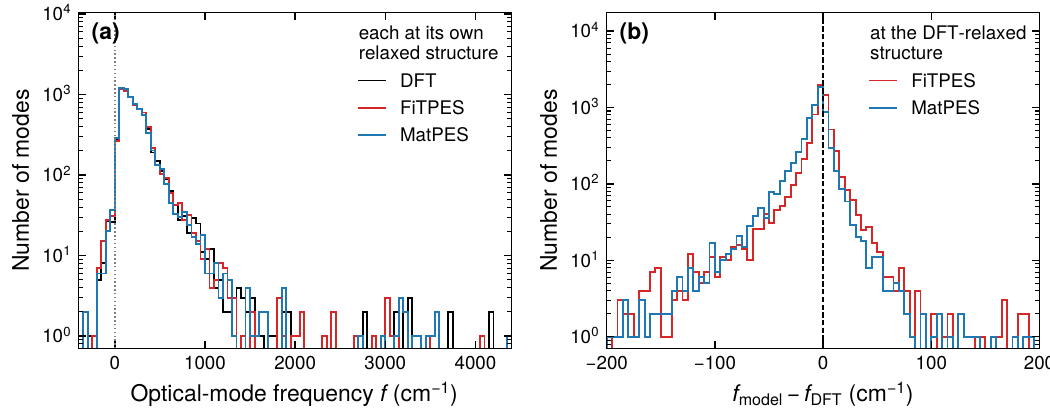}
    \caption{Optical-mode frequencies at the $\Gamma$ point for 335 test structures (6,834 modes).
    (a) Distribution of the frequencies of DFT (black), FiTPES (red) and MatPES (blue), each at its own relaxed structure.
    (b) Distribution of the frequency errors $f_{\text{model}} - f_{\text{DFT}}$ of FiTPES (red) and MatPES (blue) at the DFT-relaxed structure, with each model mode paired with a DFT mode by its eigenvector.
    The three acoustic modes of each structure are removed (Section~\ref{sec:phonons}), imaginary frequencies are negative, and the bins are 50 and 5~cm$^{-1}$ wide, respectively; 81 FiTPES and 23 MatPES modes in (b) lie outside the plotted range.}
    \label{fig:dynmat_eigenfrequency}
\end{figure*}

To compare both models with DFT, we compute the dynamical matrix of each test structure by finite differences and diagonalise it.
Three modes of each structure are rigid translations, whose frequency is zero in theory but comes out slightly real or imaginary through numerical noise in the finite-difference forces.
We remove these acoustic modes by projecting the rigid translations out of each dynamical matrix, and analyse the remaining optical modes.
Fig.~\ref{fig:dynmat_eigenfrequency}(a) compares the distribution of the frequencies of each model at its own relaxed structure with the distribution of DFT, which tests the model as it would be used in a discovery workflow.
Fig.~\ref{fig:dynmat_eigenfrequency}(b) shows the errors of individual modes, with both models evaluated at the DFT-relaxed structure, so that only the curvature of the potential energy surface is compared.
To compare the same mode in both calculations, we pair each model mode with a DFT mode by the overlap of their eigenvectors, rather than by sorting both sets of frequencies.

We find that the frequency distributions of both models closely follow the distribution of DFT (Fig.~\ref{fig:dynmat_eigenfrequency}(a)).
Most modes (98\%) lie between 0 and $\sim$1000~cm$^{-1}$, and the mean frequency is 240 (FiTPES) and 235~cm$^{-1}$ (MatPES), compared with 241~cm$^{-1}$ for DFT.
The few modes above 2000~cm$^{-1}$ are almost all stretching modes of bonds to H, and they differ between the three calculations by up to several hundred cm$^{-1}$.

At the DFT-relaxed structure (Fig.~\ref{fig:dynmat_eigenfrequency}(b)), most mode errors are small for both models.
84\% of the FiTPES modes and 80\% of the MatPES modes lie within 20~cm$^{-1}$ of DFT, and the median error is 5 and 7~cm$^{-1}$, respectively.
The distribution of MatPES is shifted towards negative errors, i.e.\ MatPES underestimates the frequencies slightly across the whole spectrum.
The distribution of FiTPES is narrower around zero but has slightly longer tails.
A least-squares fit of the model frequencies against DFT through the origin gives a slope of 0.91 for FiTPES and 0.96 for MatPES.
The small difference stems from the 153 modes dominated by H atoms (2\% of all modes), and for all other modes both models give the same slope of 0.95.
Both models therefore underestimate the frequencies by a similar small amount, i.e.\ FiTPES is not softer than MatPES.

The largest FiTPES errors occur in a few hydrides.
For example, FiTPES places the N--H stretching modes of H$_5$Li$_7$N$_3$ at $\sim$1800--2000~cm$^{-1}$ instead of $\sim$3200~cm$^{-1}$.
N--H bonds occur in 173 configurations of the training data, all of them in the 0~K split, so that FiTPES never samples an N--H bond away from equilibrium.
These few modes make the root-mean-square error larger for FiTPES (64~cm$^{-1}$) than for MatPES (36~cm$^{-1}$), while the median per-structure error is smaller for FiTPES (9 compared with 11~cm$^{-1}$).
Grouping the mode errors by the element that dominates each DFT eigenvector (Figs.~S6--S8 of the Supporting Information) confirms that the large errors are modes of light atoms.
The frequencies of all test structures are compared in Section~IV of the Supporting Information (Figs.~S9--S25).

DFT gives 68 imaginary optical modes in 31 structures (see Section~III of the Supporting Information).
At the DFT-relaxed structure, FiTPES and MatPES reproduce 46 and 44 of them as imaginary, respectively.
Both models also predict imaginary frequencies for modes that are real in DFT (54 modes for FiTPES and 45 for MatPES), so that both classify the dynamical stability of a structure with similar reliability (see Section~III of the Supporting Information).
The few strongly imaginary modes likely indicate structures that relax to a saddle point of the potential energy surface, since the symmetry of the generated structure is preserved during the relaxation.

The vibrational analysis therefore mirrors the force analysis of Section~\ref{sec:high_force_error}.
FiTPES describes the lattice dynamics with an accuracy comparable to MatPES, and its largest errors are on a few stretching modes of bonds to H, which one-shot sampling displaces least (Section~\ref{sec:high_force_error}).

Overall, the FiTPES model performs comparably to the MatPES model in all three tests of a materials discovery workflow.
It predicts the energies, forces and stresses of unrelaxed generated structures with similar accuracy (Section~\ref{sec:efs}), relaxes most of them to the DFT minimum (Section~\ref{sec:relaxation}) and reproduces their vibrational frequencies (Section~\ref{sec:phonons}).
Its largest errors are confined to a few stiff covalent bonds of light atoms, such as O--H, Se--O and N--H, which one-shot sampling displaces least.
FiTPES reaches this performance after training from scratch on 268,487 DFT calculations, without MD or a selection step.

\section{Conclusion}
\label{sec:conclusion}
In this work, we introduce FiTPES, a finite-temperature dataset for universal machine learning interatomic potentials in which each material contributes a single configuration.
The configurations are generated with the one-shot frozen-phonon method, which displaces the atoms along all phonon modes at once, at a temperature set from the phonon spectrum of each material.
We show that the resulting configurations sample forces far from equilibrium.
To test FiTPES in a materials discovery workflow, we train a MACE model on it from scratch and evaluate it on unrelaxed structures generated by MatterGen.
We find that the FiTPES model is of comparable accuracy to the MatPES model for energies, forces and stresses, with somewhat larger mean force and stress errors, relaxes most generated structures to the DFT minimum and reproduces DFT vibrational frequencies.
We trace its largest force errors to the small sampled amplitudes of stiff covalent bonds and to the low oxygen content of the one-shot finite-temperature configurations, both of which are direct targets for improvement.

The FiTPES model reaches this accuracy without MD or a selection step, which makes one-shot sampling an efficient way to create finite-temperature training data.
Every DFT calculation adds a new material to the dataset rather than a correlated MD snapshot, and the phonons that define the displacements take seconds with a pre-trained uMLIP.
The method will be available in a future VASP release and requires only a few input tags (see Section~V of the Supporting Information).
We envision its use in fine-tuning universal potentials for specific chemistries, where a small number of one-shot configurations are computed with the settings of the target application.
Overall, we find that one-shot sampling enables the fast generation of finite-temperature training data for universal potentials.

\begin{acknowledgments}
We acknowledge support from EuroHPC Joint Undertaking for awarding us access to Leonardo at CINECA, Italy.
S.V. acknowledges funding from ANRF MATRICS (ANRF/ARGM/2025/000139/TS), the seed grant (RD/0524-IRCCSH0-023) and the SCPP grant (RD/0525-IOE00I0-040) at IIT Bombay, and the IIT Bombay-HTRI research grant.
AO, HK, SS and SV  acknowledge compute resources from NSM PARAM Rudra HPC facility at IIT Bombay, which is implemented by C-DAC and supported by the Ministry of Electronics and Information Technology (MeitY) and Department of Science and Technology (DST), Government of India.
\end{acknowledgments}

 \bibliography{references}

\end{document}


\renewcommand{\thefigure}{S\arabic{figure}}
\renewcommand{\thetable}{S\arabic{table}}

\preprint{APS/123-QED}

\title{Supporting Information: FiTPES: Finite-Temperature Potential Energy Surfaces for Universal Machine Learning Interatomic Potentials}

\author{Abhishek Ojha}
\author{Hafijullah Rajaullah Khan}
\author{Shubham Sharma}
\affiliation{Department of Chemical Engineering, Indian Institute of Technology Bombay, Powai, Mumbai, Maharashtra 400076, India}
\author{Michael Wolloch}
\author{Ferenc Karsai}
\author{Martijn Marsman}
\affiliation{VASP Software GmbH, Berggasse 21, 1090 Vienna, Austria}
\author{Georg Kresse}
\email{georg.kresse@univie.ac.at}
\affiliation{VASP Software GmbH, Berggasse 21, 1090 Vienna, Austria}
\affiliation{Faculty of Physics and Center for Computational Materials Science, University of Vienna, Kolingasse 14-16, A-1090 Vienna, Austria}
\author{Martin Schlipf}
\email{martin.schlipf@vasp.at}
\affiliation{VASP Software GmbH, Berggasse 21, 1090 Vienna, Austria}
\author{Sudarshan Vijay}
\email{sudarshan.vijay@iitb.ac.in}
\affiliation{Department of Chemical Engineering, Indian Institute of Technology Bombay, Powai, Mumbai, Maharashtra 400076, India}

\maketitle

\section{Elemental Coverage of the Datasets}
\begin{figure*}[htbp]
    \centering
    \includegraphics{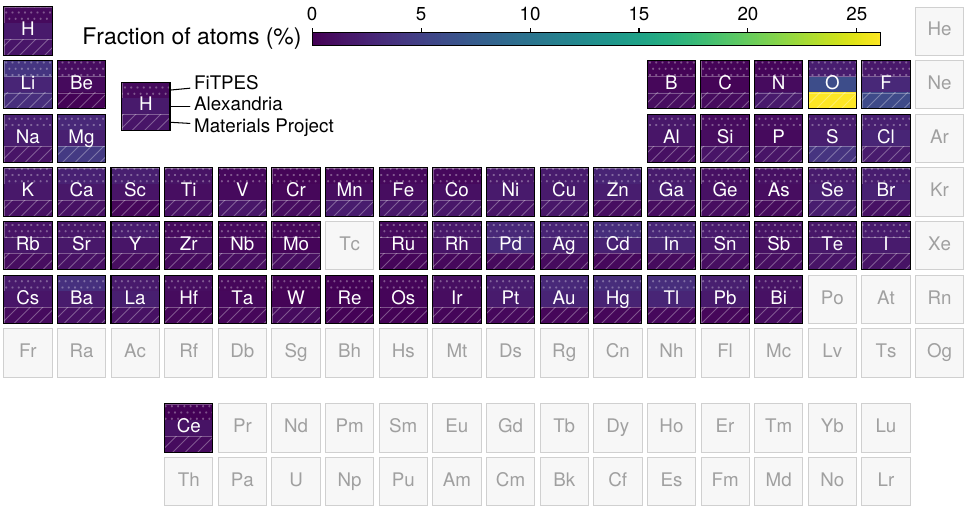}
    \caption{Elemental abundance in FiTPES (top band, dotted hatching), Alexandria (middle, solid) and the Materials Project (bottom, striped hatching).
    The colour gives the fraction of atoms of each element within a database, from 0 (dark purple) to 26.1\% (yellow; O in the Materials Project).
    Elements absent from all databases are shown in grey.}
    \label{fig:si_periodic_table}
\end{figure*}

Fig.~\ref{fig:si_periodic_table} compares the elemental composition of FiTPES with the elemental composition of its two parent databases, the Materials Project and Alexandria, from which the FiTPES seed structures are randomly sampled.
Each element tile is divided into three horizontal bands showing FiTPES (top, dotted), Alexandria (middle, solid) and the Materials Project (bottom, striped).
As in Fig.~3 of the main text, the colour of a band gives the fraction of atoms of that element, from dark purple for rare elements to yellow for the most abundant element.
All three span the same 64 elements, since noble gases, Tc, lanthanides other than La and Ce, and elements heavier than Bi are excluded when sampling the seed structures (Section~II~A of the main text).
The main difference in relative abundance is oxygen, which makes up $\sim$26\% of the Materials Project (the only yellow band) but only $\sim$6\% of Alexandria and $\sim$2\% of FiTPES.
FiTPES thus retains the full chemical breadth of its parent databases without inheriting the strong oxide bias of the Materials Project.

\section{Analysis of High Force Errors on O, S, Se and H}
This section provides the detailed analysis underlying Section~III~E of the main text.
All quantities refer to the unrelaxed MatterGen test structures; force errors are per-atom magnitudes $|\Delta F| = \|\mathbf{F}_{\text{model}} - \mathbf{F}_{\text{DFT}}\|$ evaluated at the same initial geometry for both models.
The analysis covers 773 O, 279 S, 201 Se and 146 H atoms in 253 test structures.

\subsection{Force errors by element}
\begin{figure*}[htbp]
    \centering
    \includegraphics{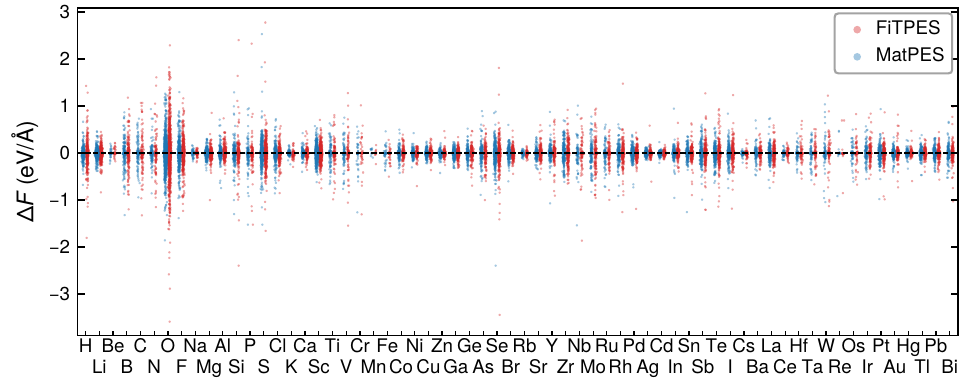}
    \caption{Force-component errors $\Delta F = F_{\text{model}} - F_{\text{DFT}}$ of FiTPES (red) and MatPES (blue) for the 962 test structures, resolved by element and ordered by atomic number.
    MatPES and FiTPES points are offset to the left and right of each element position, respectively.}
    \label{fig:si_force_by_element}
\end{figure*}

Fig.~\ref{fig:si_force_by_element} shows the force-component errors of all 962 test structures resolved by element, as a complement to the per-atom force errors in Fig.~5(b) of the main text.
For the alkali and alkaline-earth metals, the transition metals and the heavy \textit{p}-block elements, both models give tightly clustered errors within $\pm 0.5$~eV/\AA, and overall 98\% of all force components lie within this range.
Larger errors appear on light main-group elements, most strongly on O, S, Se and Si, where FiTPES (red) has a wider spread than MatPES (blue).
The mean absolute error of the force components is 71~meV/\AA\ for FiTPES and 61~meV/\AA\ for MatPES.

\subsection{Structures with the largest force errors}
Errors above the threshold of 1.35~eV/\AA\ (the mean plus three standard deviations of $|\Delta F|$; 63 errors across both models, Fig.~6 of the main text) occur in 15 structures.
Most of these large errors are on O, and most of them come from FiTPES (red), i.e.\ 43 of the 52 O errors, compared with 9 from MatPES (blue).
The largest O error belongs to a two-coordinated bridging O in B$_2$O$_3$Sr (3.56~eV/\AA\ with FiTPES and 1.21~eV/\AA\ with MatPES).
The next largest is a two-coordinated O bonded to two Se atoms in the hydrogen selenite H$_3$O$_{13}$Se$_4$ (2.91 and 1.87~eV/\AA).
In the perchlorate Cl$_2$O$_8$, all terminal O atoms have FiTPES errors of 1.46--2.35~eV/\AA, while the MatPES errors remain below 0.84~eV/\AA.
For Se, a four-coordinated Se bonded to O and F in the oxofluoroselenate F$_3$NaO$_4$Se$_2$ has a large error with both models (3.87~eV/\AA\ for FiTPES and 2.54~eV/\AA\ for MatPES), and FiTPES also exceeds the threshold for a four-coordinated Se in H$_3$O$_{13}$Se$_4$ (1.44~eV/\AA).
The S atoms with large errors are two-coordinated S in the S--S and S--P units of the thiophosphate AlOP$_3$S$_{10}$Si, where both models fail to a similar extent (1.60--2.88~eV/\AA\ for FiTPES and 1.38--2.63~eV/\AA\ for MatPES).
Only two H atoms have errors above 1.35~eV/\AA, i.e.\ N--H hydrogens in H$_8$I$_4$N$_2$RbS (2.04~eV/\AA) and H$_5$Li$_7$N$_3$ (1.45~eV/\AA), both with FiTPES, and no H atom exceeds this value with MatPES.

\subsection{Dependence on bonding environment}
\begin{figure*}[htbp]
    \centering
    \includegraphics{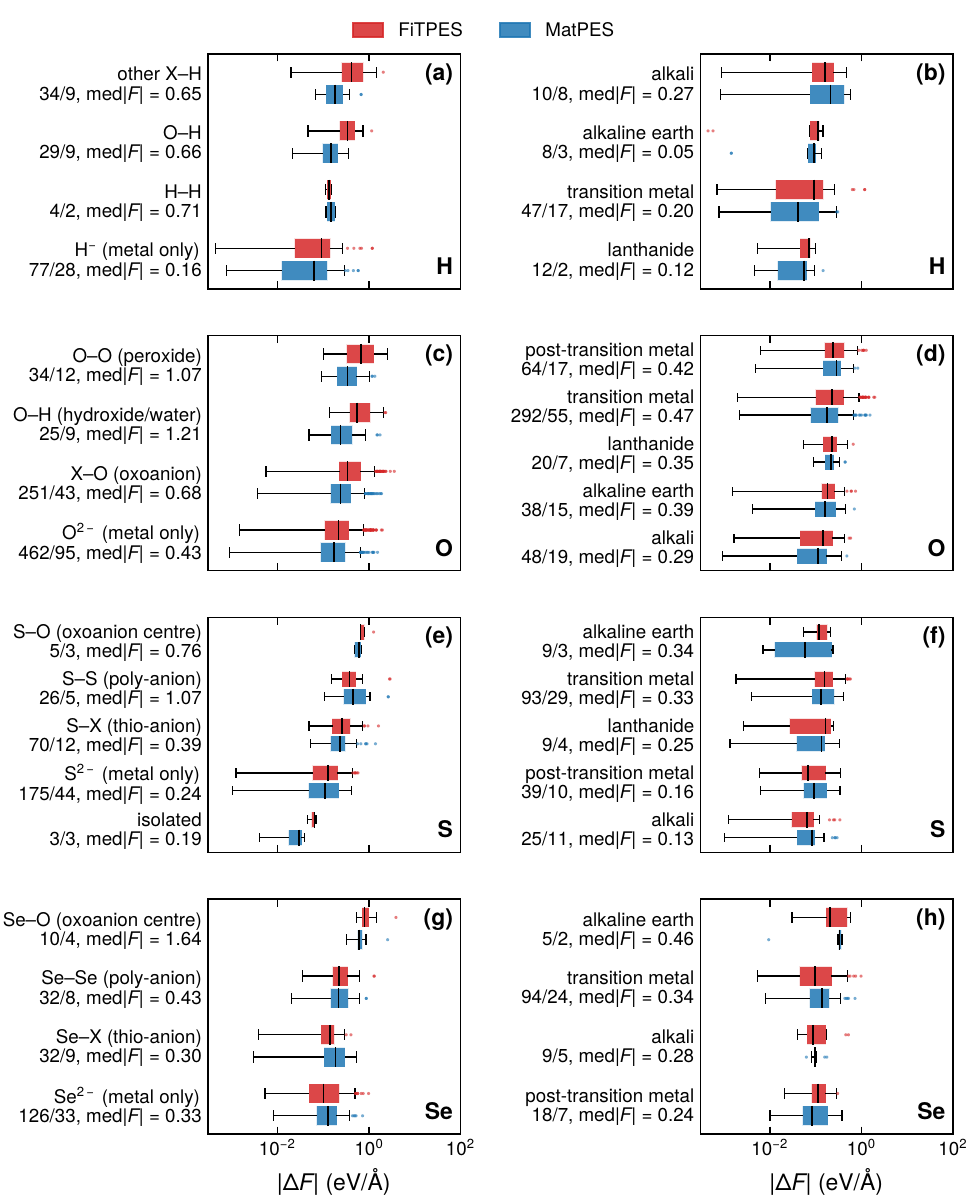}
    \caption{Per-atom force-error magnitude $|\Delta F|$ of FiTPES (red) and MatPES (blue) on (a),(b) H, (c),(d) O, (e),(f) S and (g),(h) Se atoms, evaluated at the initial (unrelaxed) test structures.
    Left column: atoms grouped by bonding environment.
    Right column: anions coordinated only by metals, grouped by the class of the nearest cation.
    Boxes show the interquartile range with the median (black line); points are outliers.
    Each category label gives the number of atoms / number of structures and the median DFT force med$|F|$ (eV/\AA) on those atoms.}
    \label{fig:si_environment}
\end{figure*}

Fig.~\ref{fig:si_environment} groups all O, S, Se and H atoms by bonding environment (left column) and, for anions coordinated only by metals, by the type of nearest cation (right column).
The largest errors occur where the atom participates in a covalent bond, i.e.\ oxoanion centres (S--O and Se--O, median DFT force $|F| \approx 0.8$ and $1.6~\text{eV/\AA}$), oxoanion O (X--O), peroxide O--O, hydroxide O--H and other X--H hydrogen.
In these environments FiTPES errors (red) are systematically higher than the MatPES errors (blue), whereas for the polyanionic S--S and Se--Se environments the two models are comparable.
For isolated O$^{2-}$, S$^{2-}$, Se$^{2-}$ and H$^-$ anions coordinated only by metals, the median DFT force is much smaller ($\approx 0.15$--$0.45~\text{eV/\AA}$) and the two models are nearly indistinguishable, with median errors of $\sim$0.05--0.2~eV/\AA\ irrespective of whether the neighbouring cation is an alkali, alkaline-earth, transition, post-transition or lanthanide metal.
\subsection{Dependence on coordination number}
\begin{figure}[htbp]
    \centering
    \includegraphics{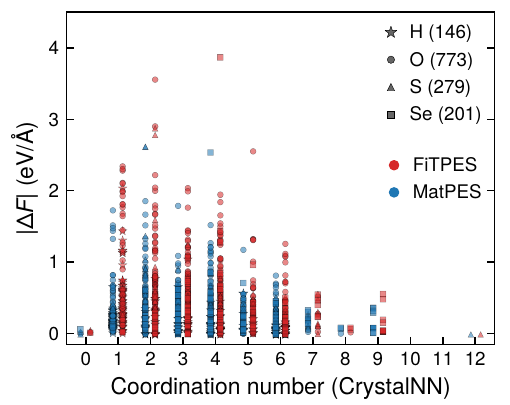}
    \caption{Per-atom force-error magnitude $|\Delta F|$ of H, O, S and Se atoms as a function of the CrystalNN coordination number in the initial structure.
    Marker shape denotes the element (number of atoms in the legend) and colour the model (FiTPES, red; MatPES, blue).}
    \label{fig:si_cn}
\end{figure}

Fig.~\ref{fig:si_cn} shows the force error as a function of the CrystalNN coordination number of the atom in the initial structure.
Errors above 2~eV/\AA\ occur almost exclusively at CN = 1--4 (19 of 20 instances; the exception is a five-coordinated peroxide O in Mg$_3$O$_6$), corresponding to terminal H and O and to O, S and Se within oxoanions and polyanions.
The error envelope narrows with increasing coordination, and for CN $\geq 7$, typical of densely packed ionic or metallic environments, errors remain below $\sim$0.6~eV/\AA\ for both models (FiTPES in red and MatPES in blue).
\subsection{Absolute versus relative force errors}
\begin{figure*}[htbp]
    \centering
    \includegraphics{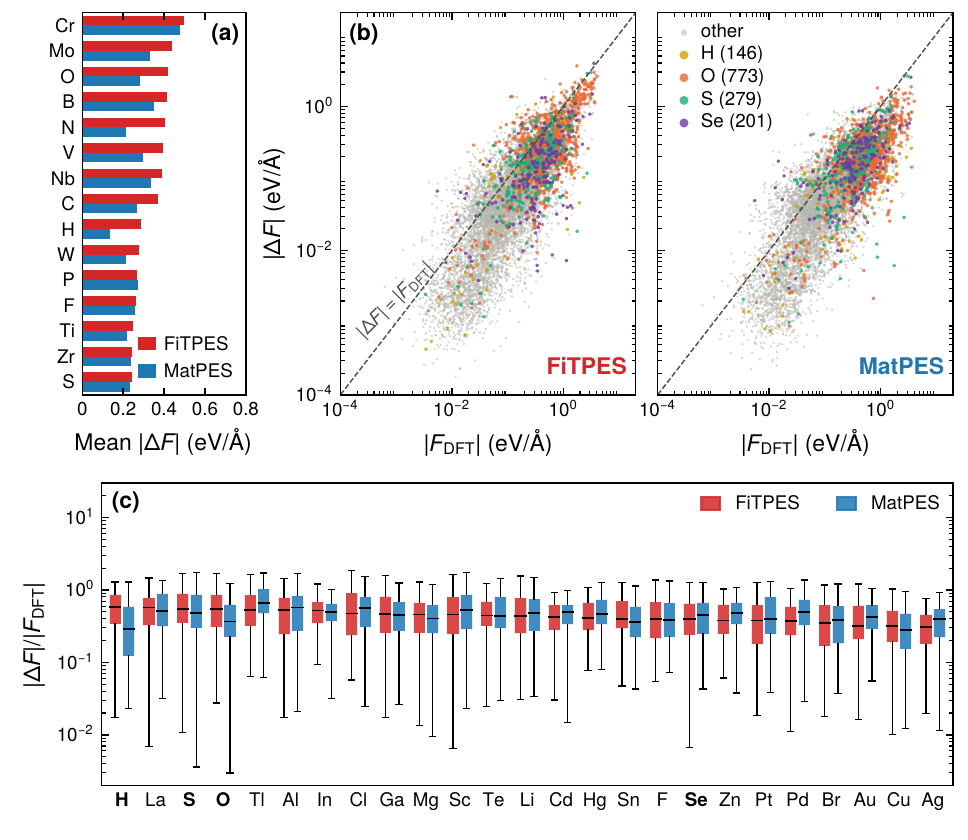}
    \caption{Absolute and relative force errors.
    (a) Mean per-atom force error $|\Delta F|$ of FiTPES (red) and MatPES (blue) for the 15 elements with the largest errors, with the atoms of the model and DFT structures paired by position.
    (b) Force error versus DFT force for all atoms, for FiTPES (left) and MatPES (right); H, O, S and Se are highlighted and all other elements are shown in grey.
    The dashed line marks $|\Delta F| = |F_{\text{DFT}}|$.
    (c) Relative force error $|\Delta F|/|F_{\text{DFT}}|$ of FiTPES (red) and MatPES (blue) per element for atoms with $|F_{\text{DFT}}| > 0.05$~eV/\AA, for the 25 most abundant elements with at least 20 such atoms, sorted by the FiTPES median.}
    \label{fig:si_why}
\end{figure*}

Fig.~\ref{fig:si_why} places the O, S, Se and H errors in the context of all elements.
Panel (b) shows that, across the whole test set and for both models (FiTPES left, MatPES right), the force error grows approximately in proportion to the DFT force itself, and that O, S, Se and H atoms (orange, green, purple and gold, respectively) populate the high-force end of the distribution ($|F_{\text{DFT}}| \sim 1$--$4~\text{eV/\AA}$).
When the error is normalised by the DFT force (panel c), the median relative errors of FiTPES on H, S and O (0.59, 0.55 and 0.54) are among the highest, together with La (0.58), and lie at the upper end of the range spanned by the other elements (0.31--0.58).
The median for Se (0.40) lies in the middle of this range.
The large absolute errors of FiTPES on O, S, Se and H therefore largely reflect the large forces these atoms experience in the unrelaxed structures.
The median relative errors of MatPES on H and O (0.29 and 0.37) are lower, while both models are comparable on S (0.55 vs.\ 0.48) and Se (0.40 vs.\ 0.45).
The mean per-atom error (panel a) also shows that FiTPES (red) is less accurate than MatPES (blue) on H (0.29 vs.\ 0.14~eV/\AA), N (0.40 vs.\ 0.22~eV/\AA), O (0.42 vs.\ 0.28~eV/\AA) and C (0.37 vs.\ 0.27~eV/\AA), as well as on the early transition metals Mo and V, while the two models are comparable on S, P, F, Cr and Zr.

\section{Vibrational Mode Errors by Dominant Element}
\begin{figure*}[htbp]
    \centering
    \includegraphics{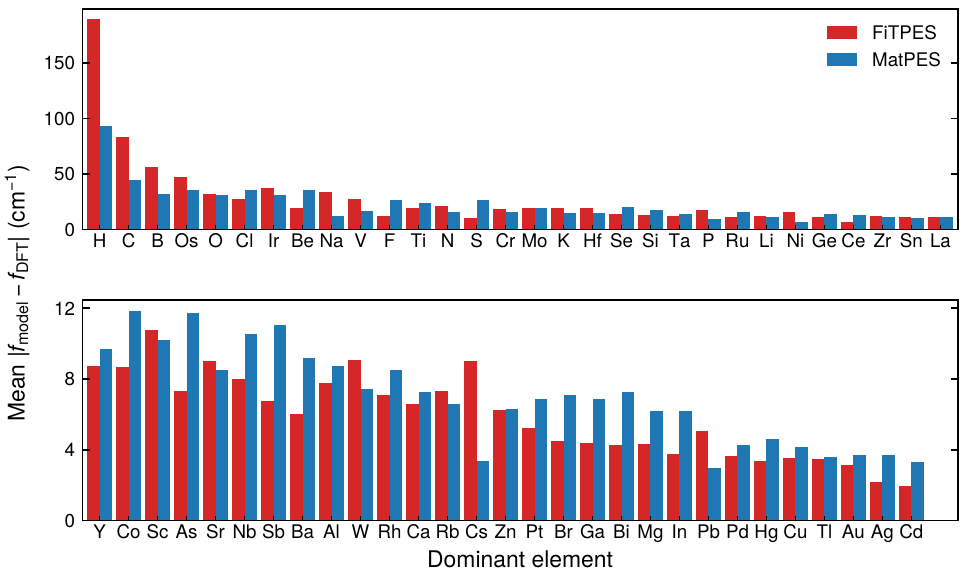}
    \caption{Mean absolute error of the optical-mode eigenfrequencies at the DFT-relaxed structure, $|f_{\text{model}} - f_{\text{DFT}}|$, with each model mode paired with a DFT mode by eigenvector, for FiTPES (red) and MatPES (blue), grouped by the element that dominates the DFT eigenvector of each mode (elements with at least five modes).}
    \label{fig:si_mode_error}
\end{figure*}

Fig.~\ref{fig:si_mode_error} decomposes the eigenfrequency errors of Fig.~8 of the main text by the element that dominates each DFT eigenvector.
H-dominated modes carry by far the largest mean error for both models ($\sim$189~cm$^{-1}$ for FiTPES, red, and $\sim$93~cm$^{-1}$ for MatPES, blue), followed by modes dominated by C and B.
FiTPES also shows larger errors than MatPES for Na- and V-dominated modes, while MatPES shows larger errors for F-, S- and Be-dominated modes.
For modes dominated by heavier elements, which constitute the bulk of the spectrum, the mean errors of the two models are comparable, and for 47 of the remaining 58 elements both are below 25~cm$^{-1}$.
This decomposition confirms that the higher eigenfrequency RMSE of FiTPES originates from the high-frequency modes of light atoms, consistent with the small amplitudes at which one-shot sampling displaces these modes (Section~III~E of the main text).
Although only 153 of the 6,834 optical modes are H-dominated, these modes account for most of the difference between the pooled RMSEs of 63.9 (FiTPES) and 35.5~cm$^{-1}$ (MatPES).
Without them, the RMSEs are 35.7 and 24.5~cm$^{-1}$.
Figures~\ref{fig:si_element_grid} and~\ref{fig:si_parity_by_element} resolve this result further.

\subsection{Per-element eigenfrequency parity}

Fig.~\ref{fig:si_element_grid} shows the eigenfrequency parity separately for each element, with every mode assigned to the atom that dominates its DFT eigenvector.
For most elements, including the alkaline-earth and late transition metals and the heavy p-block elements, both models (FiTPES in red and MatPES in blue) lie tightly on the parity line and their RMSEs differ by only a few cm$^{-1}$, for example Ag (3.7 vs.\ 6.4), Al (12.2 vs.\ 11.6), Mg (7.5 vs.\ 9.4), Au (5.6 vs.\ 6.9) and Cd (3.0 vs.\ 5.0~cm$^{-1}$) for FiTPES and MatPES, respectively.
FiTPES is more accurate for F (18.6 vs.\ 37.0), S (12.2 vs.\ 32.1), Cl (47.2 vs.\ 69.1) and Be (25.5 vs.\ 45.9~cm$^{-1}$).
MatPES is more accurate for H (356.1 vs.\ 173.6), C (138.1 vs.\ 64.3), B (83.3 vs.\ 50.6), O (60.0 vs.\ 41.7), Li (37.7 vs.\ 16.9), Na (63.8 vs.\ 14.6) and Ni (28.2 vs.\ 9.3~cm$^{-1}$).
The elements with few modes (e.g.\ Fe, Te, I, Re) are dominated by individual structures and should be interpreted with caution.
Several panels also show modes near zero frequency that one model predicts as weakly imaginary and the other as weakly real (e.g.\ Au, F, K, Ga); these low-frequency modes are sensitive to small errors in the force constants for both models.

\begin{figure*}[htbp]
    \centering
    \includegraphics{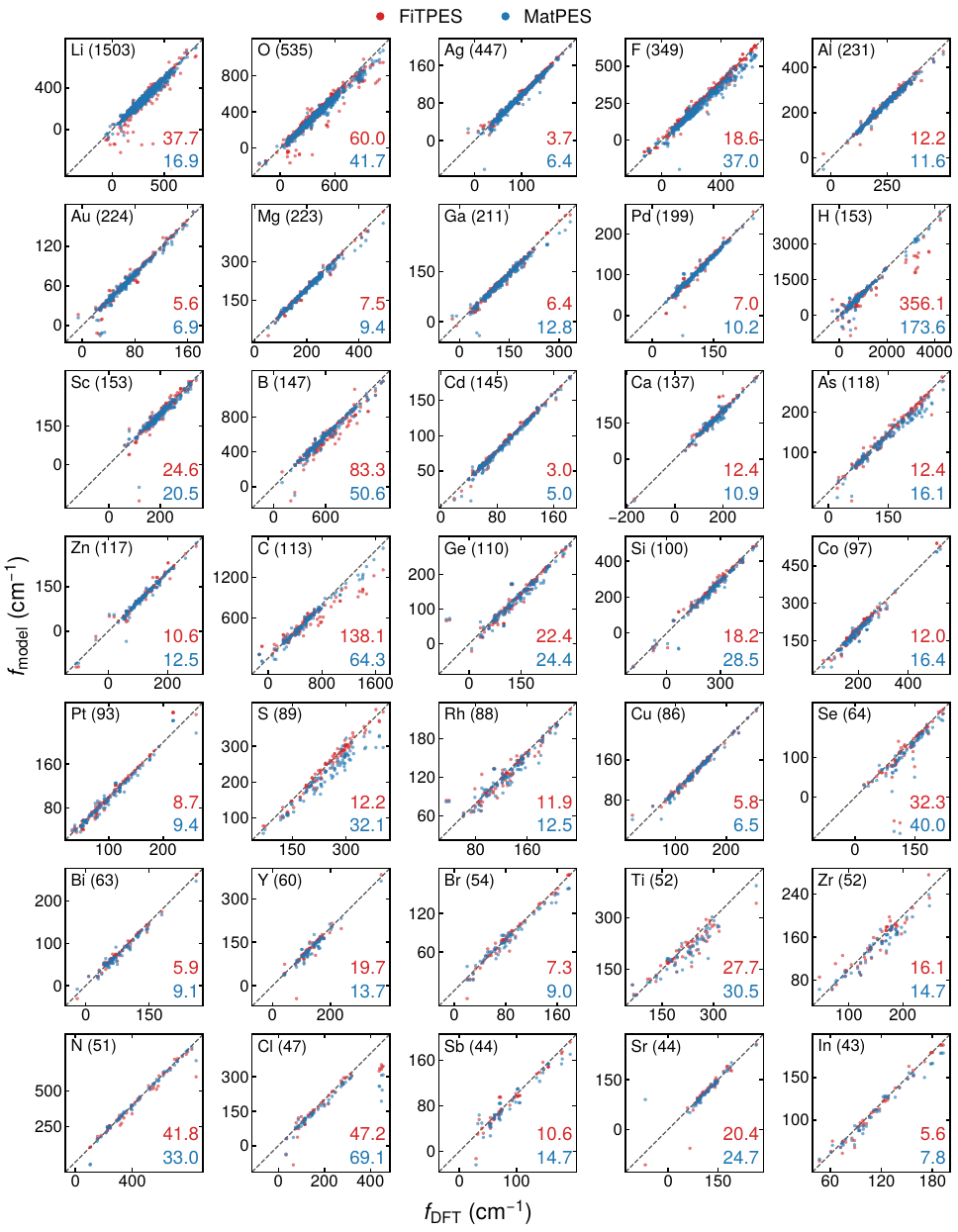}
    \caption{Eigenfrequency parity per element.
    FiTPES is shown in red and MatPES in blue, and the numbers in the lower right of each panel give the per-element RMSE (cm$^{-1}$) of FiTPES (red) and MatPES (blue).
    The dashed line marks perfect agreement; negative values denote imaginary frequencies.}
    \label{fig:si_element_grid}
\end{figure*}

\begin{figure*}[htbp]
    \addtocounter{figure}{-1}
    \centering
    \includegraphics{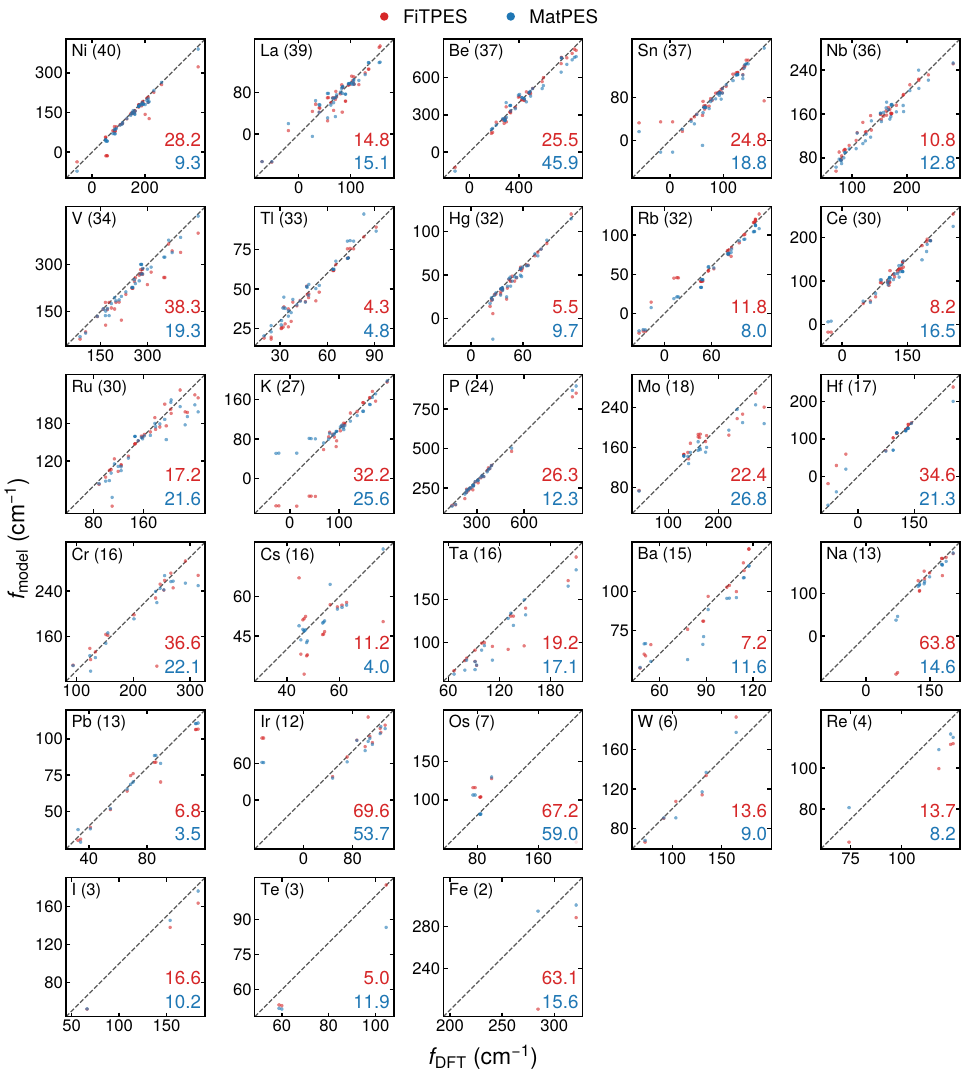}
    \caption{(Continued.)}
\end{figure*}

\subsection{Eigenfrequency and eigenvalue parity by dominant element}

\begin{figure*}[htbp]
    \centering
    \includegraphics{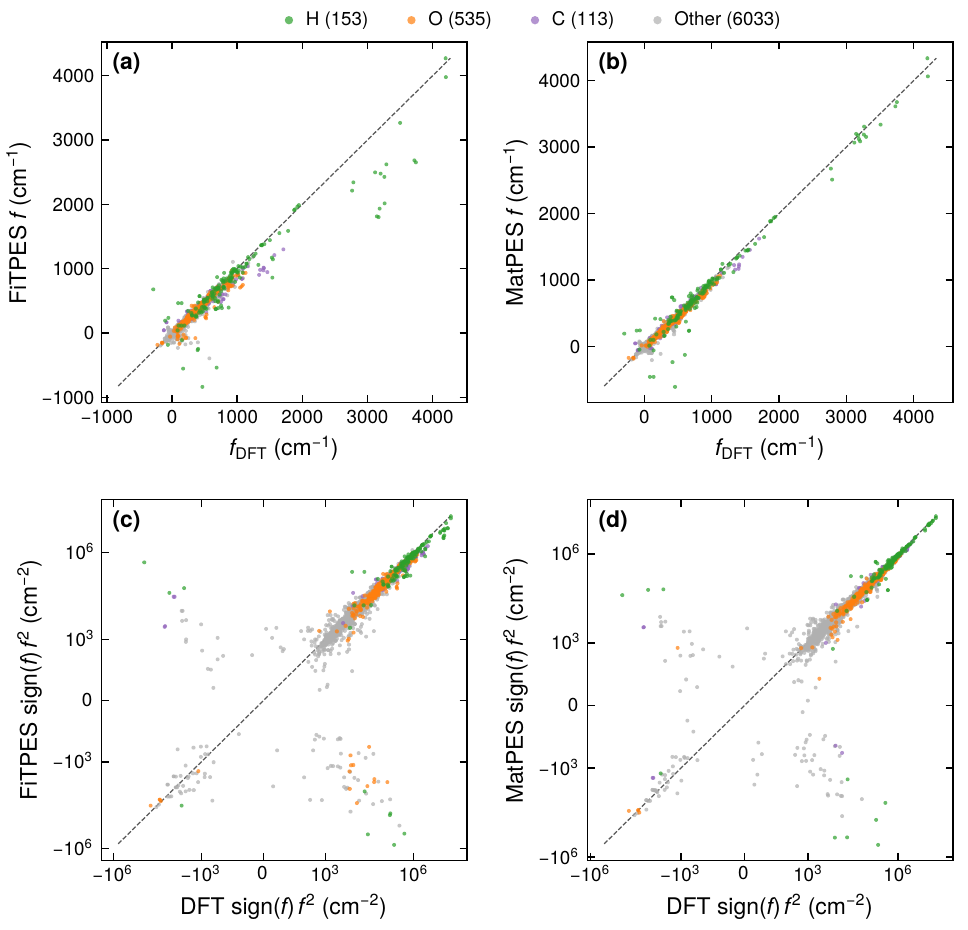}
    \caption{Parity of (a),(b) eigenfrequencies $f$ and (c),(d) eigenvalues $\mathrm{sign}(f)\,f^2$ (symmetric logarithmic scale) for (a),(c) FiTPES and (b),(d) MatPES.
    Modes are coloured by the element dominating the DFT eigenvector (H, green; O, orange; C, purple; all other elements, grey); the number of modes is given in the legend.
    The dashed line marks perfect agreement.}
    \label{fig:si_parity_by_element}
\end{figure*}

Fig.~\ref{fig:si_parity_by_element} separates the pooled parity plots of the two models and highlights the modes dominated by H (green), O (orange) and C (purple), the three elements with the largest contribution to the squared error.
In the eigenfrequency representation (top row), all 13 modes above 3000~cm$^{-1}$ are H-dominated, and the FiTPES outliers in this range, which are underestimated by up to $\sim$1360~cm$^{-1}$, are exclusively H modes.
FiTPES also softens the C-dominated modes (slope 0.86, compared with 0.94 for MatPES), while O-dominated modes follow the parity line for both models, as do the modes of all other elements (grey).
The eigenvalue representation, $\mathrm{sign}(f)\,f^2$ on a symmetric logarithmic scale (bottom row), resolves the low-frequency and imaginary modes.
Of the 51 strongly imaginary DFT modes ($|f^2| > 10^3$~cm$^{-2}$), 37 are also imaginary with each model, while modes close to zero are scattered along the axes for both models, reflecting the numerical sensitivity of nearly flat directions of the PES rather than a systematic failure of either model.

\subsection{Imaginary modes and dynamical stability}
\label{sec:si_stability}
In a materials discovery workflow, imaginary frequencies flag a structure as dynamically unstable.
Table~\ref{tab:si_imaginary} compares the imaginary optical modes of both models at the DFT-relaxed structure with those of DFT, using the eigenvector pairing of the main text.
A mode counts as found if it is imaginary in DFT and in the model, as missed if it is imaginary only in DFT, and as spurious if it is imaginary only in the model.
At the level of structures, a structure counts as unstable if it has at least one imaginary optical mode.

Of the 68 imaginary DFT modes, FiTPES finds 46 and MatPES 44.
Both models also predict imaginary frequencies for modes that are real in DFT, i.e.\ 54 spurious modes for FiTPES and 45 for MatPES, most of them with small magnitude.
Restricting the comparison to strongly imaginary modes ($f < -31.6$~cm$^{-1}$, i.e.\ $f^2 < -10^3$~cm$^{-2}$), both models find 33 of the 51 DFT modes, while FiTPES predicts 43 spurious modes and MatPES 23.
At the level of structures, both models flag 24 of the 304 structures that are stable in DFT as unstable, and they find 18 (FiTPES) and 20 (MatPES) of the 31 unstable structures.
Both models therefore classify the dynamical stability of the test structures with similar reliability, and a predicted instability should be confirmed with DFT in either case.

\begin{table}[htbp]
    \caption{Imaginary optical modes of FiTPES and MatPES at the DFT-relaxed structure compared with DFT, for the 335 test structures with DFT phonons.}
    \label{tab:si_imaginary}
    \begin{ruledtabular}
    \begin{tabular}{lcccccc}
        & \multicolumn{3}{c}{Modes} & \multicolumn{3}{c}{Structures} \\
        & found & missed & spurious & found & missed & spurious \\
        \hline
        \multicolumn{7}{l}{$f < 0$ (68 modes and 31 structures in DFT)} \\
        FiTPES & 46 & 22 & 54 & 18 & 13 & 24 \\
        MatPES & 44 & 24 & 45 & 20 & 11 & 24 \\
        \multicolumn{7}{l}{$f < -31.6$~cm$^{-1}$ (51 modes and 22 structures in DFT)} \\
        FiTPES & 33 & 18 & 43 & 15 & 7 & 17 \\
        MatPES & 33 & 18 & 23 & 15 & 7 & 14 \\
    \end{tabular}
    \end{ruledtabular}
\end{table}

\section{Per-Structure Eigenfrequency Parity}

\begin{figure*}[p]
    \centering
    \includegraphics{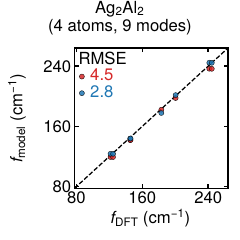}\hfill
    \includegraphics{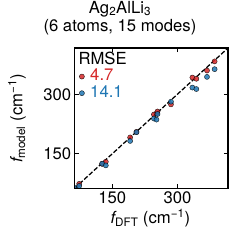}\hfill
    \includegraphics{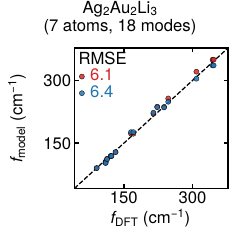}\hfill
    \includegraphics{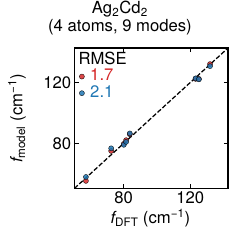}\\[2pt]
    \includegraphics{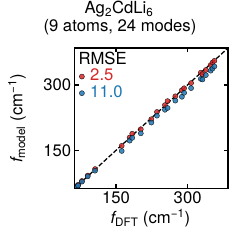}\hfill
    \includegraphics{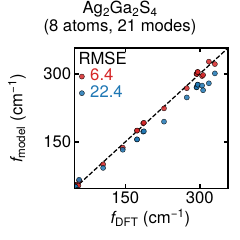}\hfill
    \includegraphics{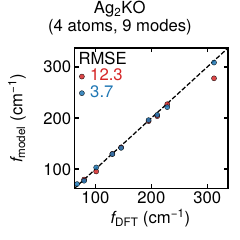}\hfill
    \includegraphics{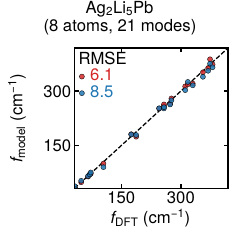}\\[2pt]
    \includegraphics{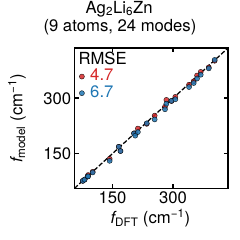}\hfill
    \includegraphics{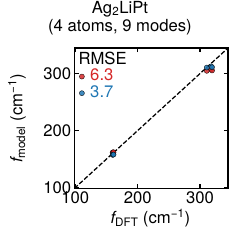}\hfill
    \includegraphics{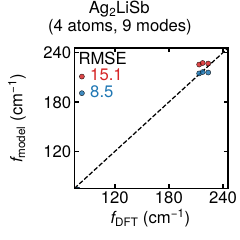}\hfill
    \includegraphics{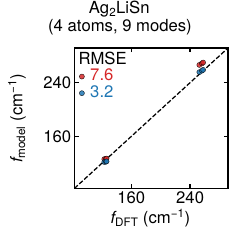}\\[2pt]
    \includegraphics{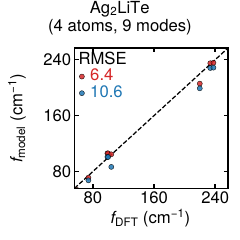}\hfill
    \includegraphics{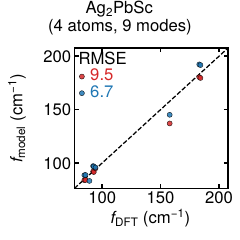}\hfill
    \includegraphics{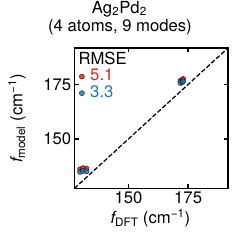}\hfill
    \includegraphics{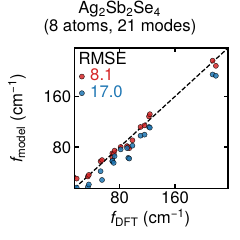}\\[2pt]
    \includegraphics{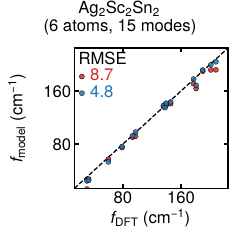}\hfill
    \includegraphics{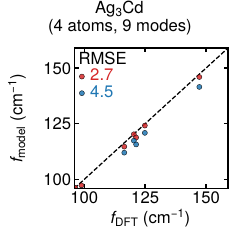}\hfill
    \includegraphics{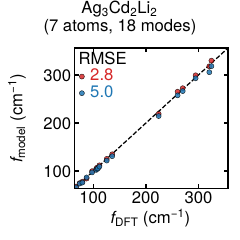}\hfill
    \includegraphics{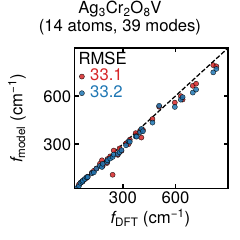}
    \caption{Eigenfrequency parity for individual test structures (part 1 of 17).
    Panels are ordered alphabetically by chemical formula, left to right and top to bottom; each title gives the number of atoms and modes.
    FiTPES is shown in red and MatPES in blue, and the numbers below ``RMSE'' give the per-structure RMSE (cm$^{-1}$) of FiTPES (red) and MatPES (blue).
    The dashed line marks perfect agreement; negative values denote imaginary frequencies (shaded).}
    \label{fig:si_structures_1}
\end{figure*}

\begin{figure*}[p]
    \centering
    \includegraphics{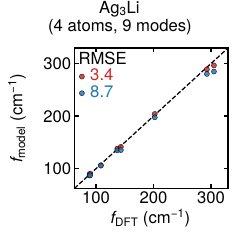}\hfill
    \includegraphics{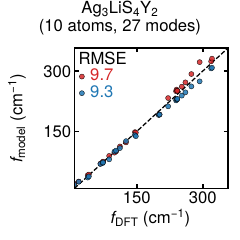}\hfill
    \includegraphics{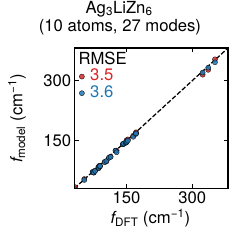}\hfill
    \includegraphics{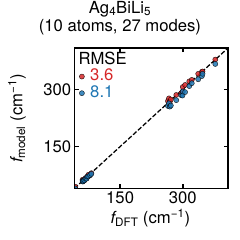}\\[2pt]
    \includegraphics{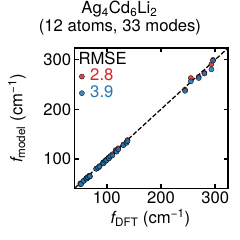}\hfill
    \includegraphics{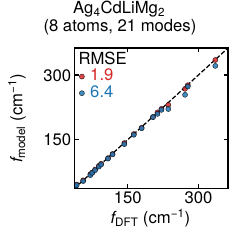}\hfill
    \includegraphics{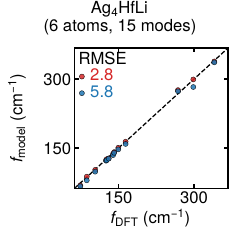}\hfill
    \includegraphics{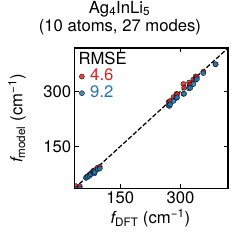}\\[2pt]
    \includegraphics{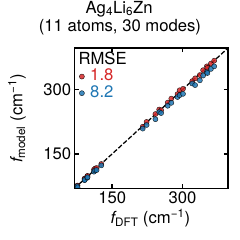}\hfill
    \includegraphics{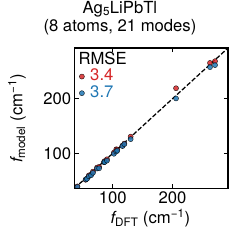}\hfill
    \includegraphics{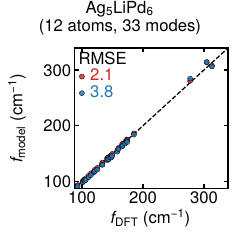}\hfill
    \includegraphics{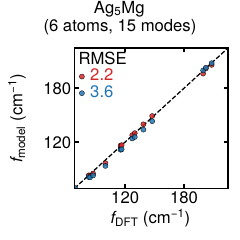}\\[2pt]
    \includegraphics{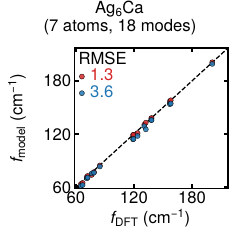}\hfill
    \includegraphics{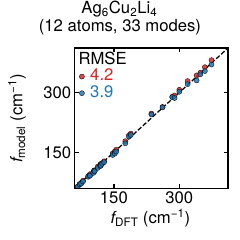}\hfill
    \includegraphics{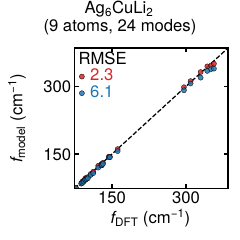}\hfill
    \includegraphics{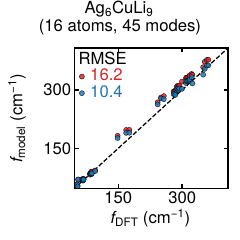}\\[2pt]
    \includegraphics{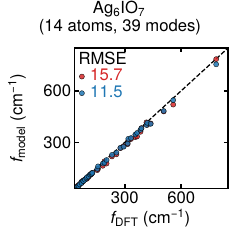}\hfill
    \includegraphics{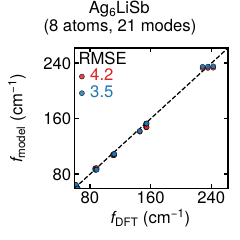}\hfill
    \includegraphics{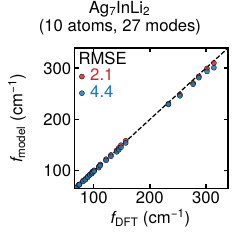}\hfill
    \includegraphics{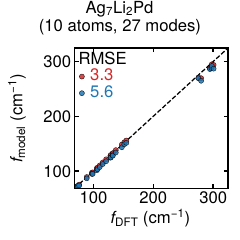}
    \caption{Eigenfrequency parity for individual test structures (part 2 of 17).}
    \label{fig:si_structures_2}
\end{figure*}

\begin{figure*}[p]
    \centering
    \includegraphics{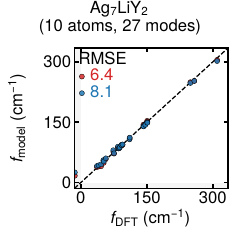}\hfill
    \includegraphics{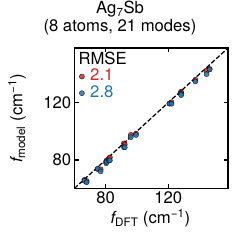}\hfill
    \includegraphics{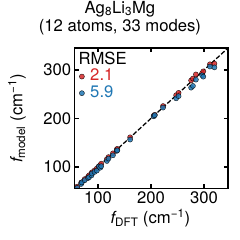}\hfill
    \includegraphics{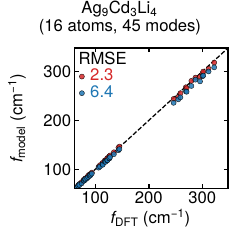}\\[2pt]
    \includegraphics{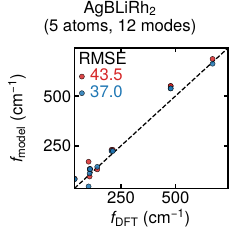}\hfill
    \includegraphics{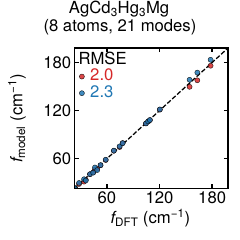}\hfill
    \includegraphics{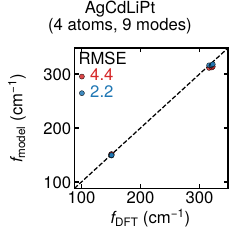}\hfill
    \includegraphics{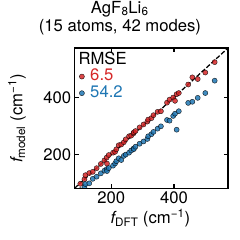}\\[2pt]
    \includegraphics{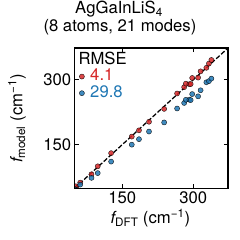}\hfill
    \includegraphics{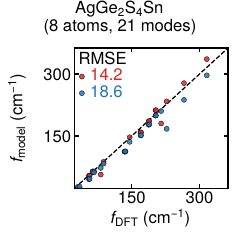}\hfill
    \includegraphics{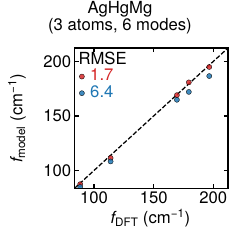}\hfill
    \includegraphics{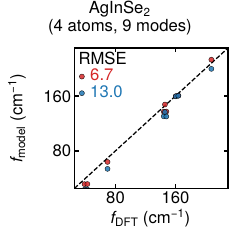}\\[2pt]
    \includegraphics{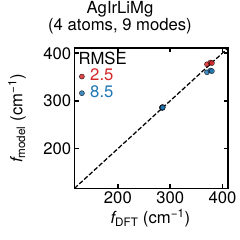}\hfill
    \includegraphics{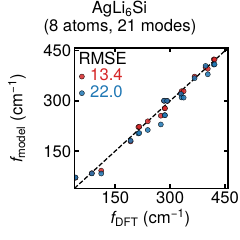}\hfill
    \includegraphics{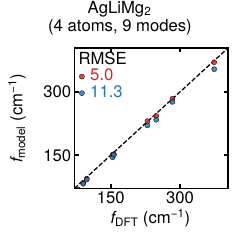}\hfill
    \includegraphics{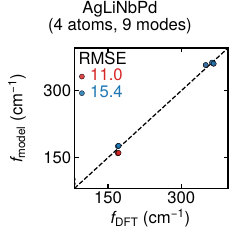}\\[2pt]
    \includegraphics{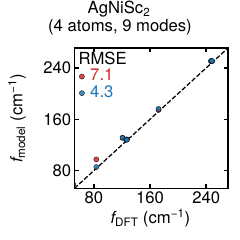}\hfill
    \includegraphics{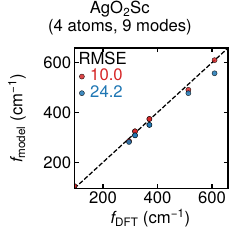}\hfill
    \includegraphics{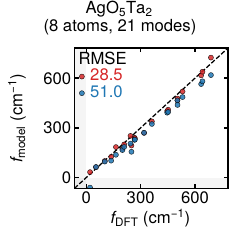}\hfill
    \includegraphics{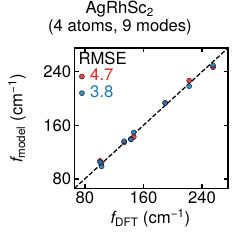}
    \caption{Eigenfrequency parity for individual test structures (part 3 of 17).}
    \label{fig:si_structures_3}
\end{figure*}

\begin{figure*}[p]
    \centering
    \includegraphics{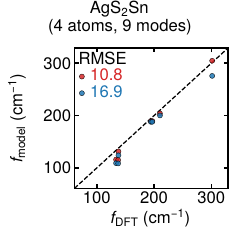}\hfill
    \includegraphics{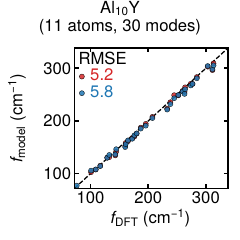}\hfill
    \includegraphics{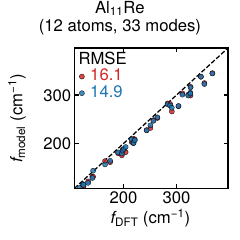}\hfill
    \includegraphics{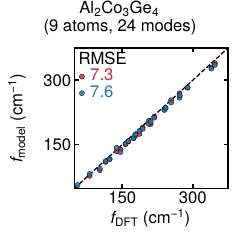}\\[2pt]
    \includegraphics{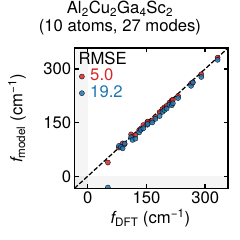}\hfill
    \includegraphics{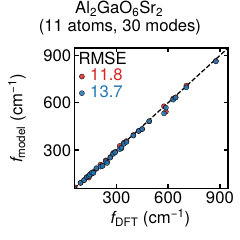}\hfill
    \includegraphics{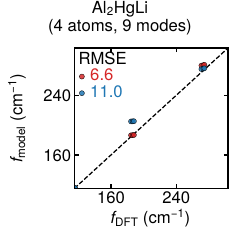}\hfill
    \includegraphics{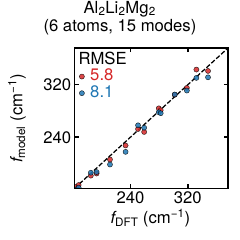}\\[2pt]
    \includegraphics{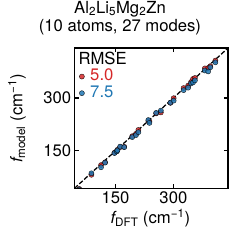}\hfill
    \includegraphics{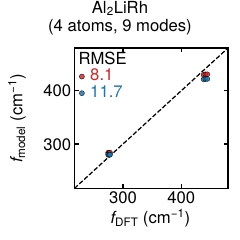}\hfill
    \includegraphics{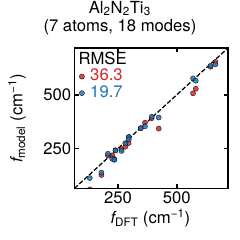}\hfill
    \includegraphics{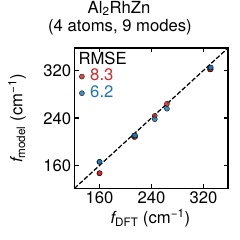}\\[2pt]
    \includegraphics{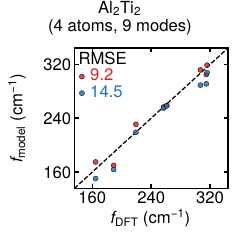}\hfill
    \includegraphics{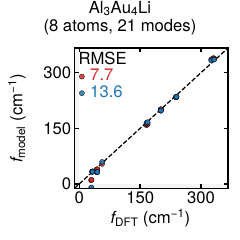}\hfill
    \includegraphics{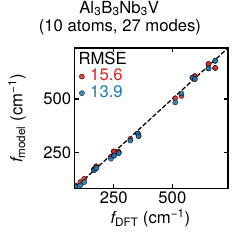}\hfill
    \includegraphics{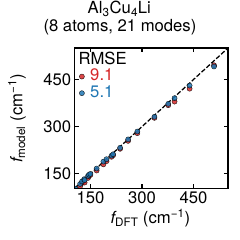}\\[2pt]
    \includegraphics{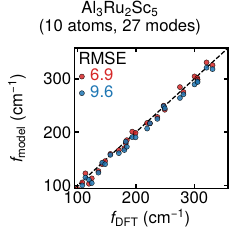}\hfill
    \includegraphics{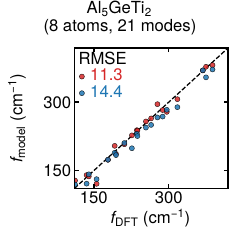}\hfill
    \includegraphics{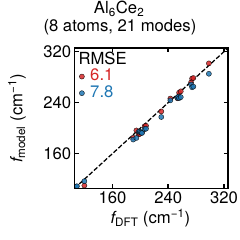}\hfill
    \includegraphics{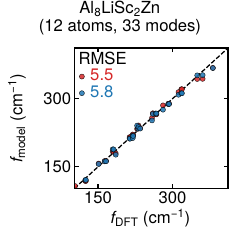}
    \caption{Eigenfrequency parity for individual test structures (part 4 of 17).}
    \label{fig:si_structures_4}
\end{figure*}

\begin{figure*}[p]
    \centering
    \includegraphics{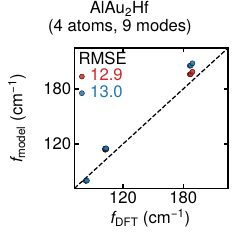}\hfill
    \includegraphics{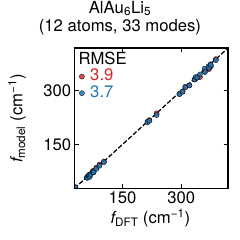}\hfill
    \includegraphics{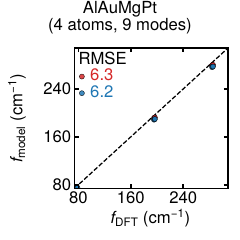}\hfill
    \includegraphics{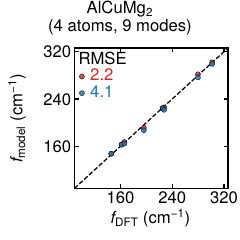}\\[2pt]
    \includegraphics{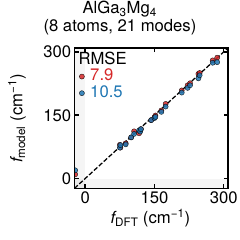}\hfill
    \includegraphics{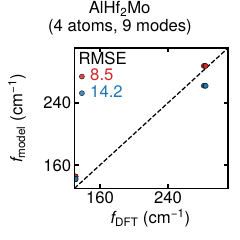}\hfill
    \includegraphics{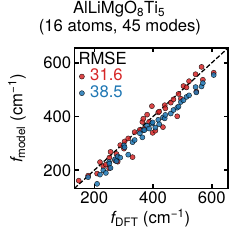}\hfill
    \includegraphics{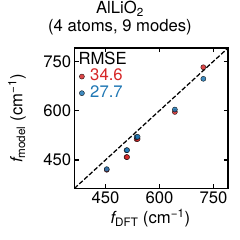}\\[2pt]
    \includegraphics{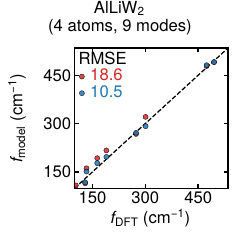}\hfill
    \includegraphics{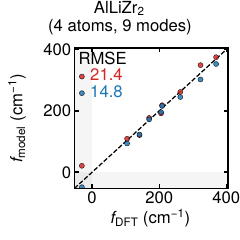}\hfill
    \includegraphics{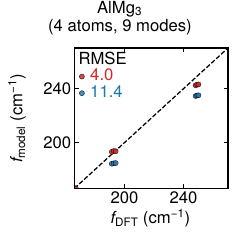}\hfill
    \includegraphics{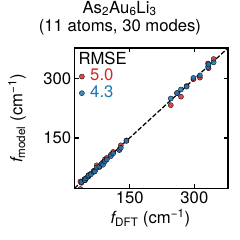}\\[2pt]
    \includegraphics{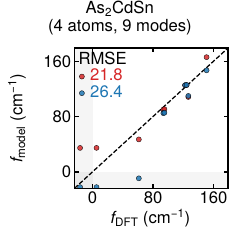}\hfill
    \includegraphics{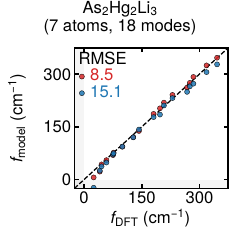}\hfill
    \includegraphics{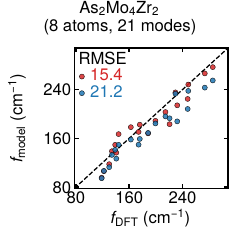}\hfill
    \includegraphics{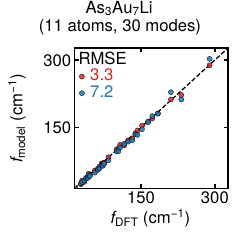}\\[2pt]
    \includegraphics{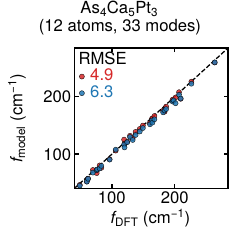}\hfill
    \includegraphics{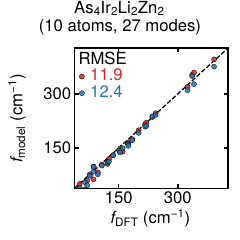}\hfill
    \includegraphics{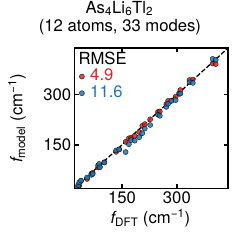}\hfill
    \includegraphics{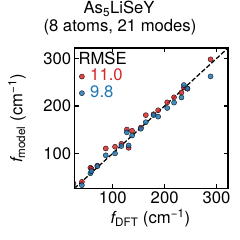}
    \caption{Eigenfrequency parity for individual test structures (part 5 of 17).}
    \label{fig:si_structures_5}
\end{figure*}

\begin{figure*}[p]
    \centering
    \includegraphics{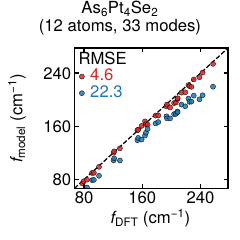}\hfill
    \includegraphics{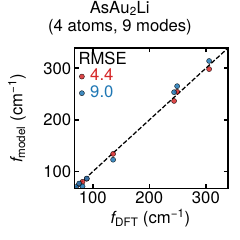}\hfill
    \includegraphics{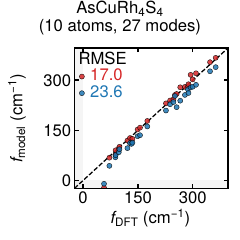}\hfill
    \includegraphics{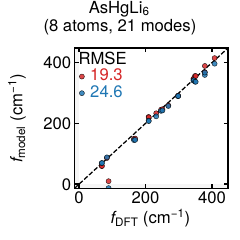}\\[2pt]
    \includegraphics{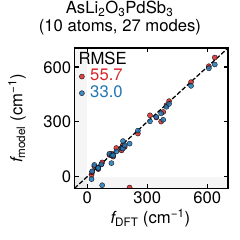}\hfill
    \includegraphics{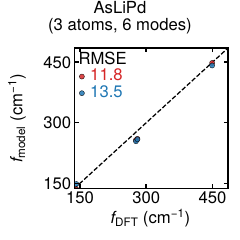}\hfill
    \includegraphics{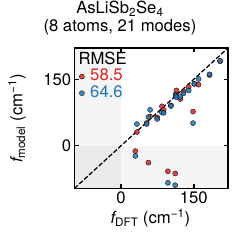}\hfill
    \includegraphics{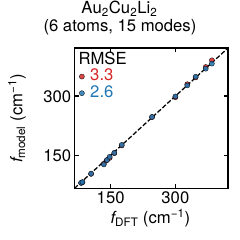}\\[2pt]
    \includegraphics{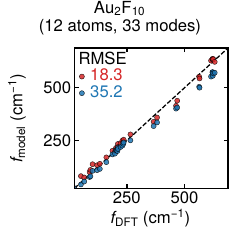}\hfill
    \includegraphics{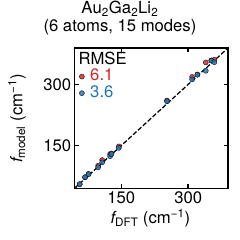}\hfill
    \includegraphics{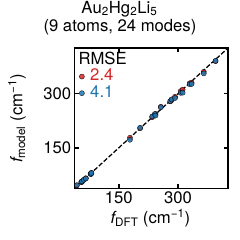}\hfill
    \includegraphics{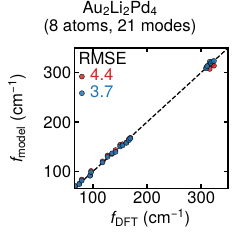}\\[2pt]
    \includegraphics{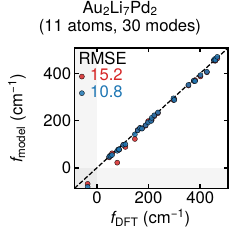}\hfill
    \includegraphics{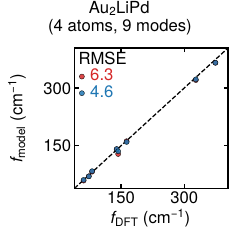}\hfill
    \includegraphics{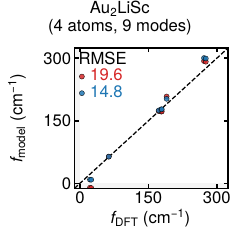}\hfill
    \includegraphics{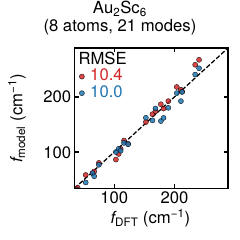}\\[2pt]
    \includegraphics{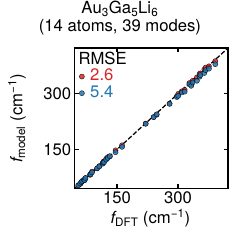}\hfill
    \includegraphics{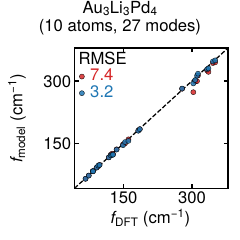}\hfill
    \includegraphics{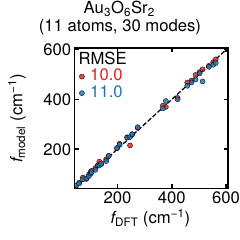}\hfill
    \includegraphics{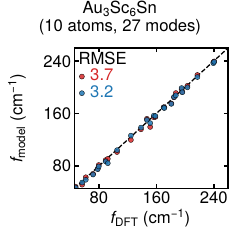}
    \caption{Eigenfrequency parity for individual test structures (part 6 of 17).}
    \label{fig:si_structures_6}
\end{figure*}

\begin{figure*}[p]
    \centering
    \includegraphics{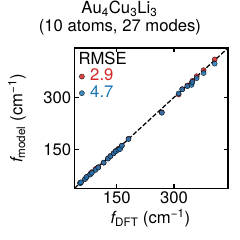}\hfill
    \includegraphics{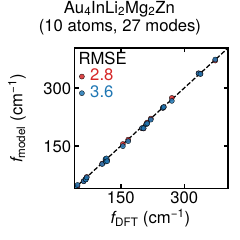}\hfill
    \includegraphics{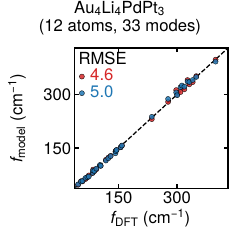}\hfill
    \includegraphics{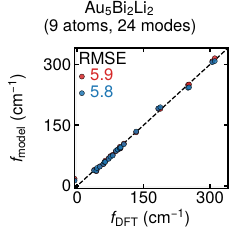}\\[2pt]
    \includegraphics{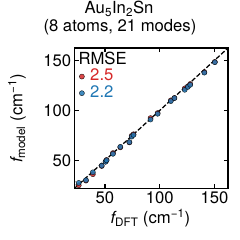}\hfill
    \includegraphics{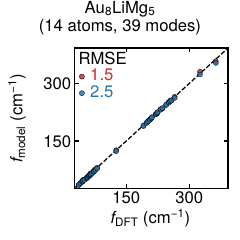}\hfill
    \includegraphics{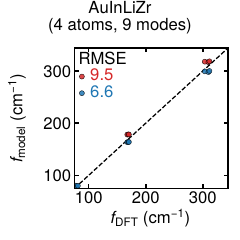}\hfill
    \includegraphics{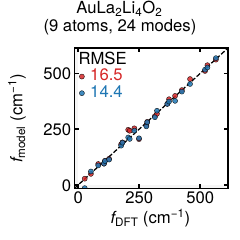}\\[2pt]
    \includegraphics{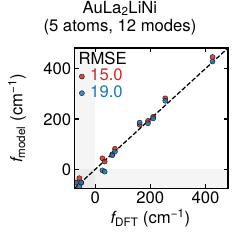}\hfill
    \includegraphics{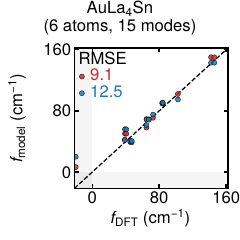}\hfill
    \includegraphics{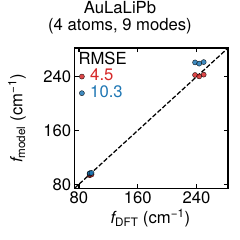}\hfill
    \includegraphics{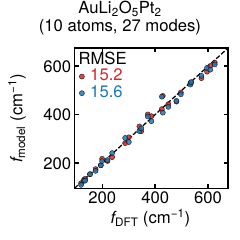}\\[2pt]
    \includegraphics{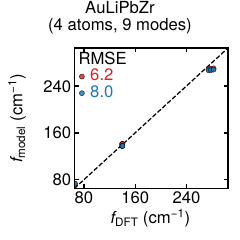}\hfill
    \includegraphics{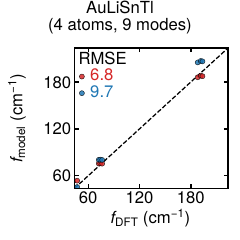}\hfill
    \includegraphics{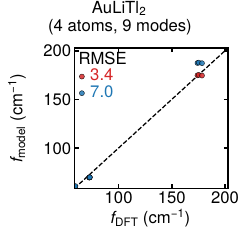}\hfill
    \includegraphics{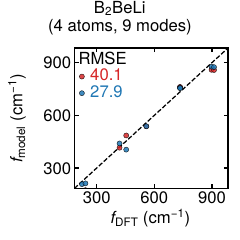}\\[2pt]
    \includegraphics{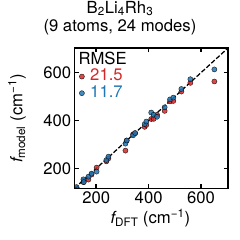}\hfill
    \includegraphics{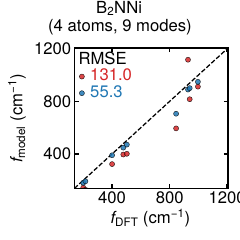}\hfill
    \includegraphics{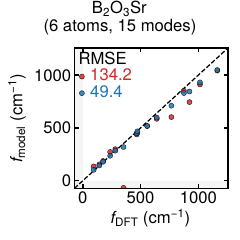}\hfill
    \includegraphics{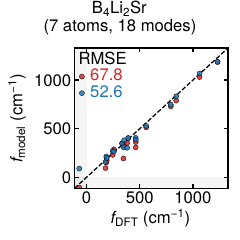}
    \caption{Eigenfrequency parity for individual test structures (part 7 of 17).}
    \label{fig:si_structures_7}
\end{figure*}

\begin{figure*}[p]
    \centering
    \includegraphics{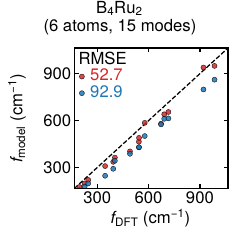}\hfill
    \includegraphics{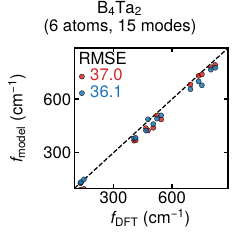}\hfill
    \includegraphics{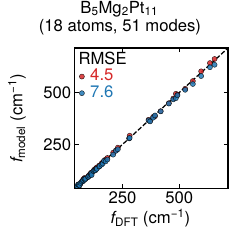}\hfill
    \includegraphics{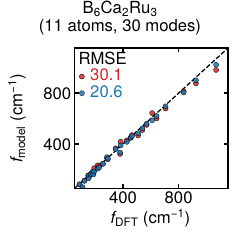}\\[2pt]
    \includegraphics{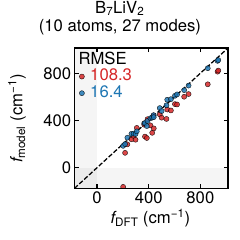}\hfill
    \includegraphics{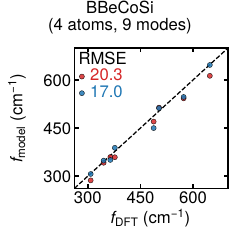}\hfill
    \includegraphics{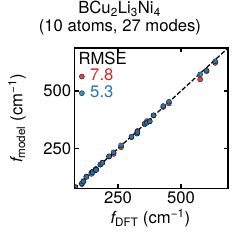}\hfill
    \includegraphics{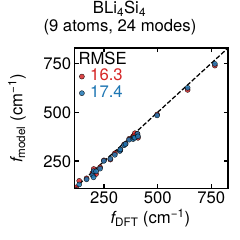}\\[2pt]
    \includegraphics{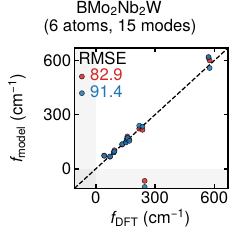}\hfill
    \includegraphics{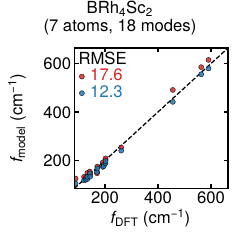}\hfill
    \includegraphics{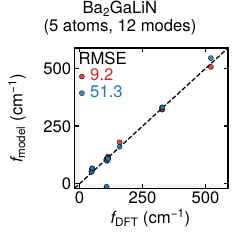}\hfill
    \includegraphics{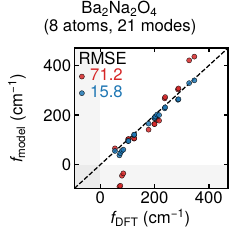}\\[2pt]
    \includegraphics{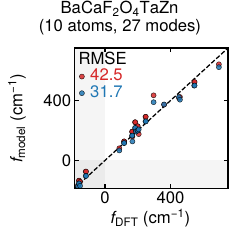}\hfill
    \includegraphics{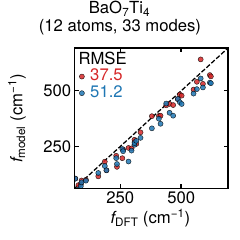}\hfill
    \includegraphics{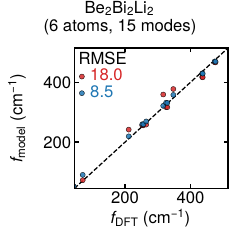}\hfill
    \includegraphics{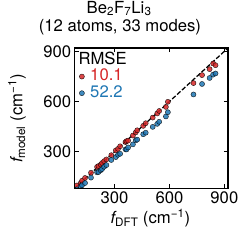}\\[2pt]
    \includegraphics{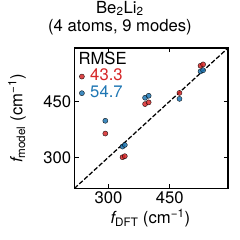}\hfill
    \includegraphics{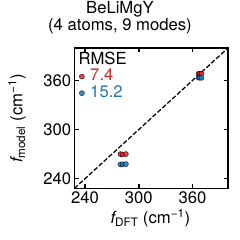}\hfill
    \includegraphics{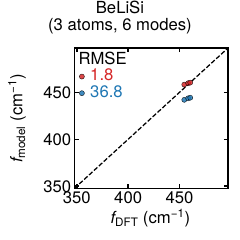}\hfill
    \includegraphics{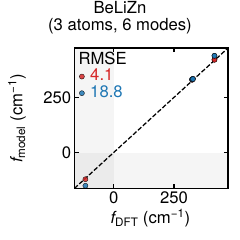}
    \caption{Eigenfrequency parity for individual test structures (part 8 of 17).}
    \label{fig:si_structures_8}
\end{figure*}

\begin{figure*}[p]
    \centering
    \includegraphics{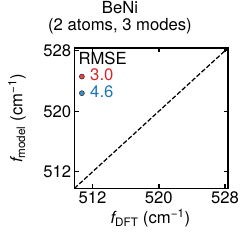}\hfill
    \includegraphics{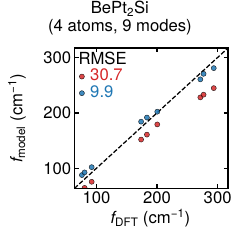}\hfill
    \includegraphics{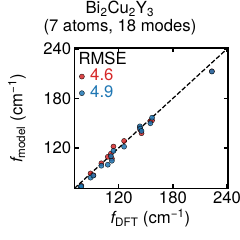}\hfill
    \includegraphics{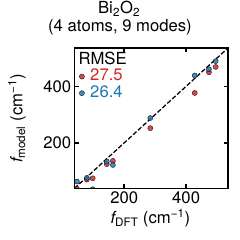}\\[2pt]
    \includegraphics{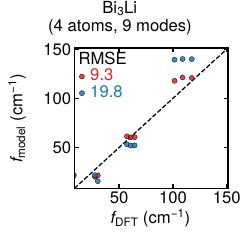}\hfill
    \includegraphics{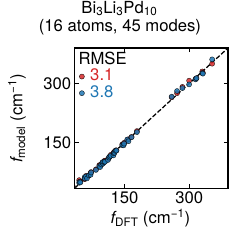}\hfill
    \includegraphics{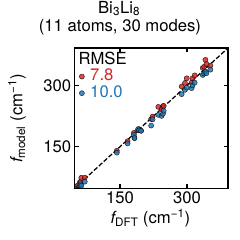}\hfill
    \includegraphics{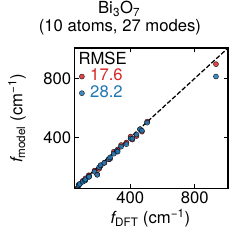}\\[2pt]
    \includegraphics{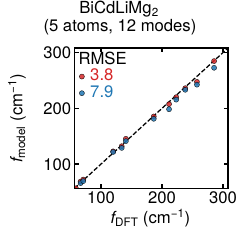}\hfill
    \includegraphics{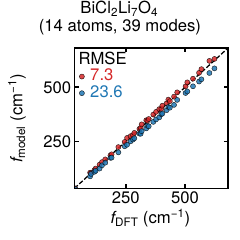}\hfill
    \includegraphics{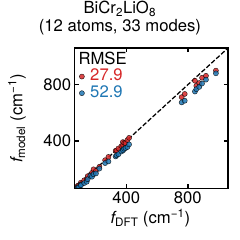}\hfill
    \includegraphics{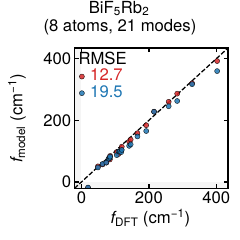}\\[2pt]
    \includegraphics{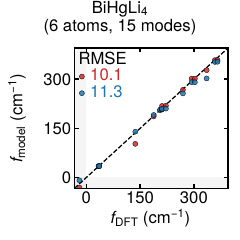}\hfill
    \includegraphics{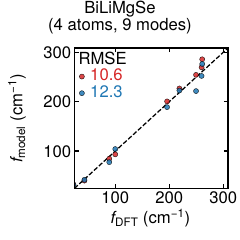}\hfill
    \includegraphics{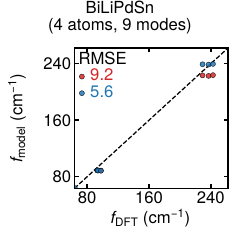}\hfill
    \includegraphics{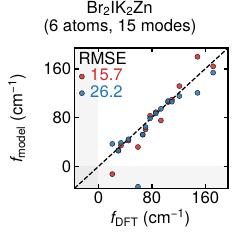}\\[2pt]
    \includegraphics{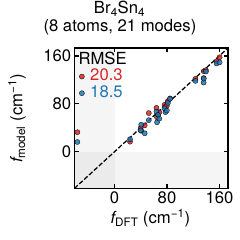}\hfill
    \includegraphics{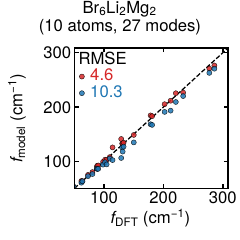}\hfill
    \includegraphics{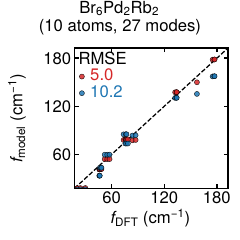}\hfill
    \includegraphics{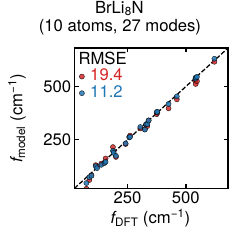}
    \caption{Eigenfrequency parity for individual test structures (part 9 of 17).}
    \label{fig:si_structures_9}
\end{figure*}

\begin{figure*}[p]
    \centering
    \includegraphics{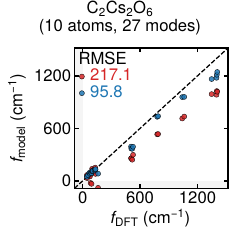}\hfill
    \includegraphics{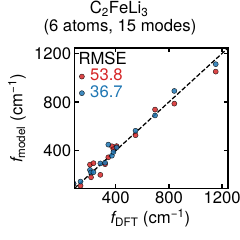}\hfill
    \includegraphics{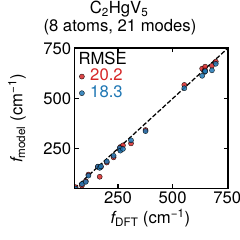}\hfill
    \includegraphics{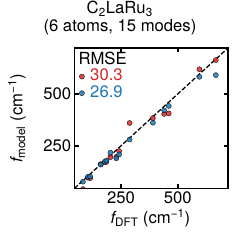}\\[2pt]
    \includegraphics{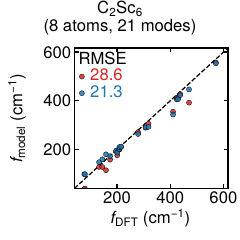}\hfill
    \includegraphics{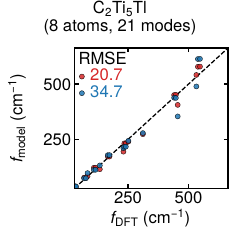}\hfill
    \includegraphics{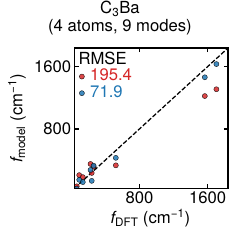}\hfill
    \includegraphics{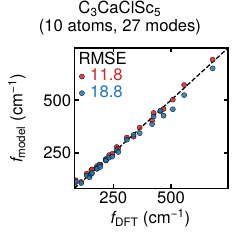}\\[2pt]
    \includegraphics{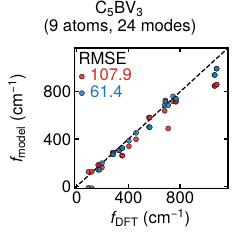}\hfill
    \includegraphics{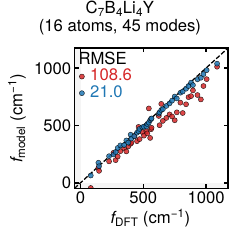}\hfill
    \includegraphics{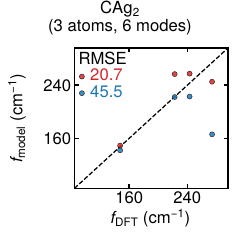}\hfill
    \includegraphics{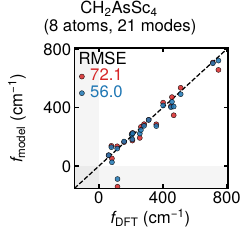}\\[2pt]
    \includegraphics{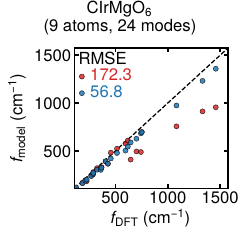}\hfill
    \includegraphics{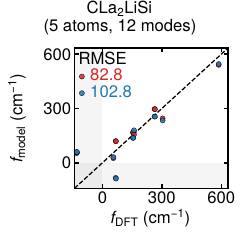}\hfill
    \includegraphics{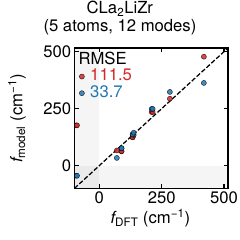}\hfill
    \includegraphics{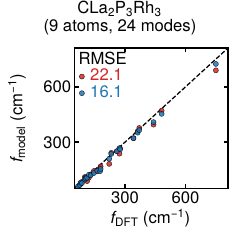}\\[2pt]
    \includegraphics{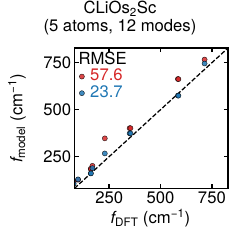}\hfill
    \includegraphics{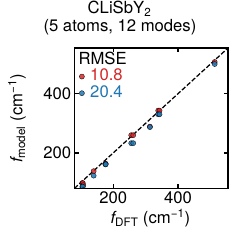}\hfill
    \includegraphics{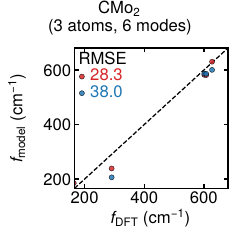}\hfill
    \includegraphics{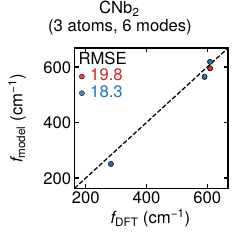}
    \caption{Eigenfrequency parity for individual test structures (part 10 of 17).}
    \label{fig:si_structures_10}
\end{figure*}

\begin{figure*}[p]
    \centering
    \includegraphics{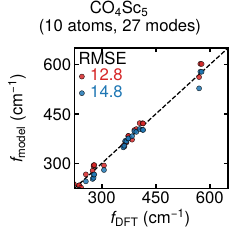}\hfill
    \includegraphics{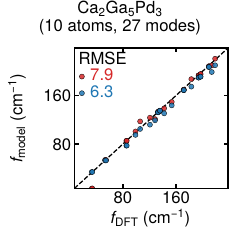}\hfill
    \includegraphics{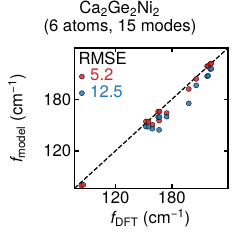}\hfill
    \includegraphics{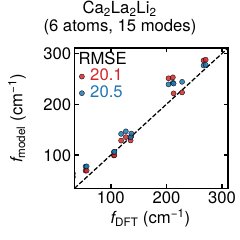}\\[2pt]
    \includegraphics{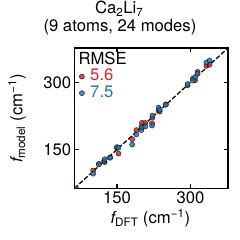}\hfill
    \includegraphics{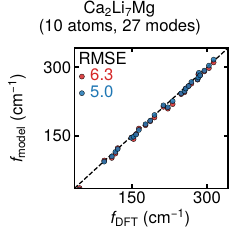}\hfill
    \includegraphics{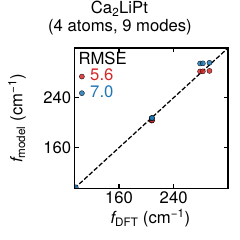}\hfill
    \includegraphics{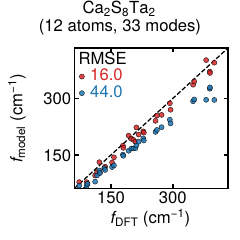}\\[2pt]
    \includegraphics{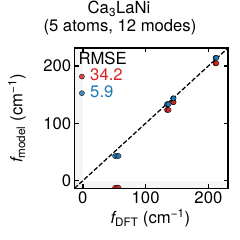}\hfill
    \includegraphics{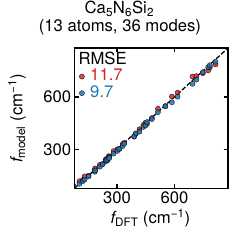}\hfill
    \includegraphics{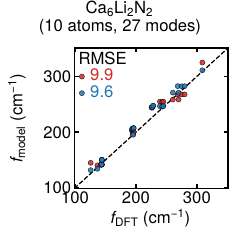}\hfill
    \includegraphics{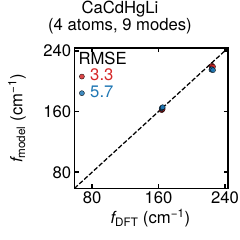}\\[2pt]
    \includegraphics{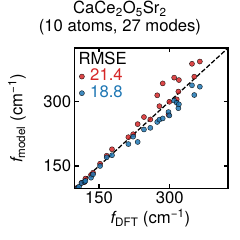}\hfill
    \includegraphics{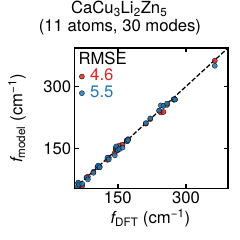}\hfill
    \includegraphics{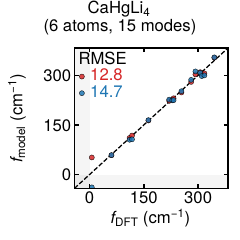}\hfill
    \includegraphics{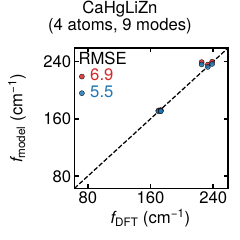}\\[2pt]
    \includegraphics{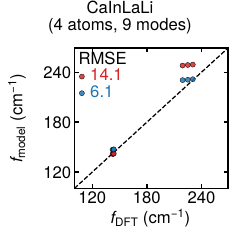}\hfill
    \includegraphics{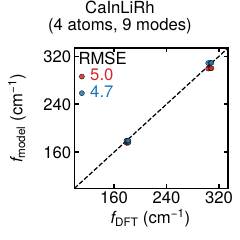}\hfill
    \includegraphics{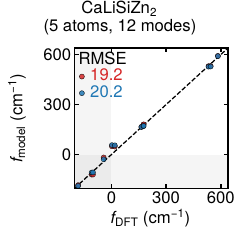}\hfill
    \includegraphics{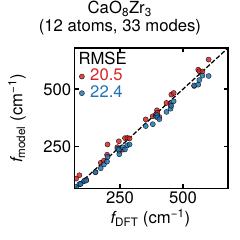}
    \caption{Eigenfrequency parity for individual test structures (part 11 of 17).}
    \label{fig:si_structures_11}
\end{figure*}

\begin{figure*}[p]
    \centering
    \includegraphics{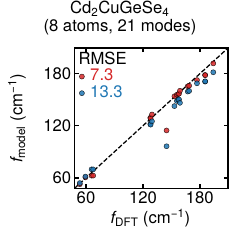}\hfill
    \includegraphics{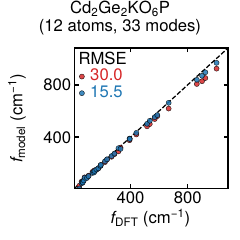}\hfill
    \includegraphics{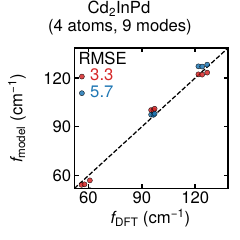}\hfill
    \includegraphics{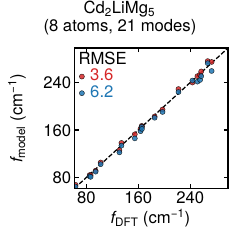}\\[2pt]
    \includegraphics{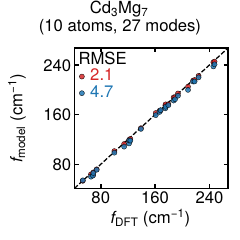}\hfill
    \includegraphics{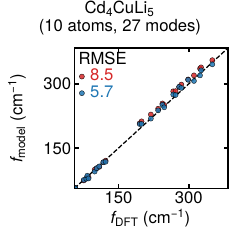}\hfill
    \includegraphics{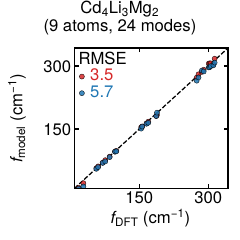}\hfill
    \includegraphics{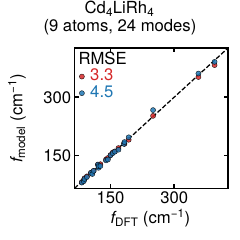}\\[2pt]
    \includegraphics{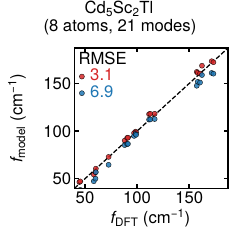}\hfill
    \includegraphics{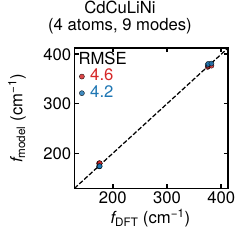}\hfill
    \includegraphics{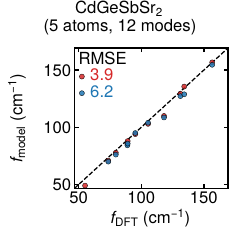}\hfill
    \includegraphics{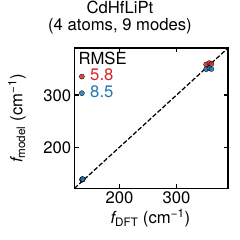}\\[2pt]
    \includegraphics{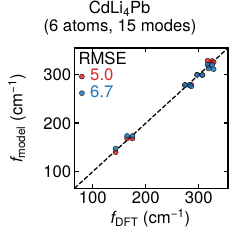}\hfill
    \includegraphics{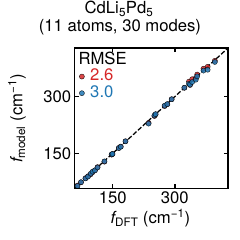}\hfill
    \includegraphics{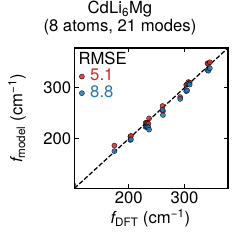}\hfill
    \includegraphics{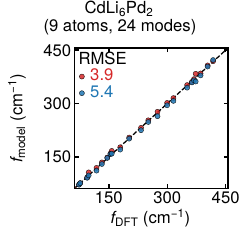}\\[2pt]
    \includegraphics{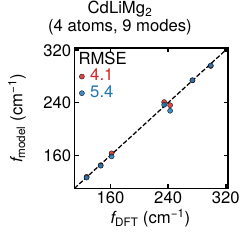}\hfill
    \includegraphics{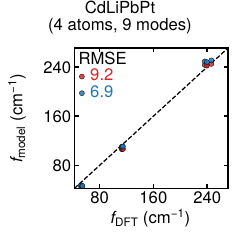}\hfill
    \includegraphics{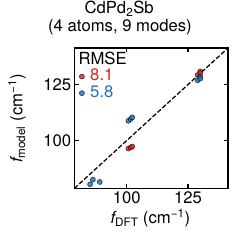}\hfill
    \includegraphics{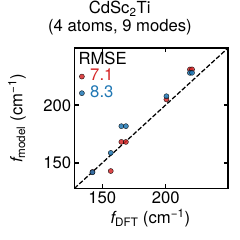}
    \caption{Eigenfrequency parity for individual test structures (part 12 of 17).}
    \label{fig:si_structures_12}
\end{figure*}

\begin{figure*}[p]
    \centering
    \includegraphics{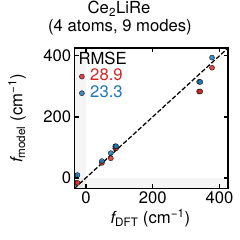}\hfill
    \includegraphics{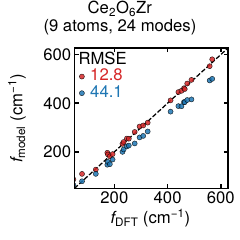}\hfill
    \includegraphics{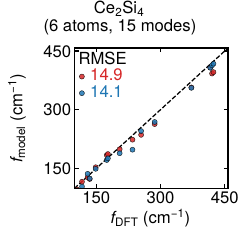}\hfill
    \includegraphics{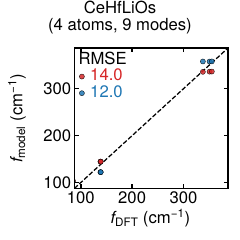}\\[2pt]
    \includegraphics{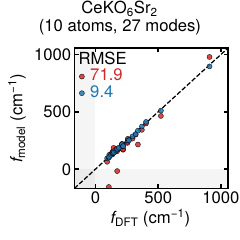}\hfill
    \includegraphics{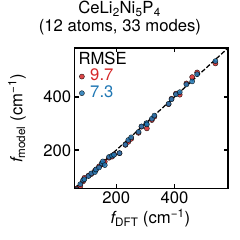}\hfill
    \includegraphics{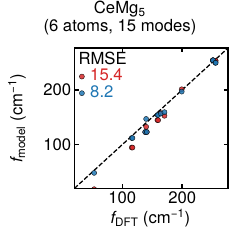}\hfill
    \includegraphics{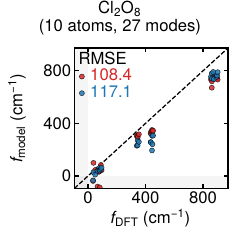}\\[2pt]
    \includegraphics{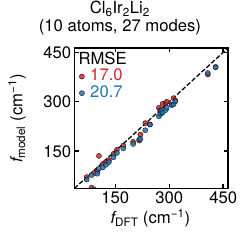}\hfill
    \includegraphics{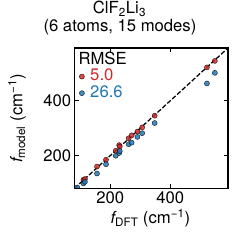}\hfill
    \includegraphics{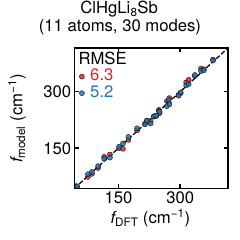}\hfill
    \includegraphics{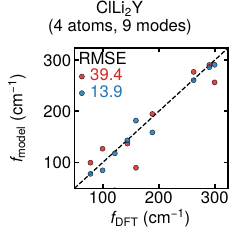}\\[2pt]
    \includegraphics{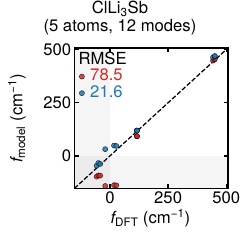}\hfill
    \includegraphics{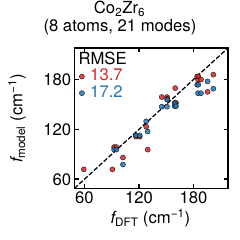}\hfill
    \includegraphics{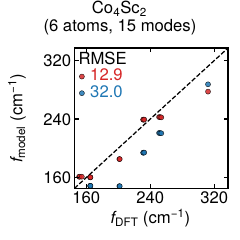}\hfill
    \includegraphics{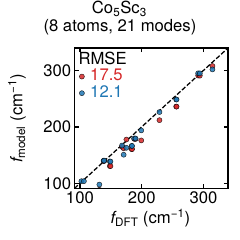}\\[2pt]
    \includegraphics{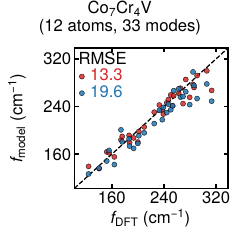}\hfill
    \includegraphics{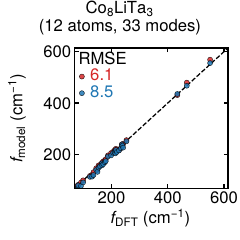}\hfill
    \includegraphics{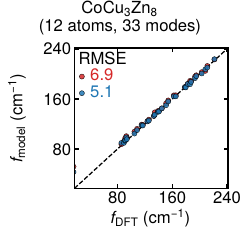}\hfill
    \includegraphics{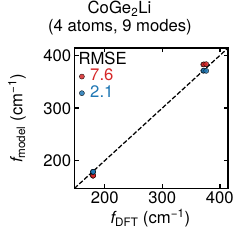}
    \caption{Eigenfrequency parity for individual test structures (part 13 of 17).}
    \label{fig:si_structures_13}
\end{figure*}

\begin{figure*}[p]
    \centering
    \includegraphics{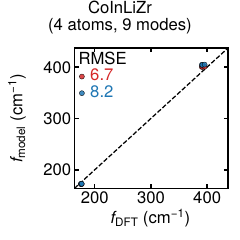}\hfill
    \includegraphics{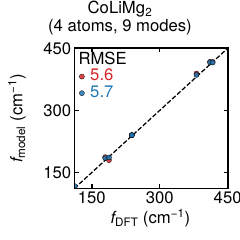}\hfill
    \includegraphics{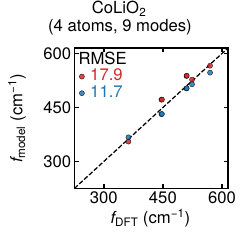}\hfill
    \includegraphics{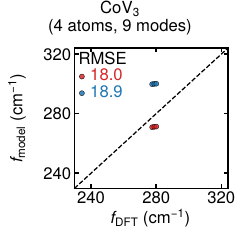}\\[2pt]
    \includegraphics{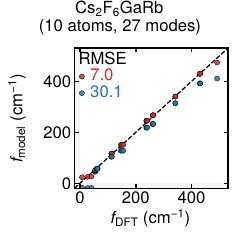}\hfill
    \includegraphics{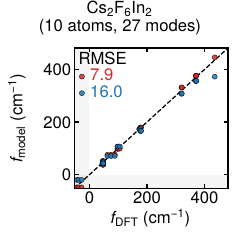}\hfill
    \includegraphics{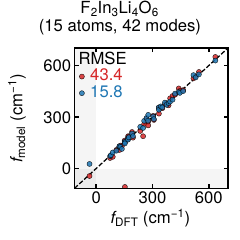}\hfill
    \includegraphics{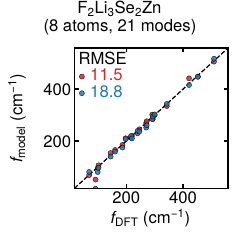}\\[2pt]
    \includegraphics{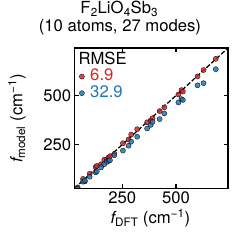}\hfill
    \includegraphics{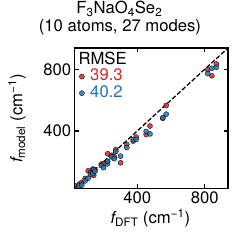}\hfill
    \includegraphics{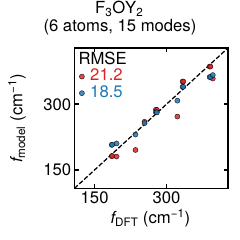}\hfill
    \includegraphics{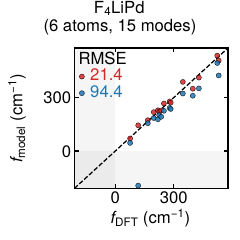}\\[2pt]
    \includegraphics{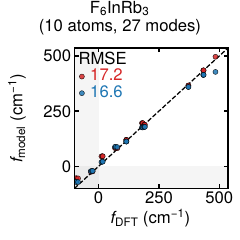}\hfill
    \includegraphics{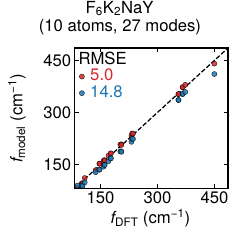}\hfill
    \includegraphics{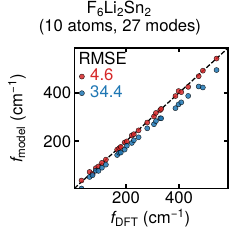}\hfill
    \includegraphics{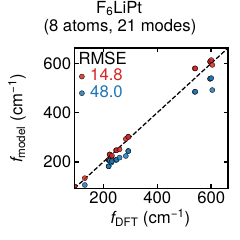}\\[2pt]
    \includegraphics{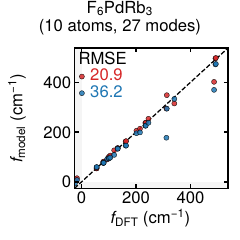}\hfill
    \includegraphics{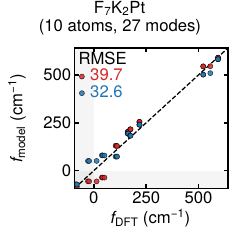}\hfill
    \includegraphics{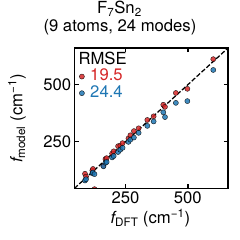}\hfill
    \includegraphics{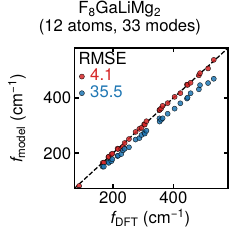}
    \caption{Eigenfrequency parity for individual test structures (part 14 of 17).}
    \label{fig:si_structures_14}
\end{figure*}

\begin{figure*}[p]
    \centering
    \includegraphics{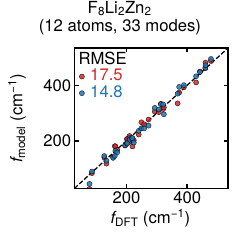}\hfill
    \includegraphics{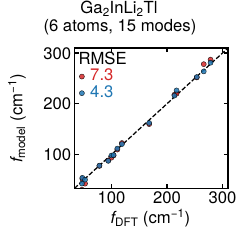}\hfill
    \includegraphics{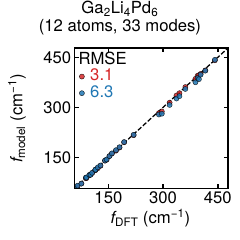}\hfill
    \includegraphics{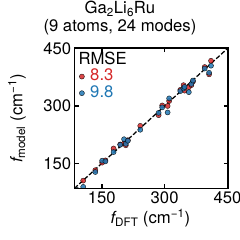}\\[2pt]
    \includegraphics{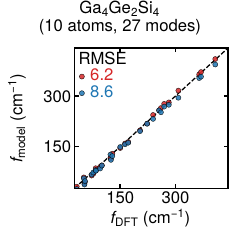}\hfill
    \includegraphics{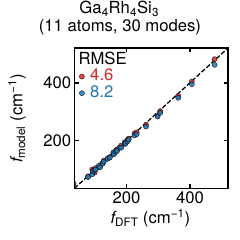}\hfill
    \includegraphics{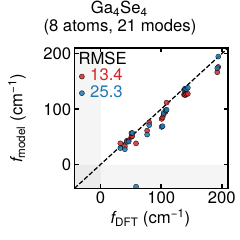}\hfill
    \includegraphics{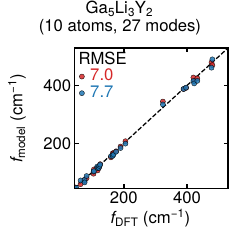}\\[2pt]
    \includegraphics{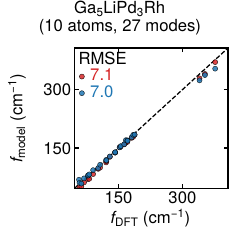}\hfill
    \includegraphics{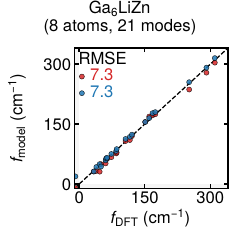}\hfill
    \includegraphics{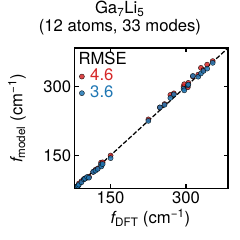}\hfill
    \includegraphics{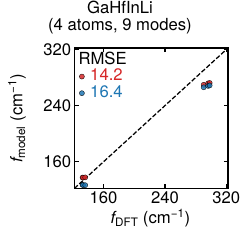}\\[2pt]
    \includegraphics{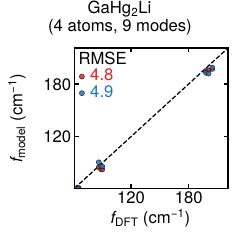}\hfill
    \includegraphics{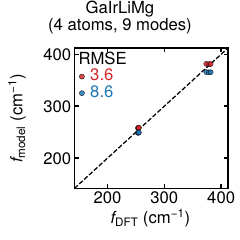}\hfill
    \includegraphics{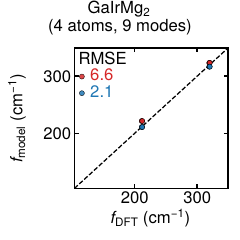}\hfill
    \includegraphics{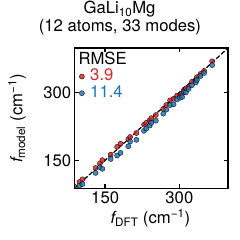}\\[2pt]
    \includegraphics{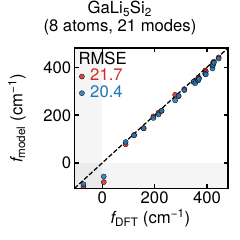}\hfill
    \includegraphics{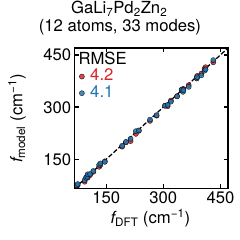}\hfill
    \includegraphics{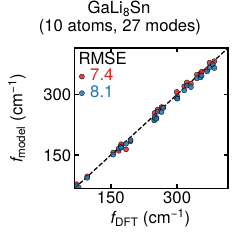}\hfill
    \includegraphics{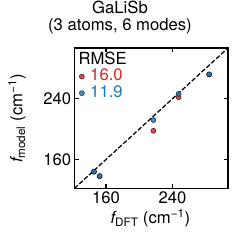}
    \caption{Eigenfrequency parity for individual test structures (part 15 of 17).}
    \label{fig:si_structures_15}
\end{figure*}

\begin{figure*}[p]
    \centering
    \includegraphics{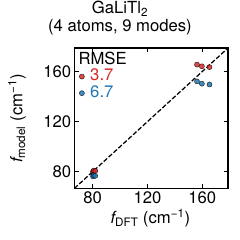}\hfill
    \includegraphics{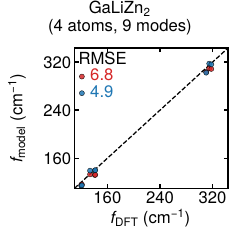}\hfill
    \includegraphics{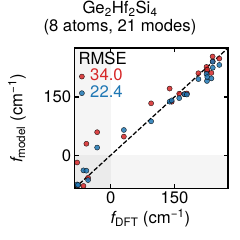}\hfill
    \includegraphics{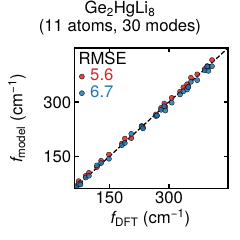}\\[2pt]
    \includegraphics{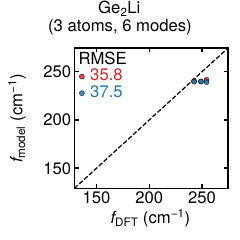}\hfill
    \includegraphics{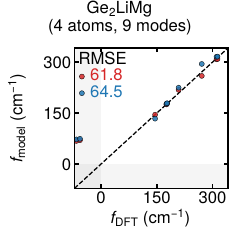}\hfill
    \includegraphics{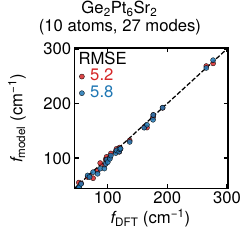}\hfill
    \includegraphics{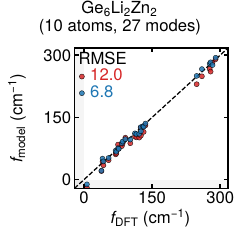}\\[2pt]
    \includegraphics{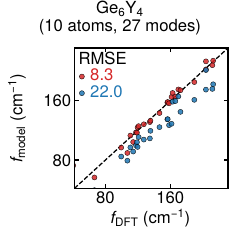}\hfill
    \includegraphics{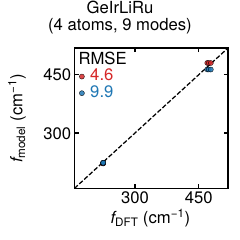}\hfill
    \includegraphics{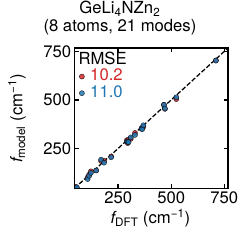}\hfill
    \includegraphics{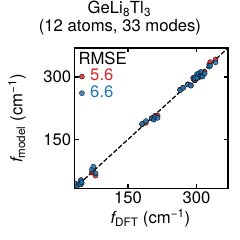}\\[2pt]
    \includegraphics{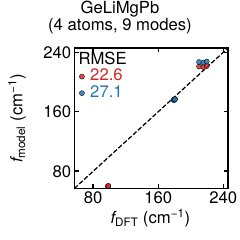}\hfill
    \includegraphics{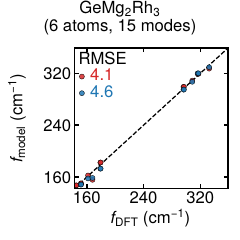}\hfill
    \includegraphics{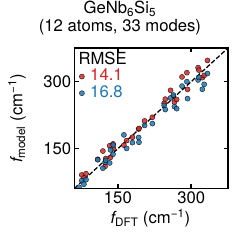}\hfill
    \includegraphics{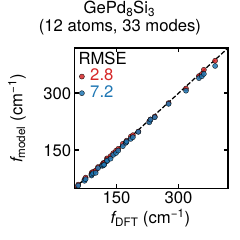}\\[2pt]
    \includegraphics{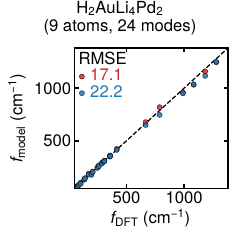}\hfill
    \includegraphics{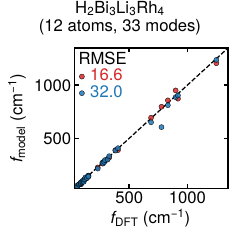}\hfill
    \includegraphics{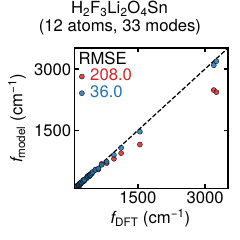}\hfill
    \includegraphics{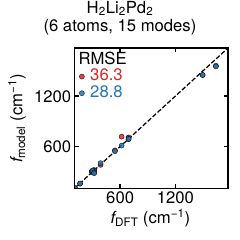}
    \caption{Eigenfrequency parity for individual test structures (part 16 of 17).}
    \label{fig:si_structures_16}
\end{figure*}

\begin{figure*}[p]
    \centering
    \includegraphics{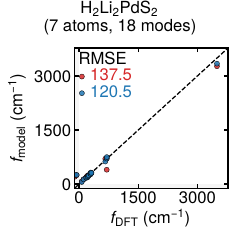}\hfill
    \includegraphics{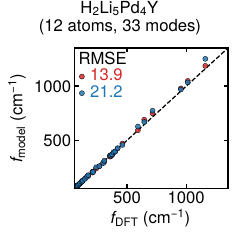}\hfill
    \includegraphics{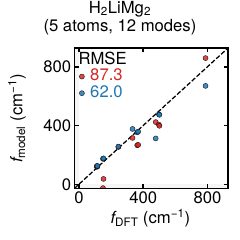}\hfill
    \includegraphics{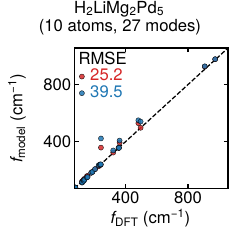}\\[2pt]
    \includegraphics{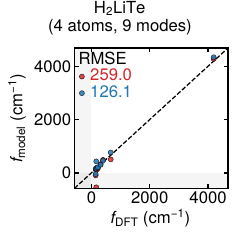}\hfill
    \includegraphics{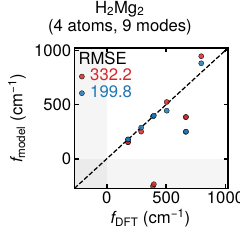}\hfill
    \includegraphics{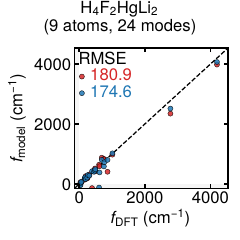}\hfill
    \includegraphics{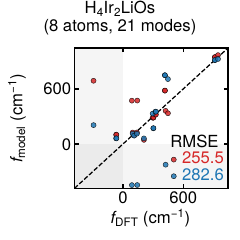}\\[2pt]
    \includegraphics{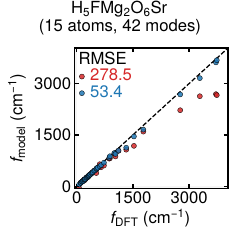}\hfill
    \includegraphics{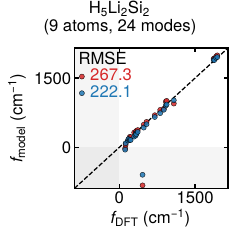}\hfill
    \includegraphics{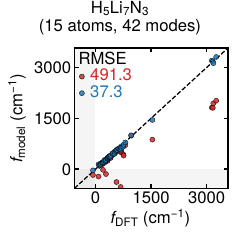}\hfill
    \includegraphics{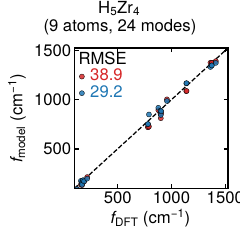}\\[2pt]
    \includegraphics{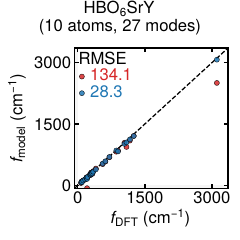}\hfill
    \includegraphics{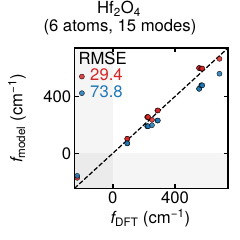}\hfill
    \includegraphics{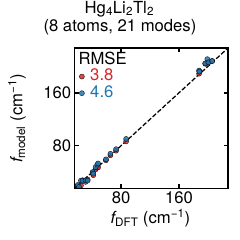}
    \caption{Eigenfrequency parity for individual test structures (part 17 of 17).}
    \label{fig:si_structures_17}
\end{figure*}

Per-structure eigenfrequency parity plots for all 335 test structures are shown in Figs.~\ref{fig:si_structures_1}--\ref{fig:si_structures_17}.
Panels are ordered alphabetically by chemical formula and read from left to right and top to bottom; the title of each panel gives the formula, the number of atoms and the number of optical modes, and the legend gives the per-structure RMSE of FiTPES (red) and MatPES (blue).
As in Fig.~8 of the main text, the models are evaluated at the DFT-relaxed structure, each model mode is paired with a DFT mode by eigenvector, and the three acoustic modes are removed.
The DFT phonon calculations are not a random subset of the test set: they exist only for structures whose formulas sort alphabetically before Hg$_4$Li$_2$Tl$_2$, and for about half of those.
The subset therefore over-represents elements early in the alphabet and contains no Mn.
The molecular crystals C$_2$H$_4$ and H$_6$N$_2$, and C$_2$Ca$_2$O$_6$, whose DFT phonon calculation used a different crystal structure, are not part of the 341 structures with phonons of all three methods.
Of these 341, we leave out the one-atom cell of Cs, which has no optical modes, and the structures removed by the force filter (Section~II~E of the main text).
For a typical intermetallic such as Ag$_2$Al$_2$ (Fig.~\ref{fig:si_structures_1}), both models reproduce all modes within a few cm$^{-1}$ (RMSE 4.5 and 2.8~cm$^{-1}$), which is representative of the bulk of the test set.
The largest FiTPES errors arise in H-containing structures with covalent X--H bonds.
In the lithium amide-imide H$_5$Li$_7$N$_3$ (Fig.~\ref{fig:si_structures_17}), FiTPES reproduces all modes below 1000~cm$^{-1}$ but softens the four N--H stretching modes at 3140--3260~cm$^{-1}$ to 1810--2020~cm$^{-1}$ (RMSE 491.3 versus 37.3~cm$^{-1}$ for MatPES).
In the carbonate C$_2$Cs$_2$O$_6$ (Fig.~\ref{fig:si_structures_10}), FiTPES softens the C--O stretching modes at 1350--1410~cm$^{-1}$ to $\sim$980--1030~cm$^{-1}$, whereas MatPES places them at $\sim$1160--1240~cm$^{-1}$ (RMSE 217.1 and 95.8~cm$^{-1}$).
Both models fail for the hydride H$_2$Mg$_2$ (Fig.~\ref{fig:si_structures_17}), where they soften the two H modes at 665~cm$^{-1}$ to 384 (FiTPES) and 248~cm$^{-1}$ (MatPES).
FiTPES also turns the two H modes at 389 and 396~cm$^{-1}$ imaginary ($-253$ and $-234$~cm$^{-1}$), which MatPES reproduces within 2~cm$^{-1}$, so that the RMSE is larger for FiTPES (332.2 and 199.8~cm$^{-1}$).
Across the full set, the high-frequency errors of both models are concentrated in a small number of X--H-containing structures, and FiTPES is primarily affected for N--H and O--H stretching modes and for C--O modes, which are displaced by little more than their zero-point amplitude in the one-shot finite-temperature training data.

\clearpage

\clearpage

\clearpage

\clearpage

\clearpage

\clearpage

\clearpage

\clearpage

\clearpage

\clearpage

\clearpage

\clearpage

\clearpage

\clearpage

\clearpage

\clearpage

\clearpage

\clearpage

\section{Generating one-shot configurations with VASP}
\label{sec:si_vasp}
In this section, we list the VASP input used to generate the one-shot configurations of FiTPES (Section~II~B of the main text).

The one-shot configuration of each supercell is generated in two VASP runs.
Both runs use the machine-learning plugin, so that the forces for the finite-difference phonon calculation are computed with MACE-OMAT instead of DFT.
The first run computes the phonons of the supercell with the following INCAR tags,
\begin{lstlisting}[basicstyle=\ttfamily\small]
PLUGINS/MACHINE_LEARNING = True
IBRION = 6
PHON_LMC = True
PHON_NSTRUCT = 0
PHON_NTLIST = 1
LH5 = True
\end{lstlisting}
\noindent The temperature $T$ is then computed from the real eigenfrequencies printed in the OUTCAR file using Eq.~(4) of the main text.
The second run generates the displaced configuration at this temperature, with the lowest 5\% of the modes removed, using the additional tags,
\begin{lstlisting}[basicstyle=\ttfamily\small]
PHON_TLIST = T
PHON_LTHRESHOLD = True
PHON_THRESHOLD = 0.05
\end{lstlisting}
\noindent The universal potential is selected in the file \texttt{vasp\_plugin.py},
\begin{lstlisting}[language=Python, basicstyle=\ttfamily\small]
from mace.calculators import mace_mp

def machine_learning():
    """universal force field used for the phonon calculation"""
    return mace_mp(model=MACE_OMAT_MODEL, default_dtype="float64")
\end{lstlisting}
\noindent where \texttt{MACE\_OMAT\_MODEL} is the path to the MACE-OMAT model file.
The displaced configuration is written to a POSCAR file, which is then used for the DFT single point with the settings of Section~II~C of the main text.

\clearpage

\section{Validation errors during training}
\label{sec:si_training}
\begin{figure}[htbp]
    \centering
    \includegraphics{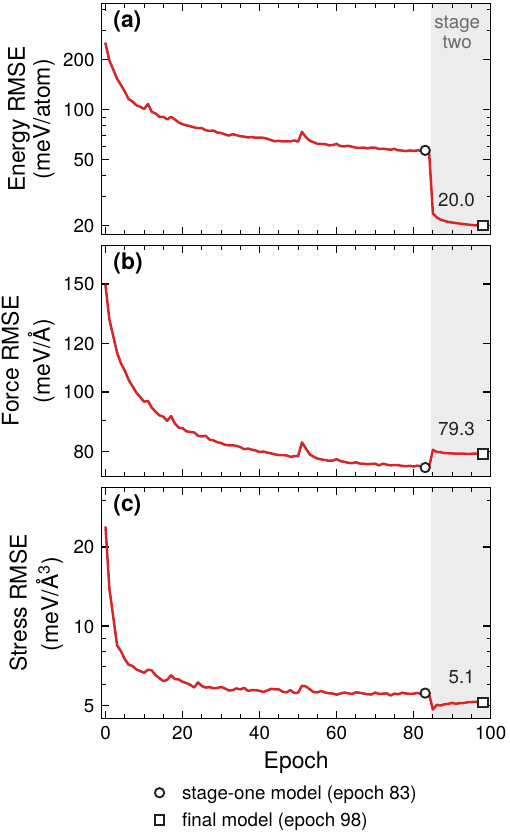}
    \caption{Root-mean-square errors of the FiTPES model on the validation set against the training epoch for (a) energies, (b) forces and (c) stresses, on a logarithmic scale.
    The shaded region marks the second training stage, in which the energy and stress weights are increased.
    Open markers denote the stage-one model (epoch 83, circle) and the final model used in this work (epoch 98, square), and the numbers give the errors of the final model.}
    \label{fig:si_learning_curve}
\end{figure}

In this section, we show the validation errors of the FiTPES model during training (Section~II~D of the main text).
Fig.~\ref{fig:si_learning_curve} shows the root-mean-square errors (red) of the energies, forces and stresses on the validation set against the training epoch.
We find that the errors of all three quantities decrease rapidly during the first $\sim$20 epochs and change only slowly after $\sim$60 epochs.
At the start of the second stage (epoch 85), the energy error drops from 56.1 to 23.7~meV/atom and decreases further to 20.0~meV/atom at epoch 98.
At the same time, the force error increases from 75.5 to $\sim$80~meV/\AA.
This increase is a consequence of the larger energy weight in the loss function of the second stage.
The stress error changes only slightly.
Note that all three errors increase briefly at epoch 51 and recover within a few epochs.

\clearpage

\section{Relaxations: fixed cell, lattice errors and relaxations from the DFT structure}
\label{sec:si_fixed_cell}
In this section, we give the structure-by-structure comparison of the fixed-cell relaxations and the shape relaxations, the lattice errors of the shape relaxations and the relaxations started from the DFT structure (Section~IV~A of the main text).
All displacements are given as the normalised RMS displacement per atom $\Delta_{\text{RMS}}$ between the model- and the DFT-relaxed structure, i.e.\ the RMS displacement computed from fractional coordinates after removing the rigid translation, divided by the typical interatomic distance (Eq.~(5) of the main text).

\begin{figure}[htbp]
    \centering
    \includegraphics{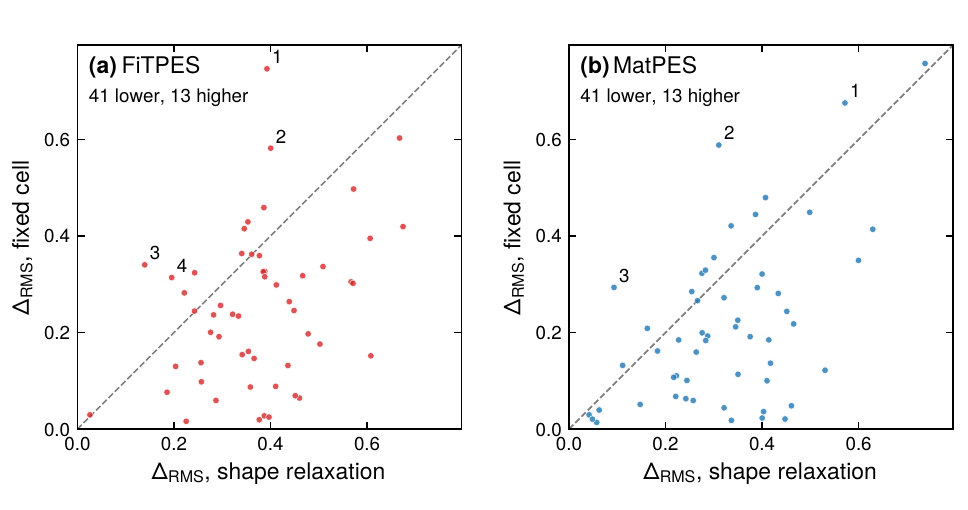}
    \caption{Normalised RMS displacement $\Delta_{\text{RMS}}$ with a fixed cell against $\Delta_{\text{RMS}}$ with shape relaxation for the 54 high-norm test structures for (a) FiTPES (red) and (b) MatPES (blue).
    Points below the diagonal (dashed line) have a smaller displacement with a fixed cell, and the number of structures below and above the diagonal is given in each panel.
    Structures whose $\Delta_{\text{RMS}}$ increases by more than 0.1 are numbered, i.e.\ (a) 1, H$_8$I$_2$PPd; 2, H$_8$I$_4$N$_2$RbS; 3, Cd$_2$Ge$_2$KO$_6$P; 4, Au$_2$Cs$_2$Sb$_6$ and (b) 1, H$_2$F$_3$Li$_2$O$_4$Sn; 2, Cl$_{12}$FNb$_2$O$_2$Te$_3$; 3, Ag$_2$S$_4$Te$_2$Tl$_4$.}
    \label{fig:si_fixed_cell}
\end{figure}

Fig.~\ref{fig:si_fixed_cell} shows $\Delta_{\text{RMS}}$ with a fixed cell against $\Delta_{\text{RMS}}$ with shape relaxation for the 54 high-norm structures, for FiTPES (red) and MatPES (blue).
We find that fixing the cell lowers $\Delta_{\text{RMS}}$ for 41 of the 54 structures with each model (points below the dashed diagonal).
$\Delta_{\text{RMS}}$ increases by more than 0.1 for four structures with FiTPES and three with MatPES, which are numbered in the figure and named in the caption.
In these compounds, soft degrees of freedom likely allow the structure to relax into a neighbouring local minimum of a shallow energy surface.

\begin{figure}[htbp]
    \centering
    \includegraphics{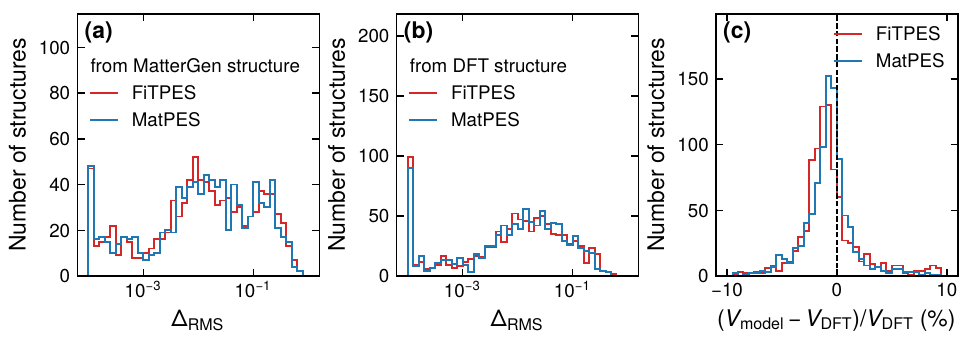}
    \caption{Shape relaxations of FiTPES (red) and MatPES (blue) compared with DFT for the 962 test structures.
    (a) Normalised RMS displacement $\Delta_{\text{RMS}}$ after relaxing from the generated structure; (b) $\Delta_{\text{RMS}}$ after relaxing from the DFT-relaxed structure; (c) volume error $(V_{\text{model}} - V_{\text{DFT}})/V_{\text{DFT}}$ after relaxing from the generated structure.
    Panels (a) and (b) use logarithmic bins, and values below $10^{-4}$ are counted in the first bin; in (c), 64 FiTPES and 54 MatPES structures lie outside the plotted range of $\pm 10\%$.}
    \label{fig:si_from_dft}
\end{figure}

Fig.~\ref{fig:si_from_dft}(a) and (b) compare $\Delta_{\text{RMS}}$ for all 962 test structures after relaxing from the generated structure and after relaxing from the DFT-relaxed structure.
Relaxed from the generated structure, the distribution has two peaks, i.e.\ most structures end with $\Delta_{\text{RMS}} \approx 0.01$, and a second group ends with $\Delta_{\text{RMS}} \approx 0.1$--0.3 in a different arrangement.
Relaxed from the DFT structure, most of this second group disappears, and $\Delta_{\text{RMS}}$ exceeds 0.2 for only 50 structures with FiTPES and 32 with MatPES.
The DFT minimum is therefore also a minimum of both models for most structures.
Fig.~\ref{fig:si_from_dft}(c) shows the volume error of the shape relaxations from the generated structure.
Both distributions are narrow, with a median absolute volume error of 1.6\% for FiTPES and 1.2\% for MatPES, and the volume error exceeds 5\% for 141 and 115 structures, respectively.

\clearpage

\section{Model crystal for the one-shot illustration}
\label{sec:si_model_crystal}
In this section, we describe the model crystal used in Fig.~2(c,d) of the main text to compare a snapshot from an MD trajectory with the one-shot configuration.
The model is a two-dimensional illustration of the method, not FiTPES data.

The crystal is a square lattice of $8 \times 8 = 64$ atoms with a lattice constant of 2.8~\AA\ and periodic boundary conditions.
The atoms alternate between the masses of Na (22.99~amu) and Cl (35.45~amu), as in a rock-salt layer.
Neighbouring atoms are connected by harmonic springs along the bond, with a spring constant of $k_1 = 2.0$~eV/\AA$^2$ between nearest neighbours and $k_2 = 0.6$~eV/\AA$^2$ between next-nearest neighbours.
The next-nearest-neighbour springs are needed to give the square lattice a finite resistance to shear.
A spring of constant $k$ between atoms $\kappa$ and $\kappa'$ along the unit vector $\hat{\mathbf{r}}_{\kappa\kappa'}$ contributes the force-constant block,
\begin{equation}
\Phi_{\kappa\alpha,\kappa'\beta} = -k\, \hat{r}_{\kappa\kappa',\alpha}\, \hat{r}_{\kappa\kappa',\beta}
\end{equation}
\noindent and the diagonal blocks are set so that each row sums to zero, i.e.\ $\Phi_{\kappa\alpha,\kappa\beta} = -\sum_{\kappa' \neq \kappa} \Phi_{\kappa\alpha,\kappa'\beta}$, which ensures that a rigid translation costs no energy.

We diagonalise the dynamical matrix $\Phi_{\kappa\alpha,\kappa'\beta}/\sqrt{M_\kappa M_{\kappa'}}$ to obtain the 128 modes of the crystal.
Two modes are the rigid translations with zero frequency, and the other 126 modes lie between 1.7 and 9.6~THz.
We then apply the same protocol as for FiTPES (Section~II~B of the main text).
The temperature is set from the mean of the real frequencies, $T = \hbar\bar{\omega}/k_B = 309$~K, and the lowest 5\% of the modes (6 of 128) are removed, i.e.\ the two translations and the four lowest optical modes, which leaves 122 modes.
The standard deviation $\sigma_{\nu,T}$ of each mode follows from Eq.~(2) of the main text.

The one-shot configuration sets every amplitude to $\pm\sigma_{\nu,T}$, with random signs (Eq.~(3) of the main text), and the amplitudes are converted into atomic displacements with Eq.~(1) of the main text.
For the MD snapshot, we run classical MD of the same harmonic crystal at the same temperature with a Langevin thermostat (time step 1~fs, friction 0.01~fs$^{-1}$).
After an equilibration of 20~ps, we store a snapshot every 1~ps for 200~ps and remove the centre-of-mass drift from each snapshot.
The MD snapshot in Fig.~2(c) of the main text is one of these 200 snapshots, and the MD distribution in Fig.~2(d) pools the atomic displacements of all of them.
The one-shot distribution in Fig.~2(d) pools 200 one-shot configurations, each with its own random signs $s_\nu$.
For the MD distribution restricted to the modes of the one-shot configuration, we project the mass-weighted displacements of each snapshot onto the eigenvectors of the 122 modes that are kept.
Note that the MD includes all modes, while the one-shot configuration has the lowest 5\% removed.
In Fig.~2(c), the displacements are enlarged five times for visibility.
The RMS displacement is 0.136~\AA\ over the MD trajectory, 0.118~\AA\ over the MD trajectory restricted to the kept modes and 0.122~\AA\ over the 200 one-shot configurations, as expected for a stiff ionic crystal at room temperature.
The fraction of displacements above 0.25~\AA\ is 3.3\% in MD, 1.2\% in MD restricted to the kept modes and 1.2\% in the one-shot configurations, so that the longer tail of the MD distribution stems from the four soft modes that one-shot sampling removes.

\clearpage

\section{Overlap of the test set with the training data}
\label{sec:si_overlap}
In this section, we quantify how many test structures resemble structures in the training data, and we compare the errors of both models on the subsets with and without such overlap.
MatterGen is trained on the 28,496 Materials Project structures of the FiTPES zero-Kelvin set (Section~II~E of the main text), so that some of the structures it generates have the same composition as, or even the same crystal structure as, a training structure.

Of the 962 test structures, 349 (36\%) share their reduced composition with a configuration of the final FiTPES training and validation splits, 322 of them with a zero-Kelvin configuration and 121 with a one-shot configuration.
For comparison, 167 (17\%) share their composition with a structure of MatPES-PBE, the fine-tuning set of the MatPES model.
The pre-training set of the MatPES model, OMat24, is not included in this comparison.
For 146 test structures (15\%), the DFT-relaxed structure matches a zero-Kelvin training structure of the same composition, as determined by the structure matcher of \verb|pymatgen| (cited in the main text) with its default tolerances.

Table~\ref{tab:si_overlap} compares the energy and force errors of both models on these subsets.
Both models are more accurate on structures whose composition occurs in the FiTPES training data, which are mostly simple, near-equilibrium compounds.
On the 595 structures whose composition occurs in neither training set, the errors of both models are larger, but the difference between the two models is the same as on the full test set (energy errors of 30.0 and 27.8~meV/atom and force errors of 178 and 152~meV/\AA, compared with 25.7 and 24.2~meV/atom and 151 and 129~meV/\AA).
On the structures that match a FiTPES training structure, FiTPES has the smaller energy error (12.3 compared with 17.3~meV/atom).
The overlap therefore does not change the comparison of the two models in the main text.

\begin{table}[htbp]
    \caption{Mean absolute energy error per atom ($|\Delta E|$, without the structures that contain Ba, as in the main text) and mean per-atom force-error norm ($|\Delta\mathbf{F}|$) of FiTPES and MatPES on subsets of the test set.}
    \label{tab:si_overlap}
    \begin{ruledtabular}
    \begin{tabular}{lccccc}
        & & \multicolumn{2}{c}{$|\Delta E|$ (meV/atom)} & \multicolumn{2}{c}{$|\Delta\mathbf{F}|$ (meV/\AA)} \\
        Subset & Structures & FiTPES & MatPES & FiTPES & MatPES \\
        \hline
        All & 962 & 25.7 & 24.2 & 151 & 129 \\
        Same structure in FiTPES (zero-Kelvin) & 146 & 12.3 & 17.3 & 18 & 19 \\
        Composition in FiTPES & 349 & 17.1 & 17.7 & 62 & 58 \\
        Composition not in FiTPES & 613 & 30.8 & 28.0 & 182 & 154 \\
        Composition in neither FiTPES nor MatPES-PBE & 595 & 30.0 & 27.8 & 178 & 152 \\
    \end{tabular}
    \end{ruledtabular}
\end{table}